\documentclass[letterpaper,journal]{IEEEtran}
\usepackage{amsmath,amsfonts}
\usepackage{mathtools}
\usepackage{array}
\usepackage[caption=false,font=normalsize,labelfont=sf,textfont=sf]{subfig}
\usepackage{stfloats}
\usepackage{url}
\usepackage{graphicx}
\usepackage{cite}
\usepackage{amssymb}
\usepackage[hidelinks]{hyperref}
\usepackage{multirow}
\usepackage{bm}             %
\usepackage{booktabs}       %

\DeclareMathOperator{\diag}{diag}
\DeclareMathOperator{\Diag}{Diag}
\DeclareMathOperator{\col}{col}
\DeclareMathOperator{\rank}{rank}

\newcommand{\figref}[1]{Fig.~\ref{#1}}

\usepackage{xcolor}
\newcounter{assump}
\renewcommand{\theassump}{A\arabic{assump}}
\newcommand{\assump}[2][]{%
  \refstepcounter{assump}%
  \textbf{(\theassump)}\label{ass:#1}#2%
}

\usepackage{amsthm}
\newtheorem{thm}{Theorem}[section]

\newtheorem{fact}[thm]{Fact}

\theoremstyle{definition}

\usepackage{ifthen}         %
\newboolean{showcomments}
\setboolean{showcomments}{false} %
\newcommand{\slow}[1]{\ifthenelse{\boolean{showcomments}}
{\textcolor{red}{(SL: #1)}}{}}
\newcommand{\yx}[1]{\ifthenelse{\boolean{showcomments}}
{ \textcolor{blue}{(YX: #1)}}{}}
\newcommand{\hx}[1]{\ifthenelse{\boolean{showcomments}}
{ \textcolor{brown}{(HX: #1)}}{}}
\newboolean{withappendix}
\setboolean{withappendix}{true}
\newcommand{\appendixnote}[1]{\ifthenelse{\boolean{withappendix}}{#1}{}}

\begin{document}

\title{Three-Phase DistFlow Models With Transformers: \\Structure and Closed-Form Solutions}
\author{
    Yiheng Xie,~%
    Han Xu,~%
    and~Steven Low,~\IEEEmembership{Fellow,~IEEE}
\appendixnote{\thanks{This work has been submitted to the IEEE for possible publication. Copyright may be transferred without notice, after which this version may no longer be accessible.}}%
\thanks{The authors are with the Department of Computing and Mathematical
Sciences, California Institute of Technology, Pasadena, CA 91125 USA
(e-mails: \{yxie5,hxu2,slow\}@caltech.edu).}
}

\markboth{}%
{Xie \MakeLowercase{\textit{et al.}}: Three-Phase DistFlow Models With Transformers}

\IEEEpubid{}

\maketitle

\begin{abstract}
Modern distribution systems with high penetration of distributed energy resources require a suitable unbalanced three-phase linear model for control and optimization.
DistFlow models are widely adopted for radial distribution systems, but transformers are often neglected. Per-unit normalization effectively removes transformers in single-phase models, but it does not extend to unbalanced three-phase systems, particularly in the presence of $\Delta$-connected transformers. 
In this work, we propose an unbalanced three-phase DistFlow model and its linear approximation that include transformers. The linear model admits a closed-form solution and generalizes the previous three-phase linear DistFlow model.
When the system is balanced, the three-phase linear model reduces to a single-phase model, which is equivalent to per-unit normalization.
Numerical comparisons on a variety of test systems show that the proposed linear model eliminates the large errors introduced by existing models, particularly for circuits with phase imbalance and $\Delta$ connections.
\end{abstract}


\section*{Nomenclature}
\addcontentsline{toc}{section}{Nomenclature}

\begin{IEEEdescription}[\IEEEusemathlabelsep\IEEEsetlabelwidth{\quad\quad\quad}]
\item[\textit{Operations:}]
\item[$A^\mathsf{H}$] conjugate transpose of matrix/vector $A$
\item[$A^\top$] transpose of matrix/vector $A$
\item[$\bar{A}$] complex conjugate of matrix/vector/scalar $A$
\item[$\Diag(\lambda)$] diagonal matrix with vector $\lambda$ on its diagonal 
\item[$\operatorname{vec}(M)$] the vectorization of matrix $M$%
\item[$\otimes$] Kronecker product
\appendixnote{\item[$\circ$] Hadamard (entrywise) product}%
\item[$\Re(\cdot)$] the real part of a scalar/vector/matrix
\item[$\Im(\cdot)$] the imaginary part of a scalar/vector/matrix
\item[$\lbrack A\rbrack_{j,k}$] the $(j,k)$-th entry (or block) of matrix $A$
\item[$\lbrack A\rbrack_{ij,k}$] the same, where index $ij$ denotes edge $(i,j)$

\item[\textit{Variables:}]
\item[$V_k$] line-to-ground voltage for node $k$
\item[$V_k^\Delta$] line-to-line voltage for node $k$,
    $V_k^\Delta\coloneqq \Gamma V_k$
\item[$v_k$] squared line-to-ground voltage %
    $v_k\coloneqq V_kV_k^\mathsf{H}$
\item[$v_k^\Delta$] squared line-to-line voltage %
    $v_k^\Delta\coloneqq V_k^\Delta (V_k^\Delta)^\mathsf{H}$
\item[$v$] squared line-to-ground voltages for nodes in $N$ \\
   $v \coloneqq ( v_1, \dots, v_{|N|} )$
\item[$I_{jk}$] (sending-end) current for branch $(j,k)$
\item[$l_{jk}$] (sending-end) squared current %
    $l_{jk} \coloneqq I_{jk}I_{jk}^\mathsf{H}$
\item[$I_{jk}^\Delta$] internal current in $\Delta$ connections %
    $I_{jk} = \Gamma^\top I_{jk}^\Delta$
\item[$l_{jk}^\Delta$] squared internal current %
    $l_{jk}^\Delta \coloneqq I_{jk}^\Delta (I_{jk}^\Delta)^\mathsf{H}$
\item[$S_{jk}$] sending-end branch power %
    $S_{jk} \coloneqq V_jI_{jk}^\mathsf{H}$
\item[$S_{kj}$] sending-end branch power %
    $S_{kj} \coloneqq V_kI_{kj}^\mathsf{H}$
\item[$S_{jk}^\Delta$] internal power in $\Delta$-connected device\\
    $S_{jk}^\Delta \coloneqq V_j^\Delta (I_{jk}^\Delta)^\mathsf{H}$
\item[$I_j$] nodal current injection for node $j$
\item[$s_j$] nodal power injection %
    $s_j \coloneqq V_j I_j^\mathsf{H} \in \mathbb{C}^{3\times 3}$

\item[\textit{Parameters:}]
\item[$\overline{N}$] the set of nodes (buses)
\item[$N$] the set of nodes excluding root (reference) node
\item[$E$] the set of edges (branches)
\item[$\mathsf{T}_k$] set of nodes in subtree with root at node $k$
\item[$\mathsf{P}_{j\rightarrow k}$] set of edges in path from node $j$ to node $k$
\item[$a_{jk}$] scalar transformer turns ratio of branch $(j,k)$
\item[$C$] node-by-branch incidence matrix
\item[$\hat{C}$] reduced node-by-branch incidence matrix %
\item[$y_{jk}^s$] series admittance of branch $(j,k)$ from $j$ to $k$
\item[$y_{kj}^s$] series admittance of branch $(j,k)$ from $k$ to $j$
\item[$y_{jk}^m$] shunt admittance for branch $(j,k)$ at node $j$
\item[$y_{kj}^m$] shunt admittance for branch $(j,k)$ at node $k$
\item[$\hat{z}_{jk}^s$] physical series impedance for branch $(j,k)$ %

\item[$\mathbb{I}_n$] $n\times n$ identity matrix
\item[$\bm{1}$] vector of ones (of an appropriate size)
\item[$\Gamma$] $=\begin{bmatrix} 1 & -1 & 0 \\ 0 & 1 & -1 \\ -1 & 0 & 1 \end{bmatrix}$

\end{IEEEdescription}

\section{Introduction}
Branch flow models (BFM) are a class of models that are useful for modeling distribution 
systems, which are commonly radial. A popular example is the DistFlow
model proposed in \cite{baran_optimal_1989, baran1989optimal}.
BFM enjoys two advantages.  
First, the tree topology enables forward-backward sweep, a fast and simple 
power flow solution method that leverages the spatially
recursive structure of a radial  network.  Second, linear approximations of BFM are more suitable than
the DC power flow model for distribution systems where the R/X ratio can be large, voltages
are not constant, and reactive power cannot be ignored. The linear DistFlow (LinDistFlow) model 
of \cite{baran_optimal_1989, baran1989optimal}, in particular, has been widely used in control and
optimization because it can be solved in closed form and the linear 
solution bounds solutions of the nonlinear DistFlow model \cite[Sec.~5.5.3]{low_power_2025}.

Distribution systems are typically unbalanced because the conductors may not be
transposed, loads may not be equal across phases, and a network
may contain single- or two-phase laterals \cite{ma_review_2020}. This motivates
the extension of the single-phase DistFlow model and its linear approximation 
of \cite{baran_optimal_1989, baran1989optimal}
to an unbalanced three-phase setting in \cite{gan_convex_2014}.  

These network models, however, cannot include transformers because they require 
zero shunt admittances ($y_{jk}^m = y_{kj}^m = 0$) and symmetric series admittances
($y_{jk}^s = y_{kj}^s$) in the $\Pi$ circuit representation. A transformer
violates both: a nonunity turns ratio generally leads to nonzero shunt admittances, 
and its series admittances $(y_{jk}^s, y_{kj}^s)$ are
generally unequal for $\Delta Y$ or $Y\Delta$ configurations
(e.g., \cite[Sec.~15.2]{low_power_2025}). 
This is a serious limitation, as transformers 
are a key component of a distribution system. 
With the proliferation of distributed energy resources (DERs), the lack of an appropriate 
linear model complicates the control and optimization of modern distribution systems.\footnote{This work was in fact necessitated by our collaboration with a real-world distribution system utility.}
As Table~\ref{tab:pf_models} shows, the proposed 
LinDistFlow model is the only linear model without a fixed operating point that models the voltage-power relationship 
and can handle unbalanced three-phase systems with transformers.

\subsection{Related works}

\subsubsection{Linear power flow models}

There is substantial literature on linear solutions to power flow equations (see, e.g., \cite{molzahn_survey_2019}). We briefly survey existing approaches along the following three axes.
Table~\ref{tab:pf_models} compares our work with existing models\appendixnote{, and \figref{fig:power_flow_models} in Appendix~\ref{appendix:power_flow_models} relates them}.
\paragraph{\textit{IV} vs. \textit{sV} relation}
Given network admittance matrix $Y\in\mathbb{C}^{3|\overline{N}|\times 3|\overline{N}|}$, the current-voltage (\textit{IV}) relation $I = YV$ is linear, and is sometimes referred to as the current
injection method \cite{laughtonAnalysisUnbalancedPolyphase1968, low_power_2025}. 
When nodal power $s_j$ rather than current $I_j$
is a quantity of interest, such as in economic dispatch or contingency analysis, the power-voltage (\textit{sV}) relation $s_j \coloneqq V_j I_j^\mathsf{H}$ is nonlinear. 
In particular, for radial networks, the DistFlow model is equivalent to the bus injection model (BIM) 
$s_j \coloneqq V_j I_j^\mathsf{H}$ \cite{Bose-2013-BFMe}, \cite[Secs.~5.3, 17.2]{low_power_2025}.
This paper studies these nonlinear models and their linear approximations.

\paragraph{Linearizing power flow equations vs. linearizing solutions}
A popular approach is to choose a suitable operating point and linearize by ignoring the higher-order terms in the system of equations \cite{bernstein_load_2018, bernstein_linear_2017, bolognani_fast_2015, molzahn_survey_2019}. However, the linearized solution is inherently ``small-signal" and the approximation accuracy degrades as the system moves away from the operating point. Mitigation strategies include successive linearization \cite{mao_successive_2019} and piecewise linearization \cite{chen_data-driven_2022}. The proposed model does not require a fixed operating point.
Another approach is to solve the original nonlinear power flow equations and linearize the solution \cite{bolognani_existence_2016, bernstein_linear_2017, bernstein_load_2018}. The solution algorithm for the nonlinear equations generally requires iterative techniques, such as the Banach fixed point theorem. Additional assumptions are required to guarantee the existence and uniqueness of solutions. %
In some cases, the assumptions used in the linearization of the power flow equations have physical interpretations (e.g., lossless lines). Our work linearizes the equations using assumptions (\ref{ass:radial}--\ref{ass:lossless}) with clear physical interpretations.

\paragraph{$\Delta$ connections and transformers}
Most existing works ignore $\Delta$-connected devices as well as phase-shifting transformers such as $\Delta Y$ transformers. In distribution systems, the $\Delta$ connections are the primary mechanism for phase-to-phase interactions, and treating $\Delta$ connections as $Y$ connections can lead to large approximation error as shown in \cite{byeon_linearized_2024} and our numerical studies in Section~\ref{sec:numerical}. The linear model in \cite{byeon_linearized_2024} incorporates $\Delta$-connected loads, but not transformers. Aside from works that linearize around an operating point, there is no linear voltage-power model that includes $\Delta Y$ transformers.

\subsubsection{DistFlow models}
As a special case of branch flow models, DistFlow models are particularly suitable for radial distribution systems. The radial topology provides strong structure and simplification, as well as favorable convergence properties for numerical solvers \cite{Bompard2000, fang_convergence_2025}. 
Under additional assumptions \ref{ass:shunt}, \ref{ass:nonsingulary}, \ref{ass:sym_admittance}, the single- and three-phase branch flow models reduce to a set of nonlinear DistFlow equations where the remaining nonlinearities are the squared line loss term, and (for three-phase DistFlow only) the rank-1 condition \cite{baran_optimal_1989, baran1989optimal, gan_convex_2014}. Linear DistFlow models with unique closed-form solutions are obtained by dropping the squared loss term.

Despite their usefulness, the DistFlow and linear DistFlow models cannot model a system with nonideal transformers. In single-phase systems, this can be circumvented by per-unit normalization. In three-phase systems, naive per-unit normalization introduces large errors in the presence of $\Delta$ connections and phase imbalances. Moreover, model parameters are singular when $\Delta$-connected transformers are present. 
Several approaches have been proposed to circumvent this problem, such as artificial current injections \cite{chenThreephaseCogeneratorTransformer1991} or limit-based factorization \cite{anderson2002solving}. We show that for DistFlow models, singularity can be handled cleanly with assumption \ref{ass:span1}.

\subsubsection{Transformer modeling}

Circuit models of three-phase transformers fall into two broad classes \cite{low_three-phase_2023}.
In the first class, a single-phase transformer is represented by an ideal transformer
in series with a leakage admittance and a shunt admittance. Three of these single-phase
units, connected in $Y$ or $\Delta$, form the three-phase model
\cite{laughtonAnalysisUnbalancedPolyphase1968, ChenDillon1974, chenThreephaseCogeneratorTransformer1991, KerstingPhillipsCarr1999, DzaficJabr2015}, \cite[Ch.~8]{Kersting2002}, \cite[Sec.~7.4]{GomesExposito2018}.
In the second class, a single-phase transformer is represented by a unitary voltage
network placed between two ideal transformers.
This decomposition was suggested in \cite{laughtonAnalysisUnbalancedPolyphase1968},
and \cite{moorthyNewPhasecoordinateTransformer2002} develops it fully, using as the unitary network a
$\Pi$ circuit made of a series leakage admittance and two shunt admittances.
More general unitary networks can represent leakage fluxes and core losses
\cite{Dugan2003, duganExample3phaseTransformer2003}. Moreover, \cite{coppo_generalised_2017}
replaces the $\Pi$ circuit with a $T$ circuit, and \cite{ClaeysDeconinckGeth2020}
generalizes the approach rigorously to a wide range of transformer variants.
In this paper, we adopt the first class of transformer models \cite{low_three-phase_2023}
and incorporate them into the DistFlow models and their linear approximations by  
partitioning a transformer into components in series: primary side connections, impedances, a bank of ideal transformers, and secondary side connections.

\subsection{Contributions}

\begin{itemize}
    \item Extend three-phase DistFlow models and their linear approximations to include transformers.
    \item Derive a closed-form linear solution for the three-phase linear DistFlow model with transformers, where the structure resembles the single-phase case. 
    \item Show that our three-phase LinDistFlow model reduces to single-phase LinDistFlow under balanced conditions.
    \item Remove the balanced voltage assumption in \cite{gan_convex_2014} to allow general unbalanced phase angles.
    \item The code implementation is provided on \href{https://github.com/caltech-netlab/3-phase-lindistflow-release}{GitHub}.
\end{itemize}

\subsection{Paper organization}
The rest of the paper is organized as follows. In Section~\ref{sec:3p_distflow}, we extend the original DistFlow model to include transformers. In Section~\ref{sec:3p_ldf}, we linearize the model to obtain the three-phase LinDistFlow model, and derive a closed-form linear solution. Section~\ref{sec:specialcases} discusses the reduction to single-phase LinDistFlow as a special case, and structural properties of single- and three-phase LinDistFlow. Section~\ref{sec:numerical} provides a numerical comparison of these models on a variety of IEEE and real-world test systems. Section~\ref{sec:conclusion} concludes the paper.\appendixnote{ The appendices contain proofs and extensions, such as monotonicity and loss bounds (Appendix~\ref{appendix:monotonicity}), additional transformer configurations (Appendix~\ref{appendix:open_split_phase}), and a linear-constraint form of the model (Appendix~\ref{appendix:constraint_form}).}

\begin{table*}[t]
\centering
\caption{Comparison of Related Power Flow Models (Desired Properties in Bold)}
\label{tab:pf_models}
\begin{tabular}{lccccccc}
\hline
Model & Linear & Fixed operating point & Phase(s) & Transformer $\Delta$ conn. & Variables & Assumptions \\
\hline
BIM ($I$--$V$) & \textbf{Yes} & \textbf{No} & \textbf{1 or 3} & \textbf{Yes} & $I$, $V$ & None \\
BIM ($s$--$V$) & No & \textbf{No} & \textbf{1 or 3} & \textbf{Yes} & \textbf{\boldmath$s$, $V$} & None \\
DC power flow & \textbf{Yes} & Yes & 1 & n/a & $P$, $\theta$, $p$ & zero loss \& shunt, fixed $|V|$, small $\theta$ \\
1$\phi$ LinDistFlow~\cite{baran_optimal_1989} & \textbf{Yes} & \textbf{No} & 1 & n/a & \textbf{\boldmath$|V|$, $S$, $s$} & zero shunt, zero loss, radial \\
Taylor expansion & \textbf{Yes} & Yes & \textbf{1 or 3} & \textbf{Yes} & \textbf{any} & near operating point \\
3$\phi$ LinDistFlow~\cite{gan_convex_2014} & \textbf{Yes} & \textbf{No} & \textbf{3} & No & \textbf{\boldmath$|V|$, $S$, $s$} & 1$\phi$ LinDistFlow + balanced voltage \\
3$\phi$ LinDistFlow (ours) & \textbf{Yes} & \textbf{No} & \textbf{3} & \textbf{Yes} & \textbf{\boldmath$V$, $S$, $s$} & 1$\phi$ LinDistFlow + (\ref{ass:span1}) \\
\hline
\end{tabular}
\end{table*}

\subsection{Assumptions}
\label{sec:assumptions}

Throughout the paper, we assume the following:
\begin{itemize}
\item
The power system is in the steady state such that the phasor representation is appropriate.

\item
All non-root buses are constant-power buses.

\item 
For $Y$ connections, the neutral terminals are grounded so that all neutral voltages are zero.

\item
For radial networks, we assume without loss of generality that the graph is
directed in a ``down'' orientation, where all edges point away from the root, which is indexed $0$.

\item
Positive branch current and power flows are defined to follow their directions. 
Positive nodal current and power injections are defined to be generation (and thus negative nodal injection corresponds to consumption).
\end{itemize}

In addition to the ambient assumptions, model-specific assumptions are introduced where needed and labeled as \textbf{(A\#)}.

\section{Three-Phase DistFlow Models}
\label{sec:3p_distflow}

\subsection{Three-phase DistFlow model without transformers}

Under assumptions \ref{ass:radial}--\ref{ass:sym_admittance} below, a popular three-phase model  in the absence of transformers is given by the following three-phase DistFlow equations, where branch variables need to be defined only in the $jk$ direction \cite{gan_convex_2014}.

\assump[radial]{ \textbf{Radial network.}
The network topology is a tree.}

\assump[shunt]{ \textbf{Negligible shunt admittance}, i.e., $y_{jk}^m = y_{kj}^m = 0$.
}

\assump[nonsingulary]{ \textbf{Nonsingular series admittance $y_{jk}^s$}.}

\assump[sym_admittance]{ \textbf{Series admittances equal}, i.e., $y_{jk}^s = y_{kj}^s$.%
}

\noindent
For $j \in N$,
\begin{subequations}
\label{eq:3p_distflow}
\begin{align}
    \sum_{k : (j, k)} S_{jk}
    &= \sum_{i : (i, j)} \bigl(S_{ij} - \hat{z}_{ij}^sl_{ij}\bigr) + s_j.
    \label{eq:3p_distflow_nodal_pwr}
    \\
    \intertext{For $(j, k) \in E$,}
    v_j - v_k
        & = \left(S_{jk} (\hat{z}_{jk}^s)^\mathsf{H} + \hat{z}_{jk}^s S_{jk}^\mathsf{H}\right) - \hat{z}_{jk}^s l_{jk} (\hat{z}_{jk}^s)^\mathsf{H}
        \label{eq:3p_distflow_branch_voltage}
        \\[8pt]
    \begin{bmatrix}
        v_j & S_{jk} \\ S_{jk}^\mathsf{H} & l_{jk}
    \end{bmatrix} & \succeq 0, \qquad
    \rank\!\begin{bmatrix}
        v_j & S_{jk} \\
        S_{jk}^\mathsf{H} & l_{jk}
    \end{bmatrix} = 1
\end{align}
\end{subequations}

\begin{figure}[h!]
    \centering
    \includegraphics[width=.8\linewidth]{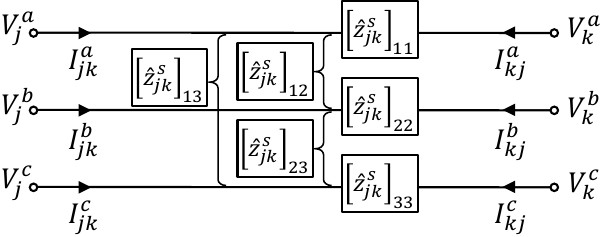}
    \caption{Three-phase line model.}
    \label{fig:3p_line}
\end{figure}
\subsection{Three-phase DistFlow model with transformers}
\label{sec:3p_distflow_xfmr}

We now extend the three-phase DistFlow model to include transformers
under the following assumptions:%
\footnote{A subtlety here is that \ref{ass:shunt}--\ref{ass:sym_admittance} now describe the physical admittances of the transformer (its winding series admittance and core shunt admittance), not the admittances in the $\Pi$ circuit representation. In this case, \ref{ass:shunt} introduces negligible error and \ref{ass:nonsingulary}--\ref{ass:sym_admittance} are trivially satisfied for physical components.\appendixnote{ Appendix~\ref{appendix:xfmr_shunt} relates the physical admittances to the $\Pi$-circuit parameters.}
}

\assump[turnsratio]{ \textbf{Symmetric turns ratio $a_{jk}\in\mathbb{R}$.}
For three-phase transformers, this means the turns ratios (e.g., tap positions) are the same across all three winding pairs. The assumption can be relaxed with additional notational complexity.
}

\assump[span1]{ \textbf{Negligible zero-sequence component.} The three-phase current and voltage variables have negligible zero-sequence components, i.e., components in $\text{span}(\bm{1})$.
Since $\mathrm{null}(\Gamma)=\mathrm{null}(\Gamma^\top)=\mathrm{span}(\bm{1})$, the pseudoinverses of $\Gamma$ and $\Gamma^{\top}$ behave as true inverses on such voltages and currents.
This corresponds to zero neutral current in $Y$ configuration and zero loop flow in $\Delta$ configuration.
}

The branch voltage drop \eqref{eq:3p_distflow_branch_voltage} applies to a three-phase
line characterized by a $3\times 3$ complex series impedance matrix
(\figref{fig:3p_line}). It does not, however, apply to transformers. We extend \eqref{eq:3p_distflow} to include $YY$, $\Delta Y$, $Y\Delta$, and $\Delta\Delta$ transformers
under assumptions  \ref{ass:radial}--\ref{ass:span1}.  We first give an overview of the model
before explaining the details in subsequent subsections:
\begin{subequations}
\label{eq:3p_distflowWXformer}
\begin{align}
    s_j = \sum_{k : (j, k)} S_{jk}
        + \sum_{i : (i, j)} S_{ji}
        \qquad \forall j &\in N 
    \label{eq:3p_distflow_xfmr_nodal_pwr}
    \\    
    \eqref{eq:3p_distflow_branch_voltage}, 
    \eqref{eq:distflow_model_YY}, 
    \eqref{eq:distflow_model_DY}, 
    \eqref{eq:distflow_model_YD}, 
    \eqref{eq:distflow_model_DD}, 
    \qquad \forall (j, k) &\in E \\
    \begin{bmatrix}
        v_j & S_{jk} \\ S_{jk}^\mathsf{H} & l_{jk}
    \end{bmatrix} \succeq 0, \qquad
    \rank \!\begin{bmatrix}
        v_j & S_{jk} \\
        S_{jk}^\mathsf{H} & l_{jk}
    \end{bmatrix} &= 1
\end{align}
\end{subequations}
The nodal power balance \eqref{eq:3p_distflow_nodal_pwr} becomes \eqref{eq:3p_distflow_xfmr_nodal_pwr}, where the expression for $S_{ji}$ depends on the component type, which we will explain in Section~\ref{sec:3p_distflow_xfmr_branch_pwr}.
The branch voltage relation \eqref{eq:3p_distflow_branch_voltage} becomes 
\eqref{eq:3p_distflow_branch_voltage}, 
\eqref{eq:distflow_model_YY}, 
\eqref{eq:distflow_model_DY}, 
\eqref{eq:distflow_model_YD}, 
\eqref{eq:distflow_model_DD},
depending on the component type, which we explain next.

\subsection{Branch voltage relation}
\label{sec:3p_distflow_xfmr_branch_voltage}

\begin{figure}[!t]
    \includegraphics[width=0.48\textwidth]{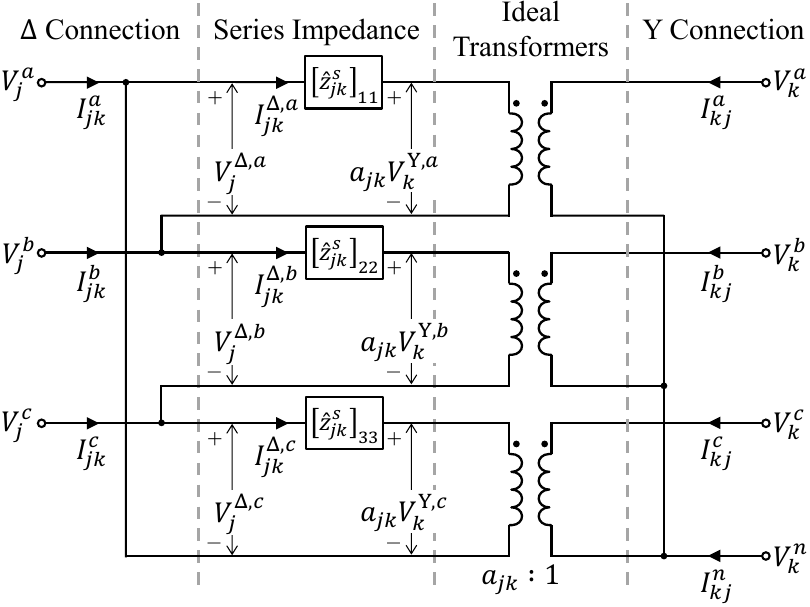}
    \caption{$\Delta Y$ transformer model.}
    \label{fig:DY_xfmr}
\end{figure}

To establish \eqref{eq:distflow_model_YY}--\eqref{eq:distflow_model_DD}, we first derive an expression for internal variables in terms of external variables, then substitute the internal variables into \eqref{eq:3p_distflow_branch_voltage}.
The key is to recognize that a three-phase transformer can be partitioned into four components in series: the primary side winding connection, series impedance, ideal transformers, and secondary side winding connection (\figref{fig:DY_xfmr}). The ideal transformers are characterized by a scalar turns ratio. The series impedances are equivalent to three independent single-phase lines, whose mathematical model coincides with the three-phase line \eqref{eq:3p_distflow_branch_voltage} with a diagonal $\hat{z}_{jk}^s$. The $Y$ winding connection is trivial. Finally, the $\Delta$ winding connection introduces $\Gamma, \Gamma^\top$ into the model parameters.

\subsubsection{\texorpdfstring{$YY$}{YY} transformers}

Let $v_j\coloneqq V_j V_j^{\mathsf{H}}$ denote the outer product of the terminal voltages $V_j$, with respect to the ground, on the primary side. 
Let $v_k \coloneqq V_k V_k^{\mathsf{H}}$ denote the quantity on the secondary side. 
Let $v_j^\text{Y} \coloneqq V_j^\text{Y}(V_j^\text{Y})^\mathsf{H}$ where $V_j^\text{Y}$ denotes the \textit{internal} line-to-neutral voltages after the primary side $Y$ connection. 
Let $v_k^\text{Y} \coloneqq V_k^\text{Y}(V_k^\text{Y})^\mathsf{H}$ where $V_k^\text{Y}$ denotes the \textit{internal} line-to-neutral voltages before the secondary side $Y$ connection. 
Let $I_{jk}, I_{kj}$ denote the external (terminal) currents. 
Let $I_{jk}^\text{Y}$ denote the internal current through the series impedances. 

For a $Y$ configuration, $I_{jk}^\text{Y} = I_{jk}$. Since neutrals are assumed to be grounded,
$V_j^\text{Y} = V_j$ and  $V_k^\text{Y} = V_k$. 
Hence in a $YY$ transformer, the internal variables at the series impedance and external variables are related as
\begin{align*}
    v_j^\text{Y} = v_j, \quad
    v_k^\text{Y} = v_k, \quad
    S_{jk}^\text{Y} \coloneqq V_{j}^{\text{Y}}(I_{jk}^{\text{Y}})^{\mathsf{H}} = S_{jk}.
\end{align*}

Recall that the series impedances can be modeled by \eqref{eq:3p_distflow_branch_voltage}. With the internal variables appropriately defined, substituting the above internal variables into \eqref{eq:3p_distflow_branch_voltage} yields the DistFlow branch model 
for $YY$ transformers:
\begin{align}
    v_j - a_{jk}^2v_k &= S_{jk} (\hat{z}_{jk}^s)^\mathsf{H} + \hat{z}_{jk}^s S_{jk}^\mathsf{H}
    - \hat{z}_{jk}^s l_{jk} (\hat{z}_{jk}^s)^\mathsf{H}
    \label{eq:distflow_model_YY}
\end{align}

\subsubsection{\texorpdfstring{$\Delta Y$}{Delta-Y} transformers}

With the same approach, we partition the $\Delta Y$ transformer (\figref{fig:DY_xfmr}) into its four components.\footnote{Here the secondary leads by $30^\circ$. For a lagging connection, swap $\Gamma$ and $\Gamma^\top$ in all $\Delta Y$ relations.}

The internal variables at the series impedance and external variables are related as,
with $v_j^\Delta \coloneqq V_j^\Delta (V_j^\Delta)^\mathsf{H}$:
\begin{align*}
    v_j^\Delta & = \Gamma v_j\Gamma^\top,
    & v_k^\text{Y} & = v_k \\
    I_{jk} & = \Gamma^\top I_{jk}^\Delta, &
    S_{jk}^\Delta & \coloneqq V_j^\Delta (I_{jk}^\Delta)^\mathsf{H}
\end{align*}
Due to the singularity of $\Gamma^\top$, the internal current $I_{jk}^\Delta$ cannot be uniquely determined from the external current $I_{jk}$. 
In particular, the null space of $\Gamma^\top$ corresponds to $\text{span}(\bm{1})$, which represents the unknown loop current in the $\Delta$ connection. While $I_{jk}^\Delta = -I_{kj}/a_{jk}$ exactly, expressing it via $I_{jk}$ requires assumption \ref{ass:span1} to constrain this degree of freedom. Under \ref{ass:span1}, we have $I_{jk}^\Delta = (\Gamma^\top)^\dagger I_{jk} = (1/3) \Gamma I_{jk}$, $l_{jk}^\Delta \coloneqq I_{jk}^\Delta (I_{jk}^\Delta)^\mathsf{H}$. Substituting the internal variables into \eqref{eq:3p_distflow_branch_voltage} yields
\begin{align}
\Gamma v_j\Gamma^\top - a_{jk}^2 v_k 
    &= S_{jk}^\Delta (\hat{z}_{jk}^s)^\mathsf{H}
        + \hat{z}_{jk}^s (S_{jk}^\Delta)^\mathsf{H}
        - \hat{z}_{jk}^s l_{jk}^\Delta (\hat{z}_{jk}^s)^\mathsf{H}
\label{eq:distflow_model_DY}
\end{align}

\subsubsection{\texorpdfstring{$Y\Delta$}{Y-Delta} transformers}

Following the same approach for the $Y\Delta$ transformer, the internal and external variables are
\begin{align*}
    v_j^\text{Y} = v_j, \quad
    v_k^\Delta = \Gamma v_k \Gamma^\top, \quad
    S_{jk}^\text{Y} = S_{jk}
\end{align*}
Substituting the internal variables into \eqref{eq:3p_distflow_branch_voltage}, we have
\begin{align}
    v_j - a_{jk}^2 \Gamma v_k \Gamma^\top 
    &= S_{jk} (\hat{z}_{jk}^s)^\mathsf{H} + \hat{z}_{jk}^s S_{jk}^\mathsf{H}
        - \hat{z}_{jk}^s l_{jk} (\hat{z}_{jk}^s)^\mathsf{H}
    \label{eq:distflow_model_YD}
\end{align}

\subsubsection{\texorpdfstring{$\Delta\Delta$}{Delta-Delta} transformers}
Similarly, for the $\Delta\Delta$ transformer:
\begin{align*}
    v_j^\Delta = \Gamma v_j\Gamma^\top, \quad 
    v_k^\Delta = \Gamma v_k \Gamma^\top, \quad
    S_{jk}^\Delta \coloneqq V_j^\Delta (I_{jk}^\Delta)^\mathsf{H}
\end{align*}
\begin{align}
     v_j^\Delta - a_{jk}^2 v_k^\Delta 
    &= S_{jk}^\Delta (\hat{z}_{jk}^s)^\mathsf{H}
        + \hat{z}_{jk}^s (S_{jk}^\Delta)^\mathsf{H}
        - \hat{z}_{jk}^s l_{jk}^\Delta (\hat{z}_{jk}^s)^\mathsf{H}
\label{eq:distflow_model_DD}
\end{align}

\subsection{Branch power relation}
\label{sec:3p_distflow_xfmr_branch_pwr}

We now characterize the relationship between $S_{jk}$ and $S_{kj}$. For lines, $S_{kj} = -S_{jk} + \hat{z}_{jk}^s\, l_{jk}$ \cite{gan_convex_2014}.
For three-phase transformers, we again adopt the approach of partitioning into primary and secondary winding connections, series impedance, and ideal transformers. Let $V_j^\mathrm{int}$, $I_{jk}^\mathrm{int}$ denote the voltage and current after the primary winding, and let $V_k^\mathrm{int}$, $I_{kj}^\mathrm{int}$ denote the quantities before the secondary winding, and
\begin{align*}
S_{jk}^\mathrm{int} &\coloneqq V_j^\mathrm{int} (I_{jk}^\mathrm{int})^\mathsf{H}, &
l_{jk}^\mathrm{int} &\coloneqq I_{jk}^\mathrm{int} (I_{jk}^\mathrm{int})^\mathsf{H}, \\
S_{kj}^\mathrm{int} &\coloneqq V_k^\mathrm{int} (I_{kj}^\mathrm{int})^\mathsf{H}, &
v_j^\mathrm{int} &\coloneqq V_j^\mathrm{int} (V_j^\mathrm{int})^\mathsf{H} .
\end{align*}

Power relation across a $\mathbf{Y}$ \textbf{connection}: 
With grounded neutrals, $V^\mathrm{int} = V$ and $I^\mathrm{int} = I$, so the internal quantities equal the external ones, i.e., $S_{jk}^{\text{Y}} = S_{jk}$ and $S_{kj}^{\text{Y}} = S_{kj}$.

Power relation across a $\mathbf{\Delta}$ \textbf{connection}: 
$V^\mathrm{int} = \Gamma V$ and $I = \Gamma^\top I^\mathrm{int}$ hold exactly. By assumption \ref{ass:span1}, $I^\mathrm{int} = \tfrac13\Gamma I$ and $V = \tfrac13\Gamma^\top V^\mathrm{int}$.
Hence, 
\begin{equation*}
S_{jk}^\Delta = \tfrac13\, \Gamma S_{jk} \Gamma^\top, \quad
l_{jk}^\Delta = \tfrac19\, \Gamma l_{jk} \Gamma^\top, \quad
S_{kj} = \tfrac13\, \Gamma^\top S_{kj}^\Delta\, \Gamma .
\end{equation*}

Power relation across a \textbf{series impedance \& ideal transformer}:
The primary side of the ideal transformers is at voltage
$V_j^\mathrm{int} - \hat{z}_{jk}^s I_{jk}^\mathrm{int} = a_{jk} V_k^\mathrm{int}$, and
$I_{kj}^\mathrm{int} = -a_{jk} I_{jk}^\mathrm{int}$. 
The ideal transformers are lossless, so the turns ratio drops out of the relations. The loss is only in the series impedance.
Hence
\begin{equation*}
-S_{kj}^\mathrm{int} 
= \tfrac{1}{a_{jk}}\bigl(V_j^\mathrm{int} - \hat{z}_{jk}^s I_{jk}^\mathrm{int}\bigr)
\bigl(a_{jk} I_{jk}^\mathrm{int}\bigr)^\mathsf{H}
= S_{jk}^\mathrm{int} - \hat{z}_{jk}^s\, l_{jk}^\mathrm{int}.
\end{equation*}

Assembling the above relations for the four transformer types, we have the branch power relation in Table~\ref{tab:branch_pwr_distflow}. 
\begin{table}[!ht]
\centering
\caption{Branch Power Relation}
\label{tab:branch_pwr_distflow}
\renewcommand{\arraystretch}{1.4}
\begin{tabular}{l>{$}l<{$}}
\toprule
Branch & S_{kj} \text{ in terms of } S_{jk} \\
\midrule
Line, $YY$ & -S_{jk} + \hat{z}_{jk}^s\, l_{jk} \\
$\Delta Y$ & -\tfrac13\, \Gamma S_{jk} \Gamma^\top + \tfrac19\, \hat{z}_{jk}^s\, \Gamma l_{jk} \Gamma^\top \\
$Y\Delta$ & -\tfrac13\, \Gamma^\top \bigl(S_{jk} - \hat{z}_{jk}^s\, l_{jk}\bigr)\, \Gamma \\
$\Delta\Delta$ & -\tfrac19\, \Gamma^\top \bigl(\Gamma S_{jk} \Gamma^\top - \tfrac13\, \hat{z}_{jk}^s\, \Gamma l_{jk} \Gamma^\top\bigr)\, \Gamma \\
\bottomrule
\end{tabular}
\end{table}

\section{Three-Phase Linear DistFlow}
\label{sec:3p_ldf}

\subsection{Nodal voltage solution}
\label{sec:v_lambda_relation}

In this subsection, we derive a linear solution for nodal voltages in terms of branch power flow.
To linearize the three-phase DistFlow branch models \eqref{eq:3p_distflow_branch_voltage}, \eqref{eq:distflow_model_YY}, \eqref{eq:distflow_model_DY}, \eqref{eq:distflow_model_YD}, \eqref{eq:distflow_model_DD} in the previous section, apply assumption \ref{ass:lossless} and drop the quadratic term involving $l_{jk}$. This yields the linear branch models.

\assump[lossless]{ \textbf{Negligible loss
$\hat{z}_{jk}^s l_{jk} \approx 0 \; \forall (j, k)\in E$.}
This is the same assumption as in single-phase LinDistFlow~\cite{baran_optimal_1989}. 
It eliminates branch current variables $l_{jk}$.}

We can generalize the branch models into a unified model:
\begin{align}
    &A_{jk,1} v_j A_{jk,2} 
    - a^2_{jk} A_{jk,3} v_k A_{jk,4} 
    = S_{jk}^\mathrm{int} (\hat{z}_{jk}^s)^\mathsf{H}
    + \hat{z}_{jk}^s (S_{jk}^\mathrm{int})^\mathsf{H}
    \label{eq:gen_branch_model}
\end{align}
where $A_{jk,1}, A_{jk,2}, A_{jk,3}, A_{jk,4} \in\mathbb{C}^{3\times 3}$ and the internal power $S_{jk}^\mathrm{int}$ depend on the branch type (Table~\ref{tab:gen_branch_params}).

\newcommand{\tabGenBranchParams}{%
\begin{table}[!ht]
\centering
\caption{Parameters of the Unified Linear Branch Model}
\label{tab:gen_branch_params}
\renewcommand{\arraystretch}{1.4}
\begin{tabular}{l>{$}l<{$}>{$}l<{$}>{$}l<{$}}
\toprule
Branch & A_{jk,1} = A_{jk,2}^\top & A_{jk,3} = A_{jk,4}^\top & S_{jk}^\mathrm{int} \\
\midrule
Line, $YY$ & \mathbb{I}_3 & \mathbb{I}_3 & S_{jk} \\
$\Delta Y$ & \Gamma & \mathbb{I}_3 & S_{jk}^\Delta \\
$Y\Delta$ & \mathbb{I}_3 & \Gamma & S_{jk} \\
$\Delta\Delta$ & \Gamma & \Gamma & S_{jk}^\Delta \\
\bottomrule
\end{tabular}
\end{table}}
\ifthenelse{\boolean{withappendix}}{}{\tabGenBranchParams}

We now derive the nodal voltage solution in terms of branch power using \eqref{eq:gen_branch_model}.
To begin, vectorize both sides of \eqref{eq:gen_branch_model}.
\begin{fact}
\label{fact:vec_ASB}
    For matrices $A, S, B$ of appropriate sizes, 
    \[
    \operatorname{vec}(ASB) = (B^\top \otimes A) \, \operatorname{vec}(S)
    \]
\end{fact}

Using Fact~\ref{fact:vec_ASB}, we have
\begin{align*}
    &\left(A_{jk,2}^\top \otimes A_{jk,1}\right) \operatorname{vec}(v_j)
    - a^2_{jk} \left(A_{jk,4}^\top \otimes A_{jk,3}\right) \operatorname{vec}(v_k) \nonumber \\
    &= \left(\overline{\hat{z}_{jk}^s} \otimes \mathbb{I}_3\right) \operatorname{vec}(S_{jk}^\mathrm{int})
    + \left(\mathbb{I}_3 \otimes \hat{z}_{jk}^s\right) \operatorname{vec}((S_{jk}^\mathrm{int})^\mathsf{H})
\end{align*}
Now multiply both sides of the equation by the pseudoinverse of the coefficient matrix of $\operatorname{vec}(v_k)$ and rearrange to obtain:
\begin{align*}
    \operatorname{vec}(v_k) =& \
    a^{-2}_{jk} \left(A_{jk,4}^\top \otimes A_{jk,3}\right)^\dagger 
    \left(A_{jk,2}^\top \otimes A_{jk,1}\right) \operatorname{vec}(v_j) \nonumber \\
    & \ - a^{-2}_{jk} \left(A_{jk,4}^\top \otimes A_{jk,3}\right)^\dagger \left(\overline{\hat{z}_{jk}^s} \otimes \mathbb{I}_3\right) \operatorname{vec}(S_{jk}^\mathrm{int}) \nonumber \\
    &\ - a^{-2}_{jk} \left(A_{jk,4}^\top \otimes A_{jk,3}\right)^\dagger \left(\mathbb{I}_3 \otimes \hat{z}_{jk}^s\right) \operatorname{vec}((S_{jk}^\mathrm{int})^\mathsf{H})
\end{align*}

Since the nodal voltage $v_k$ only depends on its parent node's voltage $v_j$, we can recursively substitute in the parent node's voltage. Traversing up the tree, the final nodal voltage solution only depends on the voltage at the slack bus $v_0$, branch powers $S_e^\mathrm{int}$ and branch parameters for branches $e\in \mathsf{P}_{0\rightarrow k}$.
\begin{align}
    \label{eq:3pldf_v_S_relation_explicit}
    &\operatorname{vec}(v_i) \\ 
    =&\left(\prod_{e\in \mathsf{P}_{0\rightarrow i}}{a_e^{-2} \left(A_{e,4}^\top \otimes A_{e,3}\right)^\dagger \left(A_{e,2}^\top \otimes A_{e,1}\right)}\right) \operatorname{vec}(v_0) \nonumber \\
    &- \sum_{(j,k)\in \mathsf{P}_{0\rightarrow i}} %
        \left(\prod_{e\in \mathsf{P}_{k\rightarrow i}} a_e^{-2} \left(A_{e,4}^\top \otimes A_{e,3}\right)^\dagger \left(A_{e,2}^\top \otimes A_{e,1}\right)\right) \nonumber \\
        & \quad \Big[
            a^{-2}_{jk} \left(A_{jk,4}^\top \otimes A_{jk,3}\right)^\dagger \nonumber \left(\overline{\hat{z}_{jk}^s} \otimes \mathbb{I}_3\right) \operatorname{vec}(S_{jk}^\mathrm{int}) \nonumber \\
        & \quad + a^{-2}_{jk} \left(A_{jk,4}^\top \otimes A_{jk,3}\right)^\dagger \nonumber \left(\mathbb{I}_3 \otimes \hat{z}_{jk}^s\right) \operatorname{vec}((S_{jk}^\mathrm{int})^\mathsf{H})
        \Big]
\end{align}
Finally, we stack all nodal voltages as $\vec{v}$, internal branch powers as $\vec{S}^\mathrm{int}$ and their conjugate transposes $\vec{S}_H^\mathrm{int}$, and define the incidence-like matrix $\hat{C}_\mathrm{inv}^\mathrm{tr}$ and block-diagonal impedance-like matrices $D_z, D_{z_H}$.%
\footnote{A few notational clarifications: (1) The matrix product $\prod_{e \in \mathsf{P}_{j \to k}}$ is ordered according to $\mathsf{P}_{j \to k}$ where the first element is in the rightmost position. (2) In the edge case, $\mathsf{P}_{k \to k} = \emptyset$ and the product over an empty set is defined to be the identity matrix.}
Then the solution \eqref{eq:3pldf_v_S_relation_explicit} becomes:
\begin{equation}
    \vec{v} =
    \hat{C}_0 \operatorname{vec}(v_0)
    + \left(\hat{C}_\mathrm{inv}^\mathrm{tr} D_z \vec{S}^\mathrm{int}
    + \hat{C}_\mathrm{inv}^\mathrm{tr} D_{z_H} \vec{S}_H^\mathrm{int} \right)
    \label{eq:3pldf_v_S_relation}
\end{equation}
where
\begin{align*}
    \vec{v} \coloneqq&\ \col\left(\operatorname{vec}(v_1), \dots, \operatorname{vec}(v_{|N|})\right) \in \mathbb{C}^{9|N|}
    \\
    \vec{S}^\mathrm{int} \coloneqq&\ \col\left(\operatorname{vec}(S_{e_1}^\mathrm{int}), \dots, \operatorname{vec}(S_{e_{|N|}}^\mathrm{int})\right) \in \mathbb{C}^{9|N|}
    \\
    \vec{S}_H^\mathrm{int} \coloneqq&\ \col\left(\operatorname{vec}((S_{e_1}^\mathrm{int})^\mathsf{H}), \dots, \operatorname{vec}((S_{e_{|N|}}^\mathrm{int})^\mathsf{H})\right) \in \mathbb{C}^{9|N|}
    \\
    \left[\hat{C}_\mathrm{inv}^\mathrm{tr} \right]_{i,jk}
    \coloneqq&\
        \begin{cases}
        \mathbf{0},
        & \text{if } (j,k) \notin \mathsf{P}_{0 \to i}, \\[0.5ex]
        - \mathbb{I}_9,
        & \text{if } i=k, \\[0.5ex]
        - \displaystyle
        \prod_{e \in \mathsf{P}_{k \to i}}
        a_e^{-2}\!\!\!\!\!&
        \left(A_{e,4}^\top \otimes A_{e,3}\right)^\dagger
        \left(A_{e,2}^\top \otimes A_{e,1}\right), \\[-2ex]
        &\text{otherwise.}
        \end{cases}
    \\
    \left[\hat{C}_0 \right]_{i}
    \coloneqq&\
    \prod_{e \in \mathsf{P}_{0 \to i}}
    a_e^{-2} \left(A_{e,4}^\top \otimes A_{e,3}\right)^\dagger \left(A_{e,2}^\top \otimes A_{e,1}\right)    
    \\
    D_z \coloneqq&\ \operatorname{blkdiag} \left(M_{jk} \left(\overline{\hat{z}_{jk}^s} \otimes \mathbb{I}_3\right): (j,k)\in E \right)
    \\
    D_{z_H} \coloneqq&\ \operatorname{blkdiag} \left(M_{jk} \left(\mathbb{I}_3 \otimes \hat{z}_{jk}^s\right): (j,k)\in E \right)
    \\
    M_{jk} \coloneqq&\ a^{-2}_{jk} \left(A_{jk,4}^\top \otimes A_{jk,3}\right)^\dagger 
\end{align*}
\appendixnote{\tabGenBranchParams}%

\subsection{Branch power solution}
\label{sec:3pldf_Ss_relation}

In this subsection, we derive the branch power solution in terms of nodal power injection. 
Following the same approach as the DistFlow model (Section~\ref{sec:3p_distflow_xfmr_branch_pwr}), we establish the relationship between the sending and receiving end power $S_{jk}$ and $S_{kj}$, as well as $S_{jk}^\mathrm{int}$ and $S_{kj}$. We need $S_{jk}^\mathrm{int}$ for the purpose of calculating branch voltage drop (previous subsection). For the linear model, we again apply the lossless assumption \ref{ass:lossless} and drop the $l_{jk}$ term in the branch power relation. The result is given by Table~\ref{tab:branch_pwr_lindistflow}.

\begin{table}[!ht]
\centering
\caption{Branch Power Relation (Linearized)}
\label{tab:branch_pwr_lindistflow}
\renewcommand{\arraystretch}{1.4}
\begin{tabular}{l>{$}l<{$}>{$}l<{$}}
\toprule
Branch & S_{jk} \text{ in terms of } S_{kj} & S_{jk}^\mathrm{int} \text{ in terms of } S_{kj} \\
\midrule
Line & -S_{kj} & -S_{kj} \\
$YY$ & -S_{kj} & -S_{kj} \\
$\Delta Y$ & -\tfrac13\, \Gamma^\top S_{kj} \Gamma & -S_{kj} \\
$Y\Delta$ & -\tfrac13\, \Gamma S_{kj} \Gamma^\top & -\tfrac13\, \Gamma S_{kj} \Gamma^\top \\
$\Delta\Delta$ & -S_{kj} & -\tfrac13\, \Gamma S_{kj} \Gamma^\top \\
\bottomrule
\end{tabular}
\end{table}

The relations above require \ref{ass:span1} whenever the pseudoinverse of $\Gamma$ or $\Gamma^\top$ is used in the derivation. The generalized branch power model expressing $S_{jk}, S_{jk}^\mathrm{int}$ in terms of $S_{kj}$ is therefore%
\begin{subequations}
\begin{align}
    S_{jk} &= - G_{jk,1} S_{kj} G_{jk,2} 
    \\
    S_{jk}^\mathrm{int} &= - G_{jk,1}^\mathrm{int} S_{kj} G_{jk,2}^\mathrm{int}
\end{align}%
\label{eq:3p_generalized_branch_power_model_3x3}%
\end{subequations}%
where $G_{jk,1}, G_{jk,2}, G_{jk,1}^\mathrm{int}, G_{jk,2}^\mathrm{int} \in\mathbb{C}^{3\times 3}$ are the parameters for the corresponding branch in Table~\ref{tab:branch_pwr_lindistflow}. Vectorize \eqref{eq:3p_generalized_branch_power_model_3x3}.
\begin{subequations}
\begin{align}
    \operatorname{vec}(S_{jk}) &= - \left( G_{jk,2}^\top \otimes G_{jk,1} \right) \operatorname{vec}(S_{kj})
    \\
    \operatorname{vec}(S_{jk}^\mathrm{int}) &= - \left((G_{jk,2}^\mathrm{int})^\top \otimes G_{jk,1}^\mathrm{int}\right) \operatorname{vec}(S_{kj})
\end{align}
\end{subequations}

The branch power $S_{ij}$ for each branch can now be solved by recursively traversing the subtree $\mathsf{T}_j$ starting from node $j$, and applying Kirchhoff's current law (KCL) at each node in the subtree. The recursive branch power solution is%
\begin{subequations}\label{eq:3pldf_S_s_relation_explicit}
\begin{align}
    \operatorname{vec}(S_{ij}) &= -\sum_{k\in \mathsf{T}_j}
        \left(\prod_{e\in \mathsf{P}_{i\rightarrow k}} \left( G_{e,2}^\top \otimes G_{e,1} \right)\right)
        \operatorname{vec}(s_k)
    \\
    \operatorname{vec}(S_{ij}^\mathrm{int}) &= -\sum_{k\in \mathsf{T}_j}
        \left( (G_{ij,2}^\mathrm{int})^\top \otimes G_{ij,1}^\mathrm{int} \right) 
        \\
        &\qquad\qquad
        \left(\prod_{e\in \mathsf{P}_{j\rightarrow k}} \left( G_{e,2}^\top \otimes G_{e,1} \right)\right)
        \operatorname{vec}(s_k)
        \nonumber 
\end{align}
\end{subequations}

\appendixnote{A proof is provided in Appendix~\ref{appendix:proof_Ss_relation}. }%
Stack the equations for all branches to obtain the linear solution for all branches. Define $\vec{S}$ similarly to $\vec{S}^\mathrm{int}$.%
\footnote{Here in \eqref{eq:3pldf_S_s_relation_explicit} and \eqref{eq:3pldf_S_s_relation}, unlike in \eqref{eq:3pldf_v_S_relation_explicit} and \eqref{eq:3pldf_v_S_relation}, the product $\prod_{e \in \mathsf{P}_{i \to k}}$ is ordered according to $\mathsf{P}_{i \to k}$ where the first element is in the leftmost position.
}
\begin{align}
    \label{eq:3pldf_S_s_relation}
    \vec{S} =&\ \hat{C}_\mathrm{inv} \vec{s},
    \qquad
    \vec{S}^\mathrm{int} = \hat{C}_\mathrm{inv}^\mathrm{int} \vec{s}
\end{align}
where
\begin{align*}
    \left[\hat{C}_\mathrm{inv} \right]_{ij,k} \coloneqq& \
    \begin{cases}
        \mathbf{0}, & \text{if }(i, j) \notin \mathsf{P}_{0\rightarrow k}, \\
        -\prod_{e\in \mathsf{P}_{i\rightarrow k}} (G_{e,2}^\top \otimes G_{e,1}), & \text{otherwise.} 
    \end{cases}
    \nonumber \\
    \left[\hat{C}_\mathrm{inv}^\mathrm{int} \right]_{ij,k} \coloneqq&\ 
    \begin{cases}
        \mathbf{0}, & \text{if }(i, j) \notin \mathsf{P}_{0\rightarrow k}, \\
        \begin{aligned}
            &-\bigl((G_{ij,2}^\mathrm{int})^\top \otimes G_{ij,1}^\mathrm{int}\bigr)
            \\
            &\,\,\,\, \textstyle\prod_{e\in \mathsf{P}_{j\rightarrow k}} (G_{e,2}^\top \otimes G_{e,1}),
        \end{aligned}
        &\text{otherwise.}
    \end{cases}
    \nonumber \\
    \vec{s} \coloneqq&\ \col\left(\operatorname{vec}(s_1), \dots, \operatorname{vec}(s_{|N|})\right) \in \mathbb{C}^{9|N|}
    \nonumber \\
    \vec{s}_H \coloneqq&\ \col\left(\operatorname{vec}(s_1^\mathsf{H}), \dots, \operatorname{vec}(s_{|N|}^\mathsf{H})\right) \in \mathbb{C}^{9|N|}
    \nonumber
\end{align*}

Finally, KCL at the root gives the root node injection.
\begin{subequations}    
\begin{align}
    \operatorname{vec}(s_0) =&\ \hat{c}_\text{root} \hat{C}_\mathrm{inv}\vec{s} 
    \\
    [\hat{c}_\text{root}]_{ij} \coloneqq&\ 
    \begin{cases}
        \mathbb{I}_9, & \text{if }i = 0, \\ 
        \mathbf{0}, & \text{otherwise}.
    \end{cases}
\end{align}
    \label{eq:3pldf_s0_s_relation}
\end{subequations}

\subsection{Closed-form linear solution}

We can now combine the nodal voltage and branch power solutions in the previous subsections \eqref{eq:3pldf_v_S_relation}, \eqref{eq:3pldf_S_s_relation}, and \eqref{eq:3pldf_s0_s_relation} to obtain the three-phase linear DistFlow model:
\begin{subequations}    
\begin{align}
    \vec{v} =& \
    \hat{C}_0 \operatorname{vec}(v_0)
    + \left(Z \vec{s} + Z_H \vec{s}_H \right)
    \label{eq:3pldf_v_s_relation_final} \\
    \vec{S} =&\ \hat{C}_\mathrm{inv} \vec{s}
    ,\qquad \operatorname{vec}(s_0) = \hat{c}_\text{root} \hat{C}_\mathrm{inv}\vec{s} 
    \label{eq:3pldf_S_s_relation_final}
    \intertext{where}
    Z \coloneqq&\ \hat{C}_\mathrm{inv}^\mathrm{tr} D_z \hat{C}_\mathrm{inv}^\mathrm{int}, \qquad
    Z_H \coloneqq \hat{C}_\mathrm{inv}^\mathrm{tr} D_{z_H} \hat{C}_\mathrm{inv}^\mathrm{int}
    \label{eq:Z_ZH_def}
\end{align}
\label{eq:3pldf_final}%
\end{subequations}%
\appendixnote{A three-bus example in Appendix~\ref{appendix:3bus_example} illustrates the construction of these parameters. }%
In practical applications, we may only have access to the nodal power injections $p_k, q_k$ but not the voltage phasors $V_k$ or current phasors $I_k$. In this case, only the diagonal entries of $s_k$ are known. To fill in the missing angle information, we can apply the balanced voltage assumption\appendixnote{~\ref{ass:bva} (Appendix~\ref{appendix:angle_info})}.
If the voltage phase angles are not needed, then the off-diagonal entries of $v_k$ can be discarded from the solution \eqref{eq:3pldf_final}. Notice that \eqref{eq:3pldf_final} is in terms of complex variables. By applying the balanced voltage assumption and discarding the off-diagonal entries of $v_k$ in the solution, we obtain a model in terms of real quantities only\appendixnote{ (Appendix~\ref{appendix:3pldf_real})}.
For a network consisting of three-phase lines only (i.e., with no transformers) and balanced voltages, \eqref{eq:3pldf_final} reduces to \cite{gan_convex_2014} as a special case\appendixnote{ (Appendix~\ref{appendix:gan_special_case})}. For a symmetric network under balanced operating conditions, \eqref{eq:3pldf_final} reduces to single-phase LinDistFlow as a special case.

\section{Special Cases and Structural Properties}
\label{sec:specialcases}

\subsection{Reduction to single-phase LinDistFlow}
\label{sec:1p_reduction}

We show that the proposed three-phase LinDistFlow reduces to the
classical single-phase LinDistFlow model under balanced operation, i.e., all
variables are positive-sequence and the network is composed of symmetric components:

\assump[balanced]{ \textbf{Balanced system.} All currents and voltages are in positive sequence, and each component's series impedance matrix has a common diagonal entry and a common off-diagonal entry.}

Define the unitary symmetric-components transform $F$, which maps sequence coordinates to phase coordinates.
\begin{align*}
F \;\coloneqq\; \frac{1}{\sqrt{3}}
\begin{bmatrix}
\mathbf{1} & \alpha_{+} & \alpha_{-}
\end{bmatrix}
=
\frac{1}{\sqrt{3}}
\begin{bmatrix}
1 & 1 & 1 \\
1 & \alpha & \alpha^{2} \\
1 & \alpha^{2} & \alpha
\end{bmatrix},
\end{align*}
where $\mathbf{1} \coloneqq (1,\,1,\,1)$, $\alpha_{+} \coloneqq (1,\,\alpha,\,\alpha^{2})$, $\alpha_{-} \coloneqq (1,\,\alpha^{2},\,\alpha)$, and $\alpha \coloneqq e^{-\mathrm{i}2\pi/3}$.
Note that $F^{-1} = F^{\mathsf{H}}$.
For any three-phase quantity, such as the bus voltage
$V_j \in \mathbb{C}^3$ at bus~$j$, its representation in the sequence frame, ordered as $0{+}{-}$, is
\[
V_j^{\mathrm{seq}} \;\coloneqq\; F^{\mathsf{H}} V_j,
\qquad
V_j = F V_j^{\mathrm{seq}} .
\]
For squared quantities, we have
\[
v_j = F v_j^{\mathrm{seq}} F^{\mathsf{H}},
\qquad
S_{jk} = F S_{jk}^{\mathrm{seq}} F^{\mathsf{H}}.
\]

We now substitute the sequence variables into the generalized branch models
\eqref{eq:gen_branch_model} and simplify by left- and right-multiplying by
$F^{\mathsf{H}}$ and $F$, respectively. In the following, we show the derivation for lines and $\Delta Y$ transformers. The derivation for other transformer types is analogous.
For lines, 
\begin{align}
v_j^{\mathrm{seq}} - v_k^{\mathrm{seq}}
&=
S_{jk}^{\mathrm{seq}} \bigl(F^{\mathsf{H}} \hat{z}_{jk}^s F\bigr)^{\mathsf{H}}
+
\bigl(F^{\mathsf{H}} \hat{z}_{jk}^s F\bigr)
\bigl(S_{jk}^{\mathrm{seq}}\bigr)^{\mathsf{H}} .
\label{eq:seq_line}
\end{align}
For $\Delta Y$ transformers, we have
\begin{align}
& \bigl(F^{\mathsf{H}}\Gamma F\bigr)\, v_j^{\mathrm{seq}}\, \bigl(F^{\mathsf{H}}\Gamma^\top F\bigr)
- a_{jk}^2\, v_k^{\mathrm{seq}} \nonumber \\
&=
\frac{1}{3}\,
\bigl(F^{\mathsf{H}}\Gamma F\bigr)\, S_{jk}^{\mathrm{seq}}\, \bigl(F^{\mathsf{H}}\Gamma^\top F\bigr)\,
\bigl(F^{\mathsf{H}} \hat{z}_{jk}^s F\bigr)^{\mathsf{H}}
\nonumber\\
&
+
\frac{1}{3}\,
\bigl(F^{\mathsf{H}} \hat{z}_{jk}^s F\bigr)\,
\bigl(F^{\mathsf{H}}\Gamma F\bigr)\, \bigl(S_{jk}^{\mathrm{seq}}\bigr)^{\mathsf{H}}\,
\bigl(F^{\mathsf{H}}\Gamma^\top F\bigr).
\label{eq:seq_DY}
\end{align}

Assume a balanced system \ref{ass:balanced}. Then
\begin{align*}
V_j^{\mathrm{seq}} &= \bigl(0,\ V_j^{+},\ 0\bigr),
&I_{jk}^{\mathrm{seq}} &= \bigl(0,\ I_{jk}^{+},\ 0\bigr), \\
v_j^{\mathrm{seq}} &= \Diag(0,\ v_j^{+},\ 0),
&S_{jk}^{\mathrm{seq}} &= \Diag(0,\ S_{jk}^{+},\ 0).
\end{align*}
Define the positive-sequence squared voltage $v_j^{+} \coloneqq |V_j^{+}|^2$ and power
$S_{jk}^{+} \;\coloneqq\; V_j^{+}\,\overline{I_{jk}^{+}}$.
For a series impedance, where the diagonal entries are equal to each other (and similarly for off-diagonal entries), we have
\begin{align*}
F^{\mathsf{H}} \hat{z}_{jk}^s F
=
\Diag\bigl(\hat{z}_{jk}^\mathrm{diag} + 2 \hat{z}_{jk}^{\text{off}},\ \hat{z}_{jk}^\mathrm{diag} - \hat{z}_{jk}^{\text{off}},\ \hat{z}_{jk}^\mathrm{diag} - \hat{z}_{jk}^{\text{off}}\bigr),
\end{align*}
and we denote $\hat{z}_{jk}^{+} \coloneqq \hat{z}_{jk}^\mathrm{diag} - \hat{z}_{jk}^{\text{off}}$.
Finally, note also that
\begin{align*}
F^{\mathsf{H}} \Gamma F
&= \Diag\bigl(0,\ 1-\alpha,\ 1-\alpha^{2}\bigr), \\
F^{\mathsf{H}} \Gamma^\top F
&= \Diag\bigl(0,\ 1-\alpha^{2},\ 1-\alpha\bigr).
\end{align*}

We now substitute the above expressions and simplify by taking the center entry of the $3\times 3$ matrix equations. 
For lines,
\begin{align*}
v_j^{+}-v_k^{+}
=
S_{jk}^{+}\overline{\hat{z}_{jk}^{+}}
+
\hat{z}_{jk}^{+}\overline{S_{jk}^{+}}
=
2\,\Re\!\left(\overline{\hat{z}_{jk}^{+}}S_{jk}^{+}\right).
\end{align*}
For $\Delta Y$ transformers, using $(1-\alpha)(1-\alpha^{2})=|1-\alpha|^{2}=3$,
\begin{align*}
3\,v_j^{+}-a_{jk}^{2}v_k^{+}
&=
2\,\Re\!\left(\overline{\hat{z}_{jk}^{+}}S_{jk}^{+}\right).
\end{align*}

With the zero entries of the matrix equations eliminated, we obtain a scalar positive-sequence LinDistFlow
voltage-drop equation on every branch. Together with the
positive-sequence power-balance equation, this recovers the standard
single-phase LinDistFlow model, which fully characterizes the system under
balanced conditions.
Stated in vectorized form, the single-phase LinDistFlow model (with transformers) is
\begin{subequations}
\label{eq:1p_ldf_xfmr.all}
\begin{align}
\label{eq:1p_ldf_xfmr}
 v &= -\hat{C}_{\mathrm{tr}}^{-\top} c_0 v_0 + 2 (R_{\mathrm{tr}} p + X_{\mathrm{tr}} q)\\
 S &= \hat{C}^{-1} s, \qquad
 s_0 = -\bm{1}^{\top} s %
\label{eq:1p_ldf_xfmr_S_sol}
\end{align}
where, dropping the superscript $+$ from the positive-sequence quantities above, 
$v_0 \in \mathbb{R}$ and $s_0 \in \mathbb{C}$ are the squared voltage and power injection at the root node, and
\begin{align*}
s & \coloneqq (s_j: j \in N) \eqqcolon p + \mathrm{i}\, q , & v & \coloneqq (v_j: j \in N) 
\\
S & \coloneqq (S_{jk}: (j,k) \in E)
\\
D_r & \coloneqq \Diag(\Re(\hat{z}_{jk}): (j,k) \in E), & R_{\mathrm{tr}} & \coloneqq \hat{C}_{\mathrm{tr}}^{-\top} D_r \hat{C}^{-1}
\\
D_x & \coloneqq \Diag(\Im(\hat{z}_{jk}): (j,k) \in E), & X_{\mathrm{tr}} & \coloneqq \hat{C}_{\mathrm{tr}}^{-\top} D_x \hat{C}^{-1}
\\
\hat{C}_+ & \coloneqq \max(\hat{C}, 0), & \hat{C}_- & \coloneqq \max(-\hat{C}, 0)
\\
T & \coloneqq \Diag(a_{jk}: (j,k) \in E), & \hat{C}_{\mathrm{tr}}^\top & \coloneqq \hat{C}_+^\top - T^2 \hat{C}_-^\top.
\end{align*}
\end{subequations}
Here $C \in \{-1, 0, 1\}^{|\overline{N}| \times |E|}$ is the incidence matrix, with $[C]_{i,jk}$ equal to $1$ if $i = j$, $-1$ if $i = k$, and $0$ otherwise. Its row for the root node is $c_0^\top$, and its remaining rows form the reduced incidence matrix $\hat{C} \in \{-1, 0, 1\}^{|N| \times |E|}$, i.e., $C = \begin{bmatrix} c_0 & \hat{C}^\top \end{bmatrix}^\top$. Since the network is radial, $|E| = |N|$ and $\hat{C}$ is invertible.
$T$ denotes the diagonal matrix of turns ratios,%
\footnote{Note that a factor of 3 is needed for $\Delta Y$, $Y\Delta$, and $\Delta\Delta$ transformers, which is absorbed into the corresponding impedances and turns ratios to simplify notation.}
$\hat{C}_+, \hat{C}_-$ are the positive and negative parts of $\hat{C}$, $D_r, D_x, T \in \mathbb{R}^{|E| \times |E|}$, and $R_{\mathrm{tr}}, X_{\mathrm{tr}} \in \mathbb{R}^{|N| \times |N|}$. The inverse of $\hat{C}_{\mathrm{tr}}^{\top}$ exists and is given by:
\begin{align}
\left[\hat{C}_{\mathrm{tr}}^{-\top} \right]_{i,jk} & \ = \ \left\{ \begin{array}{lcl}
- \prod_{e \in \mathsf{P}_{j\rightarrow i}}a_e^{-2} & & (j, k) \in \mathsf{P}_{0\rightarrow i}  \\
0 & & (j, k) \notin \mathsf{P}_{0\rightarrow i}
\end{array} \right.
\label{eq:1p_C_tr_Tinv}
\end{align}

\subsection{Structural properties: single-phase}
\subsubsection{Branch power solution}
In \eqref{eq:1p_ldf_xfmr_S_sol}, the branch power flow $S_{jk}$ is simply the sum of nodal withdrawals in its subtree $\mathsf{T}_k$,
\begin{equation}
    S = \hat{C}^{-1} s \qquad\Leftrightarrow \qquad S_{jk} = -\sum_{i\in \mathsf{T}_k}{s_i}.
    \label{eq:1p_branch_pwr}
\end{equation}

\subsubsection{Nodal voltage solution}
\label{sec:1p_nodal_voltage}
In \eqref{eq:1p_ldf_xfmr}, the real and reactive power injections $p, q$ are related 
to $v$ via $R_{\mathrm{tr}}, X_{\mathrm{tr}}$. 
Notice that $\hat{C}_{\mathrm{tr}}^{-\top}$ can be further decomposed as%
\footnote{For notational simplicity, we set $S_{\text{base}} \coloneqq 1$. Without transformers, i.e., $a_e = 1$ for all $e \in E$, $\hat{C}_{\mathrm{tr}}^{-\top} = \hat{C}^{-\top}$.}
\begin{align*}
    \hat{C}_{\mathrm{tr}}^{-\top} & =  \Diag(V_{\text{base}})^2 \hat{C}^{-\top} \Diag(Z_{\text{base}})^{-1} \\
    V_{\text{base}}
        & \coloneqq  [V_{\text{base},j}]_{j\in N},\ V_{\text{base},j}
        \coloneqq V_0^\mathrm{nom} \,{\textstyle\prod_{e \in \mathsf{P}_{0\rightarrow j}}}\, a_{e}^{-1}
        \\
    Z_{\text{base}} 
        & \coloneqq [Z_{\text{base},jk}]_{(j,k)\in E} 
        \coloneqq [V_{\text{base},j}^2]_{(j,k)\in E}
\end{align*}
where $V_0^\mathrm{nom}$ is the nominal voltage at the root node.
Substitute $\hat{C}_{\mathrm{tr}}^{-\top}$ into $R_{\mathrm{tr}}, X_{\mathrm{tr}}$, and the bracketed terms below equal the $R$ and $X$ matrices for the per-unit system, thus establishing equivalence to the per-unit system:
\begin{align*}
    R_{\mathrm{tr}} 
    & =  \Diag(V_{\text{base}})^2 [\hat{C}^{-\top} \Diag(Z_{\text{base}})^{-1} D_r \hat{C}^{-1}] \\
    X_{\mathrm{tr}} 
    & =  \Diag(V_{\text{base}})^2 [\hat{C}^{-\top} \Diag(Z_{\text{base}})^{-1} D_x \hat{C}^{-1}].
\end{align*}

Together, each term of $R_{\mathrm{tr}}, X_{\mathrm{tr}}$ carries an explicit physical meaning. At a high level, $\hat{C}^{-1}$ computes the branch power flows by summing the nodal power withdrawals in each branch's subtree. $D_r, D_x$ are the resistance/reactance for each branch. $\Diag(Z_{\text{base}})^{-1}$ maps them into per-unit values. $\hat{C}^{-\top}$ computes the nodal voltage drops by summing the branch voltage drops along the path from the root to each node. $\Diag(V_{\text{base}})^2$ maps per-unit voltage into actual voltage.\appendixnote{ Appendix~\ref{appendix:pu_equivalence} shows the same equivalence for the nonlinear DistFlow model.}

Moreover, we can interpret $R_{\mathrm{tr}}$ (similarly for $X_{\mathrm{tr}}$) through a reduced Laplacian matrix $\hat{L} \coloneqq \hat{C} D_r^{-1} \Diag(Z_{\text{base}}) \hat{C}^\top$. Then $R_{\mathrm{tr}} = \Diag(V_{\text{base}})^2 \hat{L}^{-1}$. The $ij$-th entry of $R_{\mathrm{tr}}$ is the sum of the scaled branch resistances in the shared path $\mathsf{P}_{0\rightarrow i} \cap \mathsf{P}_{0\rightarrow j}$.
These properties follow exactly from the single-phase LinDistFlow model without transformers \cite[Sec.~5.5]{low_power_2025}.

\subsubsection{Root node voltage reference}
In \eqref{eq:1p_ldf_xfmr}, the first term on the right-hand side describes the effect of root node voltage $v_0$ on all other nodes in the network. Without transformers, $-\hat{C}^{-\top} c_0 = \bm{1}$ and the relation is simple: a change in root node voltage produces the same change in all other nodes.
With transformers, $v_0$ and $v$ are related by $-\hat{C}_{\mathrm{tr}}^{-\top}c_0$, which represents the product of the squared inverse turns ratios along the path $\mathsf{P}_{0\rightarrow k}$ for each node $k$.

\subsection{Structural properties: three-phase}
\subsubsection{Branch power solution}
In single-phase LinDistFlow, \eqref{eq:1p_branch_pwr} implies that the branch power for branch $(i,j)$ is simply the sum of nodal withdrawals in its subtree $\mathsf{T}_j$. A generalization of this property holds in three-phase, where the branch power still only depends on the injections in its subtree, but the sum is replaced by a linear combination of nodal injections, which are multiplied by matrix coefficients to account for the effect of $\Delta$ connections \eqref{eq:3pldf_S_s_relation_final}. In the special case that the three-phase network has no $\Delta$ connections, $\hat{C}_\mathrm{inv} = \hat{C}^{-1}\otimes \mathbb{I}_9$.

\subsubsection{Nodal voltage solution}
Nodal power injections are related to nodal voltages via $Z$ and $Z_H$ \eqref{eq:Z_ZH_def}.
Analogous to single-phase, each term of $Z$ and $Z_H$ has a physical interpretation. 
$\hat{C}_\mathrm{inv}^\mathrm{int}$ maps nodal power injections to branch power flows. $D_z, D_{z_H}$ map branch power flows to voltage drops. $\hat{C}_\mathrm{inv}^\mathrm{tr}$ computes the nodal voltage drops from branch voltage drops along the path from the root to each node.

The sparsity structure of $\hat{C}_\mathrm{inv}^\mathrm{int}$ (and $\hat{C}_\mathrm{inv}^\mathrm{tr}$) follows directly from the sparsity of $\hat{C}^{-1}$ (and $\hat{C}^{-\top}$), i.e., the $ij$-th block is nonzero if and only if the $ij$-th entry of $\hat{C}^{-1}$ (and $\hat{C}^{-\top}$) is nonzero, respectively. While in the single-phase case without transformers, the nonzero entry is simply the scalar $-1$, in the three-phase case, the nonzero block is a $9\times 9$ matrix that accounts for the effect of $\Delta$ connections and transformers.

Again, the nodal voltage $v_i$ only depends on the branch powers and branch parameters in the path from the root to node $i$. This is captured in the sparsity (i.e., zero blocks) of the $\hat{C}_\mathrm{inv}^\mathrm{tr}$ matrix in \eqref{eq:3pldf_v_S_relation}. Moreover, a similar graph Laplacian structure holds for $Z$ and $Z_H$, but the effect of $s_k$ on $v_j$ is modified by the presence of $\Delta$ connections and transformers. Due to the sparsity of $\hat{C}_\mathrm{inv}^\mathrm{tr}$ and $\hat{C}_\mathrm{inv}^\mathrm{int}$ in \eqref{eq:3pldf_v_S_relation}, \eqref{eq:3pldf_S_s_relation}, \eqref{eq:Z_ZH_def}, the
$(j,k)$-th block of $Z$ (similarly for $Z_H$) can be expressed as
\begin{align*}
    [Z]_{j,k} =&\ \sum_{e\in E} \left[\hat{C}_\mathrm{inv}^\mathrm{tr}\right]_{j,e} [D_z]_{e,e} \left[\hat{C}_\mathrm{inv}^\mathrm{int}\right]_{e,k}
    \\
    =&\ \sum_{e\in \mathsf{P}_{0\rightarrow j} \cap \mathsf{P}_{0\rightarrow k}}
        \left[\hat{C}_\mathrm{inv}^\mathrm{tr}\right]_{j,e} [D_z]_{e,e} \left[\hat{C}_\mathrm{inv}^\mathrm{int}\right]_{e,k}.
\end{align*}

\section{Numerical Studies}
\label{sec:numerical}

We compare various linear DistFlow models against the nonlinear branch flow model on radial distribution circuits. We see from empirical results that the proposed model significantly reduces modeling error in the presence of $\Delta$ connections and phase imbalances. In particular, we compare the single-phase LinDistFlow \cite{baran_optimal_1989}, the three-phase LinDistFlow \cite{gan_convex_2014}, and our generalized three-phase LinDistFlow against the ground-truth branch flow model. For the single-phase model, we reduce the three-phase systems to a single-phase equivalent by taking the positive-sequence component 
\appendixnote{(Section~\ref{sec:1p_reduction} and Appendix~\ref{appendix:seq_models}) }%
and averaging the power injections across the three phases, and its solution is compared per-phase against the three-phase ground-truth solution.
The model in \cite{gan_convex_2014} does not include transformers. We extend \cite{gan_convex_2014} to include $YY$ transformers, with all transformer types treated as their $YY$ equivalents for this model.
In doing so, we make our best effort to preserve numerical accuracy in previous works for a fair comparison.\appendixnote{ Details are given in Appendix~\ref{appendix:gan_special_case}.}
Our model takes advantage of the available phase angle information in the nodal injections. Even given only the injections $p_k, q_k$ (``no phase input'' in Table~\ref{tab:exp_radial_circuits}), the numerical performance is generally preserved, particularly for voltages.\appendixnote{ This is explored in detail in Appendix~\ref{appendix:angle_info}.}

\subsection{A \texorpdfstring{$\Delta Y$}{Delta-Y} transformer}
\begin{figure*}[!ht]
    \centering
    \captionsetup[subfloat]{farskip=0pt}%
    \subfloat[Secondary-side voltage magnitude]{
        \includegraphics[width=0.48\textwidth,trim=0 7 0 7,clip]{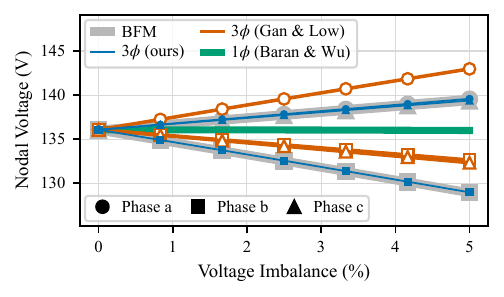}
    }
    \hfill    
    \subfloat[Primary-side branch real power]{
        \includegraphics[width=0.48\textwidth,trim=0 7 0 7,clip]{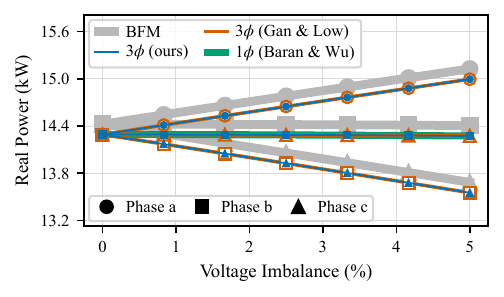}
        \label{fig:exp_branch_P_case3}
    }
    \caption{Comparison of model performance on a $\Delta Y$ transformer at varying phase imbalance.}
    \label{fig:exp_2_bus}
\end{figure*}

First consider a single $\Delta Y$ transformer, which is common in medium-low voltage systems. We use a 100~kVA, 2.4~kV/240~V (line-to-line) transformer with 5\% series impedance, and an X/R ratio of 3.
We study the modeling accuracy across operating conditions: starting from a balanced operating point at 50\% loading, we introduce a negative-sequence component of up to 5\% in the root node voltage.

Fig.~\ref{fig:exp_2_bus} shows that for the $\Delta Y$ transformer, the three-phase LinDistFlow model with complex variables proposed in this work is the most accurate linear model. While all linear models produce the same result under balanced operation, the three-phase model by \cite{gan_convex_2014} fails to capture the effect of the $\Delta$ winding when phase imbalance increases, and the single-phase model only describes the average behavior of the three phases.
In Fig.~\ref{fig:exp_2_bus}(b), \cite{gan_convex_2014} matches our real power flows but with phases b and c swapped: its $YY$ equivalent maps each secondary phase to the same primary phase.\appendixnote{ Appendix~\ref{appendix:two_bus_cases} repeats this test with other kinds of imbalance.}

\subsection{Radial distribution systems}

\begin{figure*}[!ht]
    \centering
    \captionsetup[subfloat]{farskip=0pt}%
    \subfloat[Nodal voltage]{
        \includegraphics[width=0.48\textwidth,trim=0 7 0 7,clip]{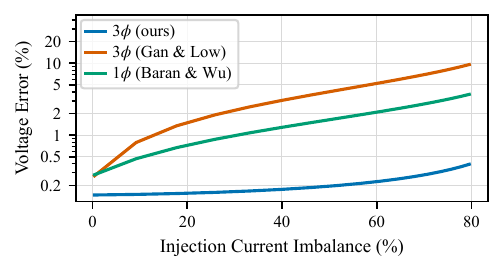}
    }
    \hfill
    \subfloat[Branch power]{
        \includegraphics[width=0.48\textwidth,trim=0 7 0 7,clip]{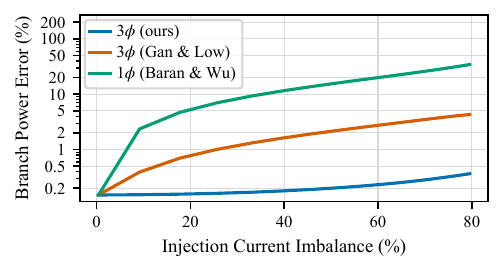}
    }
    \caption{Mean model error on the IEEE 123-bus system as load imbalance increases.}
    \label{fig:exp_imbalance_sweep}
    \ifthenelse{\boolean{withappendix}}{}{\vspace{-8pt}}%
\end{figure*}

\nocite{kersting_radial_1991,schneider_analytic_2018}%
\makeatletter\appendixnote{\global\@dbltopnum\m@ne}\makeatother%
\ifthenelse{\boolean{withappendix}}{\begin{table*}[!t]}{\begin{table*}[!hb]}%
    \centering
    \footnotesize
    \setlength{\tabcolsep}{3pt}
    \renewcommand{\arraystretch}{1.15}
    \caption{Summary of Model Error on Test Systems (Best Results in Bold)}
    \label{tab:exp_radial_circuits}
    \begin{tabular}{cccccccccc}
        \hline
        \multirow{3}{*}{Test system} & \multirow{3}{*}{\shortstack{Current\\imbalance\\(\%)}}
        & \multicolumn{8}{c}{Mean/Maximum Error (\%)}
        \\
        & & \multicolumn{4}{c}{Nodal Voltage} & \multicolumn{4}{c}{Branch Power}
        \\[-4pt]
        \cmidrule(lr){3-6}\cmidrule(lr){7-10}
        & & \shortstack{1$\phi$}
        & \shortstack{3$\phi$ \cite{gan_convex_2014}}
        & \shortstack{3$\phi$ (ours)}
        & \shortstack{3$\phi$ (ours,\\no phase input)}
        & \shortstack{1$\phi$}
        & \shortstack{3$\phi$ \cite{gan_convex_2014}}
        & \shortstack{3$\phi$ (ours)}
        & \shortstack{3$\phi$ (ours,\\no phase input)}
        \\
        \hline
        \multirow[t]{2}{*}{IEEE 13-bus}
        & 35.7 & 0.92/3.26 & 2.08/4.42 & 0.36/\textbf{0.65} & \textbf{0.32}/0.68 & 15.59/66.86 & 5.38/29.47 & \textbf{1.27/3.76} & 1.31/3.78 \\
        & 67.7 & 1.78/5.70 & 1.60/7.17 & \textbf{0.10/0.34} & 0.11/0.36 & 25.88/66.83 & 12.27/40.36 & \textbf{0.82}/3.83 & 0.94/\textbf{3.80} \\
        \multirow[t]{2}{*}{IEEE 34-bus}
        & 19.3 & 0.43/1.17 & 0.47/1.86 & \textbf{0.18}/0.33 & \textbf{0.18/0.32} & 12.94/66.85 & 3.36/26.75 & \textbf{0.86}/2.29 & 0.87/\textbf{2.18} \\
        & 64.4 & 0.95/4.03 & 1.51/3.13 & \textbf{0.07/0.29} & 0.08/0.30 & 23.67/66.88 & 16.32/59.22 & \textbf{0.58}/2.37 & 0.85/\textbf{2.36} \\
        \multirow[t]{2}{*}{IEEE 123-bus}
        & 76.0 & 0.69/1.90 & 1.43/3.51 & \textbf{0.17}/0.26 & \textbf{0.17/0.25} & 27.17/66.99 & 1.14/10.23 & \textbf{0.29}/2.14 & 0.30/\textbf{2.06} \\
        & 81.7 & 3.03/7.12 & 7.83/17.19 & \textbf{0.35/0.90} & 0.41/1.00 & 36.93/67.38 & 5.32/54.55 & \textbf{0.50/4.28} & 0.64/4.48 \\
        \multirow[t]{2}{*}{SoCal 28-bus}
        & 4.0 & \textbf{0.07}/0.17 & 0.20/0.33 & \textbf{0.07/0.09} & \textbf{0.07/0.09} & 2.03/6.20 & 2.85/14.38 & \textbf{0.45/1.36} & \textbf{0.45/1.36} \\
        \cite{xie_socal_2026} & 59.5 & 0.94/2.07 & 2.64/6.34 & \textbf{0.09/0.25} & 0.10/\textbf{0.25} & 17.05/20.00 & 21.86/40.02 & \textbf{0.55/2.81} & 0.95/2.88 \\
        Anonymous 
        & 67.4 & 0.52/2.69 & \textbf{0.19/0.34} & 0.20/\textbf{0.34} & \textbf{0.19/0.34} & 44.49/67.24 & \textbf{0.48}/3.09 & \textbf{0.48/1.94} & \textbf{0.48}/2.05 \\
        distribution circuit
        & 74.6 & 1.58/5.50 & 0.16/2.07 & \textbf{0.08/0.29} & 0.09/0.30 & 49.37/67.11 & 1.05/27.10 & \textbf{0.31}/3.21 & \textbf{0.31/3.16} \\
        \hline
    \end{tabular}
\end{table*}

We compare our work and existing models against the branch flow model on a variety of unbalanced radial distribution systems, including the IEEE 13-bus, 34-bus, and 123-bus systems \cite{kersting_radial_1991, schneider_analytic_2018}, as well as two real-world distribution systems, namely \cite{xie_socal_2026} and a 1000-bus distribution circuit.
To better illustrate the difference between models, we introduce several $\Delta Y$ transformers in the IEEE test systems.
Numerical results are provided in Table~\ref{tab:exp_radial_circuits}, which reports the mean and maximum of the normalized absolute error.%
\footnote{The voltage error is $\bigl||\hat{V}_k^\phi| - |V_k^\phi|\bigr| / |V_k^\phi|$ and the branch power error is $|\hat{S}_{jk}^\phi - S_{jk}^\phi| / \sum_{\phi'} |S_{jk}^{\phi'}|$, where $S_{jk}^\phi \coloneqq [S_{jk}]_{\phi\phi}$.}
The current imbalance is the fraction of the non-positive-sequence component, $\sum_{k\in N}\|I_k - \frac{1}{3}(\alpha_+^\mathsf{H} I_k)\,\alpha_+\| \,/ \sum_{k\in N}\|I_k\|$.
With minor exceptions, the proposed model has the lowest error across test cases, and the difference is greater when the phase imbalance is large.

To further isolate the effect of phase imbalance, we start from a balanced IEEE 123-bus system with all branches three-phase (every bus carries its full nominal load split equally over three phases), and then introduce phase imbalance by skewing the loads on phases a, b, and c by the factors $1+s$, $1-0.4s$, and $1-0.6s$ for $s$ from 0 to 1.6. Fig.~\ref{fig:exp_imbalance_sweep} shows the mean model error against the resulting imbalance of the nodal current injections. While all models perform similarly at zero imbalance, the error increases with imbalance for the baseline models.

\section{Conclusions}
\label{sec:conclusion}
This paper proposes a three-phase linear DistFlow model that explicitly incorporates three-phase transformers, filling a gap in existing linear power flow modeling for unbalanced three-phase distribution systems.
This is particularly relevant for DER control and planning applications.
The central technical contribution is a closed-form linear solution for the three-phase LinDistFlow model with transformers. The solution structure is analogous to that of single-phase LinDistFlow. The proposed model generalizes the model of \cite{gan_convex_2014} and reduces to single-phase LinDistFlow for balanced systems.
Numerical comparisons show that, compared to our work, the baseline LinDistFlow models introduce significant modeling error when phase imbalances and $\Delta$-connected transformers are present.

\ifthenelse{\boolean{withappendix}}{\newpage \appendices

\section*{List of Appendices}
\begin{list}{}{\setlength{\leftmargin}{1.8em}\setlength{\labelwidth}{1.3em}\setlength{\labelsep}{0.5em}\setlength{\itemsep}{0pt}\setlength{\parsep}{0pt}\setlength{\topsep}{2pt}}
\item[\ref{appendix:power_flow_models}] \hyperref[appendix:power_flow_models]{Putting This Work in Context}
\item[\ref{appendix:xfmr_shunt}] \hyperref[appendix:xfmr_shunt]{Physical Versus \texorpdfstring{$\Pi$}{Pi}-Model Admittances}
\item[\ref{appendix:pu_equivalence}] \hyperref[appendix:pu_equivalence]{Equivalence of Single-Phase DistFlow and Per-Unit Normalization}
\item[\ref{appendix:sequence}] \hyperref[appendix:sequence]{Sequence-Frame Analysis}
\item[\ref{appendix:branch_pwr}] \hyperref[appendix:branch_pwr]{Proof of Branch Power Relations and Solution}
\item[\ref{appendix:angle_info}] \hyperref[appendix:angle_info]{Unknown Phase Angles and a Real-Valued Model}
\item[\ref{appendix:monotonicity}] \hyperref[appendix:monotonicity]{Monotonicity and Loss Bounds}
\item[\ref{appendix:gan_special_case}] \hyperref[appendix:gan_special_case]{Recovering the Model of Gan and Low as a Special Case}
\item[\ref{appendix:3bus_example}] \hyperref[appendix:3bus_example]{Three-Bus Example}
\item[\ref{appendix:open_split_phase}] \hyperref[appendix:open_split_phase]{Additional Transformer Configurations}
\item[\ref{appendix:constraint_form}] \hyperref[appendix:constraint_form]{Linear-Constraint Form}
\item[\ref{appendix:two_bus_cases}] \hyperref[appendix:two_bus_cases]{Additional Two-Bus Numerical Study}
\end{list}

\section{Putting This Work in Context}
\label{appendix:power_flow_models}

\begin{figure*}[b]%
    \centering
    \includegraphics[width=\textwidth]{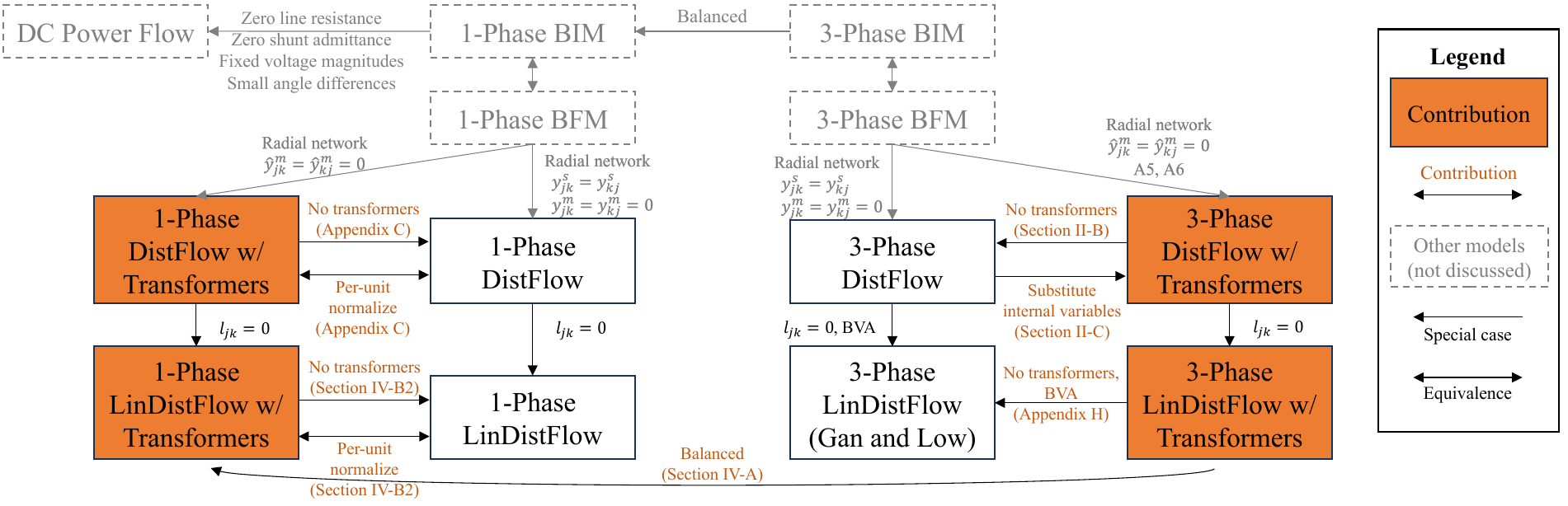}
    \caption{Summary of related power flow models and our extensions. The additional assumptions required are indicated next to each arrow, where BVA denotes the balanced voltage assumption \ref{ass:bva}. DistFlow models can also include elements with nonzero shunt admittances, which are omitted here.}
    \label{fig:power_flow_models}
\end{figure*}

\figref{fig:power_flow_models} relates the models of this paper to other power flow models. The arrows indicate the assumptions or substitutions that relate the models. For example, removing transformers from the model of Section~\ref{sec:3p_distflow_xfmr} recovers the line model \eqref{eq:3p_distflow}, while substituting internal winding variables into the line model gives the transformer branch equations. Double arrows indicate equivalence.

\section{Physical Versus \texorpdfstring{$\Pi$}{Pi}-Model Admittances}
\label{appendix:xfmr_shunt}

A branch component, i.e., a line or a transformer, is described by four $\Pi$-model (branch) parameters: the series admittance $y_{jk}^s$ in the $j\rightarrow k$ direction and the shunt admittance $y_{jk}^m$ at node $j$, and the series and shunt admittances $y_{kj}^s, y_{kj}^m$ in the $k\rightarrow j$ direction. They relate the terminal currents and voltages by
\begin{equation}
\begin{bmatrix} I_{jk} \\ I_{kj} \end{bmatrix}
=
\begin{bmatrix}
y_{jk}^s + y_{jk}^m & -y_{jk}^s \\
-y_{kj}^s & y_{kj}^s + y_{kj}^m
\end{bmatrix}
\begin{bmatrix} V_j \\ V_k \end{bmatrix} .
\label{eq:pi_model}
\end{equation}
Conversely, the admittance matrix $Y_{jk}$ of a branch, defined by $(I_{jk}, I_{kj}) = Y_{jk} (V_j, V_k)$, determines the four \emph{branch} parameters uniquely through \eqref{eq:pi_model}. They give a unified description of lines and transformers. We relate these \emph{branch} admittances to the \emph{physical} admittances of each component. We write $\hat{z}_{jk}^s = (\hat{y}_{jk}^s)^{-1}$ for the physical series impedance.

For a line, the physical model is itself a $\Pi$ circuit, with series admittance $\hat{y}_{jk}^s$ and shunt admittances $\hat{y}_{jk}^m, \hat{y}_{kj}^m$ at nodes $j$ and $k$. Hence the $\Pi$-model parameters are the physical admittances, $y_{jk}^s = y_{kj}^s = \hat{y}_{jk}^s$, $y_{jk}^m = \hat{y}_{jk}^m$ and $y_{kj}^m = \hat{y}_{kj}^m$. The same holds for a three-phase line, with $3\times 3$ admittance matrices.

A single-phase transformer consists of the winding series admittance $\hat{y}_{jk}^s$, an ideal transformer with turns ratio $a_{jk}:1$ and a core shunt admittance $\hat{y}_{kj}^m$. We place the core shunt at the primary side of the ideal transformer, where the voltage and current are the internal variables $V_k^\mathrm{int} = a_{jk} V_k$ and, since the ideal transformer is lossless, $I_{kj}^\mathrm{int} = \overline{a_{jk}}^{\,-1} I_{kj}$. The three-phase internal variables of Section~\ref{sec:3p_distflow_xfmr_branch_pwr} at node $k$ are instead on the secondary side of the ideal transformers. Eliminating $V_k^\mathrm{int}$ and $I_{kj}^\mathrm{int}$ from $I_{jk} = \hat{y}_{jk}^s (V_j - V_k^\mathrm{int})$ and $I_{kj}^\mathrm{int} = \hat{y}_{jk}^s (V_k^\mathrm{int} - V_j) + \hat{y}_{kj}^m V_k^\mathrm{int}$ gives
\begin{align*}
Y_{jk} =
\begin{bmatrix}
\hat{y}_{jk}^s & -a_{jk} \hat{y}_{jk}^s \\
-\overline{a_{jk}} \hat{y}_{jk}^s & |a_{jk}|^2 (\hat{y}_{jk}^s + \hat{y}_{kj}^m)
\end{bmatrix} ,
\end{align*}
and \eqref{eq:pi_model} yields the branch parameters
\begin{equation}
\begin{aligned}
y_{jk}^s &= a_{jk} \hat{y}_{jk}^s, \qquad y_{kj}^s = \overline{a_{jk}}\, \hat{y}_{jk}^s, \\
y_{jk}^m &= (1 - a_{jk}) \hat{y}_{jk}^s, \\
y_{kj}^m &= \overline{a_{jk}} (a_{jk} - 1) \hat{y}_{jk}^s + |a_{jk}|^2 \hat{y}_{kj}^m .
\end{aligned}
\label{eq:1p_bfm_branch_param}
\end{equation}
Even without a core shunt ($\hat{y}_{kj}^m = 0$), the $\Pi$-model shunt admittances $y_{jk}^m = (1 - a_{jk}) \hat{y}_{jk}^s$ and $y_{kj}^m = \overline{a_{jk}} (a_{jk} - 1) \hat{y}_{jk}^s$ are nonzero unless $a_{jk} = 1$. Assumption~\ref{ass:shunt} for the $\Pi$-model shunts therefore excludes transformers with $a_{jk} \neq 1$, while assumption~\ref{ass:shunt} for the physical shunts does not. A line with zero shunt admittances is the case $a_{jk} = 1$, $\hat{y}_{kj}^m = 0$ of \eqref{eq:1p_bfm_branch_param}. The single-phase (positive-sequence) equivalents of balanced three-phase transformers also have the form \eqref{eq:1p_bfm_branch_param}. Their turns ratio is real for $YY$ and $\Delta\Delta$ transformers and complex, with a phase shift of $\pm 30^\circ$, for $\Delta Y$ and $Y\Delta$ transformers. A complex $a_{jk}$ gives $y_{jk}^s \neq y_{kj}^s$, so assumption~\ref{ass:sym_admittance} fails for the $\Pi$-model admittances.

The same holds in the three-phase setting. Consider a three-phase $\Delta Y$ transformer (\figref{fig:DY_xfmr}) with diagonal winding series admittance $\hat{y}_{jk}^s \in \mathbb{C}^{3\times 3}$, core shunt admittance $\hat{y}_{kj}^m \in \mathbb{C}^{3\times 3}$ at the primary side of the ideal transformers, and real turns ratio $a_{jk}$ (assumption~\ref{ass:turnsratio}). With $V_j^\Delta = \Gamma V_j$ and $I_{jk} = \Gamma^\top I_{jk}^\Delta$ as in Section~\ref{sec:3p_distflow_xfmr_branch_voltage}, the same steps give
\begin{align*}
Y_{jk} =
\begin{bmatrix}
\Gamma^\top \hat{y}_{jk}^s \Gamma & -a_{jk} \Gamma^\top \hat{y}_{jk}^s \\
-a_{jk} \hat{y}_{jk}^s \Gamma & a_{jk}^2 (\hat{y}_{jk}^s + \hat{y}_{kj}^m)
\end{bmatrix}
\end{align*}
and the branch parameters
\begin{align*}
y_{jk}^s &= a_{jk} \Gamma^\top \hat{y}_{jk}^s,
& y_{jk}^m &= \Gamma^\top \hat{y}_{jk}^s (\Gamma - a_{jk} \mathbb{I}_3), \\
y_{kj}^s &= a_{jk} \hat{y}_{jk}^s \Gamma,
& y_{kj}^m &= a_{jk} \hat{y}_{jk}^s (a_{jk} \mathbb{I}_3 - \Gamma) + a_{jk}^2 \hat{y}_{kj}^m.
\end{align*}
Both series admittances have rank two, and $y_{jk}^s \neq y_{kj}^s$. For $Y\Delta$ and $\Delta\Delta$ transformers, the same steps give $(y_{jk}^s, y_{kj}^s) = (a_{jk} \hat{y}_{jk}^s \Gamma, a_{jk} \Gamma^\top \hat{y}_{jk}^s)$ and $y_{jk}^s = y_{kj}^s = a_{jk} \Gamma^\top \hat{y}_{jk}^s \Gamma$, respectively. Each matrix is singular because $\Gamma$ has rank two. Hence assumption~\ref{ass:nonsingulary} fails for the $\Pi$-model admittances of every transformer with a $\Delta$ connection, and assumption~\ref{ass:sym_admittance} fails for $\Delta Y$ and $Y\Delta$ transformers, although both hold for the physical admittances. This is why assumptions~\ref{ass:shunt}--\ref{ass:sym_admittance} are imposed on the \emph{physical} admittances in Section~\ref{sec:3p_distflow_xfmr}.

\section{Equivalence of Single-Phase DistFlow and Per-Unit Normalization}
\label{appendix:pu_equivalence}

A single-phase transformer consists of a series impedance $\hat{z}_{jk}^s$ and an ideal transformer with turns ratio $a_{jk}:1$ (Appendix~\ref{appendix:xfmr_shunt}). Substituting the internal variables $V_k^\mathrm{int} = a_{jk} V_k$ and $I_{kj}^\mathrm{int} = \overline{a_{jk}}^{\,-1} I_{kj}$ into the DistFlow model of \cite{baran_optimal_1989} for the series impedance gives the single-phase DistFlow model with transformers. Under assumptions \ref{ass:radial} and \ref{ass:shunt}, with \ref{ass:shunt} applied to the physical shunts, the equations for $j \in N$ and $(j,k) \in E$ are
\begin{subequations}
\label{eq:1p_distflow_xfmr}
\begin{align}
    \sum_{k : (j,k) \in E} S_{jk}
        &= \sum_{i : (i,j) \in E} \bigl( S_{ij} - \hat{z}_{ij}^s l_{ij} \bigr) + s_j,
    \label{eq:1p_df_xfmr_kcl} \\
    v_j - |a_{jk}|^2 v_k
        &= 2 \Re\bigl( \overline{\hat{z}_{jk}^s}\, S_{jk} \bigr) - |\hat{z}_{jk}^s|^2 l_{jk},
    \label{eq:1p_df_xfmr_change} \\
    v_j l_{jk}
        &= |S_{jk}|^2.
    \label{eq:1p_df_xfmr_S}
\end{align}
\end{subequations}
Without transformers, i.e., with $a_{jk} = 1$ on every branch, \eqref{eq:1p_distflow_xfmr} is the original DistFlow model of \cite{baran_optimal_1989}.
We show that, for real turns ratios $a_{jk}$, \eqref{eq:1p_distflow_xfmr} is equivalent to the original DistFlow model in per-unit variables.
We use the base voltages $V_{\text{base}} \in \mathbb{R}^{|N|}$ of Section~\ref{sec:1p_nodal_voltage}, extended by $V_{\text{base},0} \coloneqq V_0^\mathrm{nom}$ at the root, and a base power $S_{\text{base}} > 0$. The base impedance and the base current of branch $(j,k) \in E$ are
\begin{equation*}
    Z_{\text{base},jk} \coloneqq \frac{V_{\text{base},j}^2}{S_{\text{base}}}, \qquad
    I_{\text{base},jk} \coloneqq \frac{S_{\text{base}}}{V_{\text{base},j}},
\end{equation*}
so $Z_{\text{base}} \in \mathbb{R}^{|E|}$ is that of Section~\ref{sec:1p_nodal_voltage} when $S_{\text{base}} = 1$.
A tilde marks a per-unit quantity. For $j \in \overline{N}$ and $(j,k) \in E$,
\begin{align*}
    \tilde{v}_j &\coloneqq v_j / V_{\text{base},j}^2, &
    \tilde{l}_{jk} &\coloneqq l_{jk} / I_{\text{base},jk}^2, \\
    \tilde{S}_{jk} &\coloneqq S_{jk} / S_{\text{base}}, &
    \tilde{z}_{jk} &\coloneqq \hat{z}_{jk}^s / Z_{\text{base},jk}, \\
    \tilde{s}_j &\coloneqq s_j / S_{\text{base}}.
\end{align*}
Per-unit normalization removes the ideal transformers, so every branch becomes a line with series impedance $\tilde{z}_{jk}$. The original DistFlow model in per-unit variables reads, for $j \in N$ and $(j,k) \in E$,
\begin{subequations}
\label{eq:pu_distflow}
\begin{align}
    \sum_{k : (j,k) \in E} \tilde{S}_{jk}
        &= \sum_{i : (i,j) \in E} \bigl( \tilde{S}_{ij} - \tilde{z}_{ij} \tilde{l}_{ij} \bigr) + \tilde{s}_j,
    \label{eq:pu_distflow_kcl} \\
    \tilde{v}_j - \tilde{v}_k
        &= 2 \Re\bigl( \overline{\tilde{z}_{jk}}\, \tilde{S}_{jk} \bigr) - |\tilde{z}_{jk}|^2 \tilde{l}_{jk},
    \label{eq:pu_distflow_branch_v} \\
    \tilde{v}_j \tilde{l}_{jk}
        &= |\tilde{S}_{jk}|^2.
    \label{eq:pu_distflow_branch_S}
\end{align}
\end{subequations}
By the definitions of the bases and the per-unit variables,
\begin{align*}
    \tilde{z}_{jk} \tilde{l}_{jk} &= \frac{\hat{z}_{jk}^s l_{jk}}{S_{\text{base}}}, &
    \overline{\tilde{z}_{jk}}\, \tilde{S}_{jk} &= \frac{\overline{\hat{z}_{jk}^s}\, S_{jk}}{V_{\text{base},j}^2}, \\
    |\tilde{z}_{jk}|^2 \tilde{l}_{jk} &= \frac{|\hat{z}_{jk}^s|^2 l_{jk}}{V_{\text{base},j}^2}, &
    \tilde{v}_j \tilde{l}_{jk} &= \frac{v_j l_{jk}}{S_{\text{base}}^2}.
\end{align*}
Hence multiplying \eqref{eq:pu_distflow_kcl} by $S_{\text{base}}$ gives \eqref{eq:1p_df_xfmr_kcl}, and multiplying \eqref{eq:pu_distflow_branch_S} by $S_{\text{base}}^2$ gives \eqref{eq:1p_df_xfmr_S}. By the definition of $V_{\text{base}}$, $V_{\text{base},k} = V_{\text{base},j} / a_{jk}$ for every $(j,k) \in E$. Multiplying \eqref{eq:pu_distflow_branch_v} by $V_{\text{base},j}^2$ therefore gives \eqref{eq:1p_df_xfmr_change}, with $|a_{jk}|^2 = a_{jk}^2$.
Each step multiplies an equation by a positive constant, so the per-unit variables satisfy \eqref{eq:pu_distflow} if and only if the original variables satisfy \eqref{eq:1p_distflow_xfmr}.

The equivalence extends to LinDistFlow. In each model, we drop the terms involving squared current from the power balance and voltage drop under assumption~\ref{ass:lossless}, and omit the current--power identity. The LinDistFlow model of \cite{baran_optimal_1989} in per-unit variables is thus equivalent to the LinDistFlow model with transformers \eqref{eq:1p_ldf_xfmr.all}, as Section~\ref{sec:1p_nodal_voltage} shows in matrix form.

\section{Sequence-Frame Analysis}
\label{appendix:sequence}

Section~\ref{sec:specialcases} derives the sequence-frame models of lines and $\Delta Y$ transformers and relates their positive-sequence equations to single-phase LinDistFlow. Here we derive the positive-sequence models of the other transformer types and use the zero-sequence network to explain assumption~\ref{ass:span1}.
Both parts use the eigendecomposition $\Gamma = F \Lambda F^{\mathsf{H}}$, where
\begin{equation*}
\Lambda \coloneqq F^{\mathsf{H}} \Gamma F = \Diag\bigl(0,\ 1-\alpha,\ 1-\alpha^{2}\bigr)
\end{equation*}
contains the eigenvalues of $\Gamma$ on its diagonal (Section~\ref{sec:specialcases}). Since $\Gamma^\top = \Gamma^{\mathsf{H}}$, $F^{\mathsf{H}} \Gamma^\top F = \overline{\Lambda}$, and $|\Lambda|^2 \coloneqq \overline{\Lambda} \Lambda = \Diag(0, 3, 3)$ because $(1-\alpha)(1-\alpha^{2}) = 3$.

\subsection{Branch models of all transformer types}
\label{appendix:seq_models}

As in Section~\ref{sec:specialcases}, left- and right-multiplying the unified branch model \eqref{eq:gen_branch_model} by $F^{\mathsf{H}}$ and $F$, and inserting $F F^{\mathsf{H}} = \mathbb{I}_3$ between factors, maps every matrix $X$ in it to $F^{\mathsf{H}} X F$.
This replaces $v_j$, $v_k$ and $S_{jk}^\mathrm{int}$ by their sequence-frame images, $\hat{z}_{jk}^s$ by $\hat{z}_{jk}^\mathrm{seq} \coloneqq F^{\mathsf{H}} \hat{z}_{jk}^s F$, and each $A_{jk,i}$ of Table~\ref{tab:gen_branch_params} by $\mathbb{I}_3$, $\Lambda$ (for $\Gamma$) or $\overline{\Lambda}$ (for $\Gamma^\top$).
For a $\Delta$-connected primary, $S_{jk}^\mathrm{int} = S_{jk}^\Delta = \tfrac13 \Gamma S_{jk} \Gamma^\top$ under assumption~\ref{ass:span1} (Section~\ref{sec:3p_distflow_xfmr_branch_pwr}), whose image is $\tfrac13 \Lambda S_{jk}^\mathrm{seq} \overline{\Lambda}$.
For lines and $\Delta Y$ transformers, this gives \eqref{eq:seq_line} and \eqref{eq:seq_DY}. For $YY$ transformers, it gives \eqref{eq:seq_line} with $a_{jk}^2 v_k^\mathrm{seq}$ in place of $v_k^\mathrm{seq}$. For $Y\Delta$ and $\Delta\Delta$ transformers, it gives
\begin{align}
v_j^\mathrm{seq} - a_{jk}^2 \Lambda v_k^\mathrm{seq} \overline{\Lambda}
&= S_{jk}^\mathrm{seq} (\hat{z}_{jk}^\mathrm{seq})^{\mathsf{H}}
+ \hat{z}_{jk}^\mathrm{seq} (S_{jk}^\mathrm{seq})^{\mathsf{H}},
\label{eq:seq_YD} \\
\Lambda \bigl(v_j^\mathrm{seq} - a_{jk}^2 v_k^\mathrm{seq}\bigr) \overline{\Lambda}
&= \tfrac13 \Lambda S_{jk}^\mathrm{seq} \overline{\Lambda} (\hat{z}_{jk}^\mathrm{seq})^{\mathsf{H}}
\nonumber \\
&\quad + \tfrac13 \hat{z}_{jk}^\mathrm{seq} \Lambda (S_{jk}^\mathrm{seq})^{\mathsf{H}} \overline{\Lambda},
\label{eq:seq_DD}
\end{align}
respectively. Both hold for every $\hat{z}_{jk}^s$, balanced or not. The right-hand side of \eqref{eq:seq_DD} is that of \eqref{eq:seq_DY}, and \eqref{eq:seq_YD} does not use assumption~\ref{ass:span1}, since $S_{jk}^\mathrm{int} = S_{jk}$ for a $Y$-connected primary.

Under assumption~\ref{ass:balanced}, $v_j^\mathrm{seq}$, $v_k^\mathrm{seq}$, $S_{jk}^\mathrm{seq}$ and $\hat{z}_{jk}^\mathrm{seq}$ are diagonal with center entries $v_j^{+}$, $v_k^{+}$, $S_{jk}^{+}$ and $\hat{z}_{jk}^{+}$ (Section~\ref{sec:specialcases}). Since $[\Lambda X \overline{\Lambda}]_{2,2} = |1-\alpha|^2 [X]_{2,2} = 3 [X]_{2,2}$ for every $X$, the center entries of the $YY$ model, \eqref{eq:seq_YD} and \eqref{eq:seq_DD} are
\begin{equation*}
\left.
\begin{array}{ll}
v_j^{+} - a_{jk}^{2} v_k^{+} & (YY) \\[2pt]
v_j^{+} - 3 a_{jk}^{2} v_k^{+} & (Y\Delta) \\[2pt]
3 \bigl(v_j^{+} - a_{jk}^{2} v_k^{+}\bigr) & (\Delta\Delta)
\end{array}
\right\}
= 2 \Re\bigl(\overline{\hat{z}_{jk}^{+}}\, S_{jk}^{+}\bigr).
\end{equation*}
As for the $\Delta Y$ transformer in Section~\ref{sec:specialcases}, the factors of $3$ are absorbed into the series impedance and turns ratio of the single-phase model. For example, on the positive sequence a $\Delta\Delta$ transformer acts as a $YY$ transformer with impedance $\hat{z}_{jk}^{+}/3$.

\subsection{Zero-sequence network}
\label{appendix:zero_seq}

Consider a transformer with zero core shunt admittance (assumption~\ref{ass:shunt}) and equal winding admittances, i.e., $\hat{y}_{jk}^s = \hat{y}_{jk} \mathbb{I}_3$ with $\hat{y}_{jk} \in \mathbb{C}$. As in Section~\ref{sec:3p_distflow_xfmr_branch_pwr}, write $V^\mathrm{int} = W V$ and $I = W^\top I^\mathrm{int}$ at each side, with $W = \mathbb{I}_3$ for a $Y$ connection and $W = \Gamma$ for a $\Delta$ connection. The relations $V_j^\mathrm{int} - \hat{z}_{jk}^s I_{jk}^\mathrm{int} = a_{jk} V_k^\mathrm{int}$ and $I_{kj}^\mathrm{int} = -a_{jk} I_{jk}^\mathrm{int}$ there give $I_{jk}^\mathrm{int} = \hat{y}_{jk} (W_j V_j - a_{jk} W_k V_k)$, $I_{jk} = W_j^\top I_{jk}^\mathrm{int}$ and $I_{kj} = -a_{jk} W_k^\top I_{jk}^\mathrm{int}$. Hence the admittance matrix $Y_{jk}$ of Appendix~\ref{appendix:xfmr_shunt}, which maps $(V_j, V_k)$ to $(I_{jk}, I_{kj})$, is
\begin{equation*}
Y_{jk} = \hat{y}_{jk}
\begin{bmatrix}
W_j^\top W_j & -a_{jk} W_j^\top W_k \\
-a_{jk} W_k^\top W_j & a_{jk}^2 W_k^\top W_k
\end{bmatrix}.
\end{equation*}
Its sequence-frame form $Y_{jk}^\mathrm{seq} \coloneqq (\mathbb{I}_2 \otimes F^{\mathsf{H}})\, Y_{jk}\, (\mathbb{I}_2 \otimes F)$ maps $(V_j^\mathrm{seq}, V_k^\mathrm{seq})$ to $(I_{jk}^\mathrm{seq}, I_{kj}^\mathrm{seq})$. Denote it by $Y_{YY}^\mathrm{seq}$, $Y_{\Delta\Delta}^\mathrm{seq}$, $Y_{\Delta Y}^\mathrm{seq}$ and $Y_{Y\Delta}^\mathrm{seq}$ for the four transformer types. Since $F^{\mathsf{H}} \Gamma F = \Lambda$ and $F^{\mathsf{H}} \Gamma^\top F = \overline{\Lambda}$, these sequence-frame transformer models \cite[Sec.~16.4.5]{low_power_2025} are
\begin{align*}
Y_{YY}^\mathrm{seq} &= \hat{y}_{jk}
\begin{bmatrix} 1 & -a_{jk} \\ -a_{jk} & a_{jk}^2 \end{bmatrix} \otimes \mathbb{I}_3, \\
Y_{\Delta\Delta}^\mathrm{seq} &= \hat{y}_{jk}
\begin{bmatrix} 1 & -a_{jk} \\ -a_{jk} & a_{jk}^2 \end{bmatrix} \otimes |\Lambda|^2, \\
Y_{\Delta Y}^\mathrm{seq} &= \hat{y}_{jk}
\begin{bmatrix} |\Lambda|^2 & -a_{jk} \overline{\Lambda} \\ -a_{jk} \Lambda & a_{jk}^2 \mathbb{I}_3 \end{bmatrix}, \\
Y_{Y\Delta}^\mathrm{seq} &= \hat{y}_{jk}
\begin{bmatrix} \mathbb{I}_3 & -a_{jk} \Lambda \\ -a_{jk} \overline{\Lambda} & a_{jk}^2 |\Lambda|^2 \end{bmatrix}.
\end{align*}
All blocks are diagonal, so the zero-, positive- and negative-sequence components decouple. The $m$-th diagonal entries of the four blocks form the $2 \times 2$ admittance matrix of the branch in the network of sequence $m$.

The zero-sequence entry of $\Lambda$ is zero. For transformers with a $\Delta$ connection, the zero-sequence network therefore has no edge between buses $j$ and $k$. Only a shunt to ground remains on the $Y$ side, with admittance $a_{jk}^2 \hat{y}_{jk}$ at bus $k$ for $\Delta Y$ and $\hat{y}_{jk}$ at bus $j$ for $Y\Delta$ transformers, and nothing remains of a $\Delta\Delta$ transformer. Lines and $YY$ transformers keep their zero-sequence edge.
The missing edge has two implications for solving the DistFlow equations along the tree. The zero-sequence voltage cannot be propagated down the tree, and the zero-sequence current cannot be propagated up the tree. Cases 2 and 4 in Appendix~\ref{appendix:two_bus_cases} show both effects for a $\Delta Y$ transformer.

In the squared variables, the zero entry of $\Lambda$ removes the zero-sequence row and column of $v_j^\mathrm{seq}$ from \eqref{eq:seq_DY} and \eqref{eq:seq_DD}, and those of $v_k^\mathrm{seq}$ from \eqref{eq:seq_YD} and \eqref{eq:seq_DD}. Correspondingly, $A_{jk,4}^\top \otimes A_{jk,3} = \Gamma \otimes \Gamma$ is singular for $Y\Delta$ and $\Delta\Delta$ transformers, and its pseudoinverse in \eqref{eq:3pldf_v_S_relation_explicit} returns the $v_k$ whose zero-sequence row and column vanish.
Assumption~\ref{ass:span1} handles the missing edge by neglecting the zero-sequence voltages and currents. The pseudoinverses of $\Gamma$ and $\Gamma^\top$ then act as inverses, and the variables propagate along the tree through the positive- and negative-sequence networks, on which $\Lambda$ is nonsingular.

\section{Proof of Branch Power Relations and Solution}
\label{appendix:branch_pwr}

This appendix derives Table~\ref{tab:branch_pwr_lindistflow}, which expresses $S_{jk}$ and $S_{jk}^\mathrm{int}$ in terms of $S_{kj}$ for every branch type. As in Section~\ref{sec:3p_distflow_xfmr_branch_pwr}, a transformer is partitioned into its primary winding connection, series impedance, ideal transformers and secondary winding connection (\figref{fig:DY_xfmr}), and the power relations across these components are chained. A line is a series impedance only, with $a_{jk} = 1$ and $S_{jk}^\mathrm{int} = S_{jk}$.

\subsection{Power relations across the components}

\textbf{Series impedance and ideal transformers.}
Under assumption~\ref{ass:lossless}, the loss term $\hat{z}_{jk}^s l_{jk}^\mathrm{int}$ in the relation of Section~\ref{sec:3p_distflow_xfmr_branch_pwr} is dropped, which leaves $S_{jk}^\mathrm{int} = -S_{kj}^\mathrm{int}$.

\textbf{$\mathbf{Y}$ connection.}
The internal and external quantities are equal, $S_{jk}^\mathrm{Y} = S_{jk}$ and $S_{kj}^\mathrm{Y} = S_{kj}$.

\textbf{$\mathbf{\Delta}$ connection.}
The relations $V^\Delta = \Gamma V$ and $I = \Gamma^\top I^\Delta$ hold exactly.
Since $\Gamma^\top \Gamma = \Gamma \Gamma^\top = 3\mathbb{I}_3 - \bm{1}\bm{1}^\top$, the pseudoinverses are $\Gamma^\dagger = \tfrac13 \Gamma^\top$ and $(\Gamma^\top)^\dagger = \tfrac13 \Gamma$, and $\Gamma^\dagger \Gamma = (\Gamma^\top)^\dagger \Gamma^\top = \mathbb{I}_3 - \tfrac13 \bm{1}\bm{1}^\top$ is the orthogonal projection onto the orthogonal complement of $\operatorname{span}(\bm{1})$.
Under assumption~\ref{ass:span1}, this projection leaves $V$ and $I^\Delta$ unchanged, so $V = \Gamma^\dagger V^\Delta$ and $I^\Delta = (\Gamma^\top)^\dagger I$.
The DistFlow relations of Section~\ref{sec:3p_distflow_xfmr_branch_pwr} proceed from $S_{jk}$ to $S_{kj}$ and use $S_{jk}^\Delta = \tfrac13 \Gamma S_{jk} \Gamma^\top$ at the sending end and $S_{kj} = \tfrac13 \Gamma^\top S_{kj}^\Delta \Gamma$ at the receiving end. The linear relations below proceed from $S_{kj}$ to $S_{jk}$ and use the other two forms, $S_{jk} = (\Gamma^\dagger V_j^\Delta)(\Gamma^\top I_{jk}^\Delta)^\mathsf{H} = \tfrac13 \Gamma^\top S_{jk}^\Delta \Gamma$ and, likewise, $S_{kj}^\Delta = \tfrac13 \Gamma S_{kj} \Gamma^\top$.
A $\Delta$ connection changes the $3\times 3$ power matrix but preserves the total power, since $\operatorname{tr}(S_{jk}^\Delta) = (I_{jk}^\Delta)^\mathsf{H} \Gamma V_j = I_{jk}^\mathsf{H} V_j = \operatorname{tr}(S_{jk})$ holds exactly, even without assumption~\ref{ass:span1}.

\subsection{Branch power relations by branch type}

The internal power at the secondary winding is $S_{kj}^\mathrm{int} = S_{kj}$ for a $Y$ connection and $S_{kj}^\mathrm{int} = S_{kj}^\Delta = \tfrac13 \Gamma S_{kj} \Gamma^\top$ for a $\Delta$ connection. Across the series impedance and ideal transformers, $S_{jk}^\mathrm{int} = -S_{kj}^\mathrm{int}$. At the primary winding, $S_{jk} = S_{jk}^\mathrm{int}$ for a $Y$ connection and $S_{jk} = \tfrac13 \Gamma^\top S_{jk}^\mathrm{int} \Gamma$ for a $\Delta$ connection.
Chaining these steps for each branch type gives
\begin{subequations}
\label{eq:3p_branch_pwr_branch_models}
\begin{align}
&\text{Line, } Y Y\!: &
    S_{jk} &= S_{jk}^\mathrm{int} = -S_{kj}^\mathrm{int} = -S_{kj}, \\
&\Delta Y\!: &
    S_{jk}^\Delta &= -S_{kj}^\mathrm{Y} = -S_{kj}, \nonumber \\
& & S_{jk} &= \tfrac13 \Gamma^\top S_{jk}^\Delta \Gamma
    = -\tfrac13 \Gamma^\top S_{kj} \Gamma, \\
&Y \Delta\!: &
    S_{jk} &= S_{jk}^\mathrm{Y} = -S_{kj}^\Delta
    = -\tfrac13 \Gamma S_{kj} \Gamma^\top, \\
&\Delta \Delta\!: &
    S_{jk}^\Delta &= -S_{kj}^\Delta = -\tfrac13 \Gamma S_{kj} \Gamma^\top, \nonumber \\
& & S_{jk} &= \tfrac13 \Gamma^\top S_{jk}^\Delta \Gamma
    = -\tfrac19 \Gamma^\top \Gamma S_{kj} \Gamma^\top \Gamma \nonumber \\
& & &= -S_{kj} .
\end{align}
\end{subequations}
The last step for $\Delta\Delta$ transformers uses $\Gamma^\top \Gamma = 3\mathbb{I}_3 - \bm{1}\bm{1}^\top$ together with $\bm{1}^\top S_{kj} = 0$ and $S_{kj} \bm{1} = 0$, which hold under assumption~\ref{ass:span1} because $\bm{1}^\top V_k = 0$ and $\bm{1}^\top I_{kj} = 0$.
With $S_{jk}^\mathrm{int} = S_{jk}$ for lines, $YY$ and $Y\Delta$ transformers and $S_{jk}^\mathrm{int} = S_{jk}^\Delta$ for $\Delta Y$ and $\Delta\Delta$ transformers (Table~\ref{tab:gen_branch_params}), \eqref{eq:3p_branch_pwr_branch_models} gives both columns of Table~\ref{tab:branch_pwr_lindistflow}.
Conversely, under assumption~\ref{ass:span1}, solving \eqref{eq:3p_branch_pwr_branch_models} for $S_{kj}$ recovers Table~\ref{tab:branch_pwr_distflow} with $l_{jk} = 0$.

Therefore, the parameters $(G_{jk,1}, G_{jk,2})$ of \eqref{eq:3p_generalized_branch_power_model_3x3} can be chosen as
$(\mathbb{I}_3, \mathbb{I}_3)$ for lines, $YY$ and $\Delta\Delta$ transformers, $(\tfrac13 \Gamma^\top, \Gamma)$ for $\Delta Y$ transformers and $(\tfrac13 \Gamma, \Gamma^\top)$ for $Y\Delta$ transformers, and $(G_{jk,1}^\mathrm{int}, G_{jk,2}^\mathrm{int})$ as
$(\mathbb{I}_3, \mathbb{I}_3)$ for lines, $YY$ and $\Delta Y$ transformers and $(\tfrac13 \Gamma, \Gamma^\top)$ for $Y\Delta$ and $\Delta\Delta$ transformers.

\subsection{Proof of the branch power solution}
\label{appendix:proof_Ss_relation}

We prove the recursive branch power solution \eqref{eq:3pldf_S_s_relation_explicit}. Stacking it over all branches gives \eqref{eq:3pldf_S_s_relation}, and KCL at the root, $s_0 = \sum_{k : (0,k) \in E} S_{0k}$, gives \eqref{eq:3pldf_s0_s_relation}.

\begin{proof}
Define the depth of an edge as the depth of its child node, i.e., the number of edges on the path from the root to the child.
We use induction on the depth, starting from the deepest edges.
Consider an edge $(i,j)$ and assume that \eqref{eq:3pldf_S_s_relation_explicit} holds for all edges deeper than $(i,j)$, in particular for every edge $(j,m) \in E$ leaving node $j$. If $j$ is a leaf, there is no such edge, which is the base case.
KCL \eqref{eq:3p_distflow_xfmr_nodal_pwr} at node $j$ gives $S_{ji} = s_j - \sum_{m : (j,m) \in E} S_{jm}$. Substituting the inductive hypothesis for $\operatorname{vec}(S_{jm})$ yields
\begin{align*}
\operatorname{vec}(S_{ji})
    &= \operatorname{vec}(s_j) - \sum_{m : (j,m) \in E} \operatorname{vec}(S_{jm}) \\
    &= \operatorname{vec}(s_j) + \sum_{m : (j,m) \in E} \sum_{k \in \mathsf{T}_m} \\
    &\qquad \Bigl(\prod_{e \in \mathsf{P}_{j \rightarrow k}} \bigl(G_{e,2}^\top \otimes G_{e,1}\bigr)\Bigr)
        \operatorname{vec}(s_k) \\
    &= \sum_{k \in \mathsf{T}_j}
        \Bigl(\prod_{e \in \mathsf{P}_{j \rightarrow k}} \bigl(G_{e,2}^\top \otimes G_{e,1}\bigr)\Bigr)
        \operatorname{vec}(s_k),
\end{align*}
because $\mathsf{T}_j$ is the disjoint union of $\{j\}$ and the subtrees $\mathsf{T}_m$, and the empty product for $k = j$ is the identity.
Multiplying by $-(G_{ij,2}^\top \otimes G_{ij,1})$ and using the vectorized \eqref{eq:3p_generalized_branch_power_model_3x3}, $\operatorname{vec}(S_{ij}) = -(G_{ij,2}^\top \otimes G_{ij,1}) \operatorname{vec}(S_{ji})$, gives the first relation of \eqref{eq:3pldf_S_s_relation_explicit} for the edge $(i,j)$, because $\mathsf{P}_{i \rightarrow k}$ consists of $(i,j)$ followed by $\mathsf{P}_{j \rightarrow k}$, and the factor of $(i,j)$ is the leftmost one in the product.
Multiplying instead by $-((G_{ij,2}^\mathrm{int})^\top \otimes G_{ij,1}^\mathrm{int})$ gives the second relation.
This completes the induction.
\end{proof}

The closed form \eqref{eq:3pldf_v_s_relation_final} also uses $\vec{S}_H^\mathrm{int} = \hat{C}_\mathrm{inv}^\mathrm{int} \vec{s}_H$. The conjugate transpose of \eqref{eq:3p_generalized_branch_power_model_3x3} gives $\operatorname{vec}(S_{jk}^\mathsf{H}) = -(\overline{G_{jk,1}} \otimes G_{jk,2}^\mathsf{H}) \operatorname{vec}(S_{kj}^\mathsf{H})$, and likewise for $S_{jk}^\mathrm{int}$.
Every parameter chosen above is real, and $G_{jk,1}$ is a multiple of $G_{jk,2}^\top$, so $\overline{G_{jk,1}} \otimes G_{jk,2}^\mathsf{H} = G_{jk,2}^\top \otimes G_{jk,1}$, and the same holds for $G_{jk,1}^\mathrm{int}$, $G_{jk,2}^\mathrm{int}$.
Since KCL holds for the conjugate transposes as well, the proof above applies with $s_k^\mathsf{H}$ in place of $s_k$, and $\vec{S}_H^\mathrm{int} = \hat{C}_\mathrm{inv}^\mathrm{int} \vec{s}_H$ follows.

\section{Unknown Phase Angles and a Real-Valued Model}
\label{appendix:angle_info}

The three-phase LinDistFlow model \eqref{eq:3pldf_final} maps the complex matrices $s_j$ and $v_0$ to the complex matrices $v_j$, whose off-diagonal entries encode voltage phase differences.
In practice, the available measurements often give only the real and reactive power injections $p_j, q_j \in \mathbb{R}^3$, i.e., $\diag(s_j) = p_j + \mathrm{i}\, q_j$, where $\diag(M)$ denotes the vector of diagonal entries of a matrix $M$. The voltage quantities of interest are often the squared magnitudes $\diag(v_j)$.
We use the balanced voltage assumption \ref{ass:bva} to reconstruct the off-diagonal entries of $s_j$ from its diagonal and retain only the diagonal entries of $v_j$. The result is a linear model in real variables only.

\subsection{Squared voltage magnitudes}

The squared voltage magnitudes $\diag(v_j)$ are entries 1, 5 and 9 of $\operatorname{vec}(v_j)$.
Let $o \in \{0, 1\}^{3\times 9}$ select them, i.e., $[o]_{1,1} = [o]_{2,5} = [o]_{3,9} = 1$ and all other entries are zero. Then $o \operatorname{vec}(M) = \diag(M)$ and $o^\top \lambda = \operatorname{vec}(\Diag(\lambda))$ for $M \in \mathbb{C}^{3\times 3}$ and $\lambda \in \mathbb{C}^3$.
With $O \coloneqq \mathbb{I}_{|N|} \otimes o \in \mathbb{R}^{3|N|\times 9|N|}$,
\begin{equation*}
\vec{v}_\mathrm{diag} \coloneqq O \vec{v} = \col\bigl(\diag(v_1), \dots, \diag(v_{|N|})\bigr) \in \mathbb{R}^{3|N|}
\end{equation*}
keeps the diagonal entries of the solution $\vec{v}$ of \eqref{eq:3pldf_v_s_relation_final} and discards the others.

\subsection{Balanced voltage assumption}

If only $p_j$ and $q_j$ are known, the off-diagonal entries of $s_j$, which depend on the phase angles of the voltages and currents, are unknown. We fill them in with the balanced voltage assumption of \cite{gan_convex_2014}.

\assump[bva]{ \textbf{Balanced voltage.} The voltage phasors are in positive sequence, i.e., $V_j \in \operatorname{span}(\alpha_+)$ for all $j \in \overline{N}$.}

\noindent
Assumption~\ref{ass:bva} is the voltage part of assumption~\ref{ass:balanced}, and it does not restrict the currents.
Under \ref{ass:bva}, $V_j = V_j^a \alpha_+$, so each $v_j$ is determined by one magnitude,
\begin{equation*}
v_j = |V_j^a|^2 \gamma, \qquad
\gamma \coloneqq \alpha_+ \alpha_+^{\mathsf{H}} =
\begin{bmatrix}
1 & \alpha^2 & \alpha \\
\alpha & 1 & \alpha^2 \\
\alpha^2 & \alpha & 1
\end{bmatrix}.
\end{equation*}
The nodal power injection $s_j = V_j I_j^{\mathsf{H}}$ is likewise determined by its diagonal. Since $\diag(s_j) = V_j \circ \overline{I_j}$ and the entries of $\alpha_+$ have unit modulus, $V_j^a \overline{I_j} = \overline{\alpha_+} \circ \diag(s_j)$, and hence
\begin{align*}
s_j
&= \alpha_+ \bigl(V_j^a \overline{I_j}\bigr)^{\top}
= \alpha_+ \bigl(\overline{\alpha_+} \circ \diag(s_j)\bigr)^{\top} \\
&= \alpha_+ \alpha_+^{\mathsf{H}} \Diag(\diag(s_j))
= \gamma \Diag(\diag(s_j)).
\end{align*}
Since $\gamma^{\mathsf{H}} = \gamma$, also $s_j^{\mathsf{H}} = \Diag(\overline{\diag(s_j)})\, \gamma$. Fact~\ref{fact:vec_ASB} and $\operatorname{vec}(\Diag(\lambda)) = o^\top \lambda$ then give
\begin{align*}
\operatorname{vec}(s_j) &= \hat{\gamma} \diag(s_j), &
\hat{\gamma} &\coloneqq (\mathbb{I}_3 \otimes \gamma)\, o^\top, \\
\operatorname{vec}(s_j^{\mathsf{H}}) &= \hat{\gamma}_H \overline{\diag(s_j)}, &
\hat{\gamma}_H &\coloneqq (\gamma^\top \otimes \mathbb{I}_3)\, o^\top,
\end{align*}
with $\hat{\gamma}, \hat{\gamma}_H \in \mathbb{C}^{9\times 3}$. Stacking over $j \in N$,
$\vec{s} = (\mathbb{I}_{|N|} \otimes \hat{\gamma})\, \vec{s}_\mathrm{diag}$ and
$\vec{s}_H = (\mathbb{I}_{|N|} \otimes \hat{\gamma}_H)\, \overline{\vec{s}_\mathrm{diag}}$, where $\vec{s}_\mathrm{diag} \in \mathbb{C}^{3|N|}$ collects the diagonals,
\begin{equation*}
\vec{s}_\mathrm{diag} \coloneqq \col\bigl(\diag(s_1), \dots, \diag(s_{|N|})\bigr)
\eqqcolon \vec{p}_\mathrm{diag} + \mathrm{i}\, \vec{q}_\mathrm{diag}.
\end{equation*}

\subsection{Root voltage}

The model below takes $v_0$ as an input. If the root voltage phasor $V_0$ is known, $v_0 = V_0 V_0^{\mathsf{H}}$. If only $|V_0^a|$ is known, \ref{ass:bva} gives $v_0 = |V_0^a|^2 \gamma$.
If the magnitudes $|V_0| \coloneqq (|V_0^a|, |V_0^b|, |V_0^c|)$ are known and the angles are taken as balanced, i.e., $0$, $-120^\circ$ and $120^\circ$, then $V_0 = |V_0| \circ \alpha_+$ and $v_0 = \bigl(|V_0|\, |V_0|^\top\bigr) \circ \gamma$.

\subsection{Real-valued model}
\label{appendix:3pldf_real}

Substituting $\vec{s}$ and $\vec{s}_H$ in terms of $\vec{s}_\mathrm{diag}$ into \eqref{eq:3pldf_v_s_relation_final} and applying $O$ gives a linear model in the diagonal entries of $v_j$ and $s_j$. For Hermitian $v_0$, every $v_j$ is Hermitian, so $\vec{v}_\mathrm{diag}$ is real, and splitting $\vec{s}_\mathrm{diag}$ into its real and imaginary parts yields
\begin{equation}
\vec{v}_\mathrm{diag}
= \hat{C}_\mathrm{diag} \operatorname{vec}(v_0)
+ R_\mathrm{diag} \vec{p}_\mathrm{diag} + X_\mathrm{diag} \vec{q}_\mathrm{diag},
\label{eq:3pldf_real_final_vs}
\end{equation}
where $\hat{C}_\mathrm{diag} \in \mathbb{R}^{3|N|\times 9}$ and $R_\mathrm{diag}, X_\mathrm{diag} \in \mathbb{R}^{3|N|\times 3|N|}$ are
\begin{align*}
\hat{C}_\mathrm{diag} &\coloneqq O \hat{C}_0, \\
R_\mathrm{diag} &\coloneqq O \Re\bigl(Z (\mathbb{I}_{|N|} \otimes \hat{\gamma})
+ Z_H (\mathbb{I}_{|N|} \otimes \hat{\gamma}_H)\bigr), \\
X_\mathrm{diag} &\coloneqq O \Im\bigl({-Z} (\mathbb{I}_{|N|} \otimes \hat{\gamma})
+ Z_H (\mathbb{I}_{|N|} \otimes \hat{\gamma}_H)\bigr).
\end{align*}
Because $O(Z\vec{s} + Z_H\vec{s}_H)$ is real for every $\vec{s}_\mathrm{diag}$, $O Z_H (\mathbb{I}_{|N|} \otimes \hat{\gamma}_H)$ is the complex conjugate of $O Z (\mathbb{I}_{|N|} \otimes \hat{\gamma})$, so $R_\mathrm{diag} = 2 \Re(O Z (\mathbb{I}_{|N|} \otimes \hat{\gamma}))$ and $X_\mathrm{diag} = -2 \Im(O Z (\mathbb{I}_{|N|} \otimes \hat{\gamma}))$.
The branch powers follow from \eqref{eq:3pldf_S_s_relation_final} as $\vec{S} = \hat{C}_\mathrm{inv} (\mathbb{I}_{|N|} \otimes \hat{\gamma})\, \vec{s}_\mathrm{diag}$.
For the ``no phase input'' columns of Table~\ref{tab:exp_radial_circuits}, we use \eqref{eq:3pldf_real_final_vs} with $v_0 = V_0 V_0^{\mathsf{H}}$ from the root voltage phasor. The tests in Appendix~\ref{appendix:two_bus_cases} use the balanced-angle $v_0$ above.

\section{Monotonicity and Loss Bounds}
\label{appendix:monotonicity}

\subsection{Monotonicity}

In single-phase LinDistFlow with nonnegative branch resistances and reactances, $R_{\mathrm{tr}}$ and $X_{\mathrm{tr}}$ are entrywise nonnegative, so each $v_j$ is nondecreasing in $p$ and $q$ (Section~\ref{sec:1p_nodal_voltage}). Analyses of local voltage control build on such structure \cite{farivarEquilibriumDynamicsLocal2013}.
The three-phase model \eqref{eq:3pldf_final} is complex, so we study its real-valued form \eqref{eq:3pldf_real_final_vs} (Appendix~\ref{appendix:3pldf_real}). Monotonicity holds if $R_\mathrm{diag}$, $X_\mathrm{diag}$ are entrywise nonnegative. \emph{This fails in general}, because lines couple the phases~\cite{kekatos_voltage_2016} and $\Delta Y$ and $Y\Delta$ transformers mix them.

The three-bus network of Appendix~\ref{appendix:3bus_example} is a counterexample, even if its line has no mutual coupling. If $\hat{z}_{01}^s = (r + \mathrm{i}\, x)\, \mathbb{I}_3$ with $r, x \geq 0$, not both zero, and $\hat{z}_{12}^s$ is diagonal, the squared voltage magnitude of some phase at bus 2 decreases when the real or reactive power injection of another phase at bus 2 increases. Such single-phase injections violate assumption~\ref{ass:span1} at bus 2. Case 4 in Appendix~\ref{appendix:two_bus_cases} tests the effect of a zero-sequence current at the secondary bus.

\subsection{Loss bounds}
\label{appendix:loss_bounds}

In single-phase networks, neglecting the terms in squared current under assumption~\ref{ass:lossless} gives lower bounds on branch real and reactive power and upper bounds on squared voltage magnitudes when branch resistances and reactances are nonnegative~\cite[Cor.~5.5]{low_power_2025}. We extend these bounds to transformers.
Let $(v, S, l)$ solve the single-phase DistFlow model with transformers \eqref{eq:1p_distflow_xfmr} with $r_{jk} + \mathrm{i}\, x_{jk} = \hat{z}_{jk}^s$, write $S = P + \mathrm{i}\, Q$, and let $v^\mathrm{lin}$ and $S^\mathrm{lin} = P^\mathrm{lin} + \mathrm{i}\, Q^\mathrm{lin}$ solve \eqref{eq:1p_df_xfmr_kcl} and \eqref{eq:1p_df_xfmr_change} with $l = 0$ for the same $s$ and $v_0$.
For $n \in N$, let $(m,n) \in E$ denote the branch into node $n$. Applying \eqref{eq:1p_df_xfmr_kcl} over the subtree $\mathsf{T}_k$ gives $S_{jk} = S_{jk}^\mathrm{lin} + \sum_{n \in \mathsf{T}_k} \hat{z}_{mn}^s l_{mn}$, since $S_{jk}$ also supplies the losses of $(j,k)$ and of the branches below it. Subtracting the voltage drops of the two models \eqref{eq:1p_df_xfmr_change} then gives
\begin{multline*}
|a_{jk}|^2 (v_k^\mathrm{lin} - v_k) = v_j^\mathrm{lin} - v_j + |\hat{z}_{jk}^s|^2 l_{jk} \\
+ 2 \sum_{n \in \mathsf{T}_k \setminus \{k\}} \bigl(r_{jk} r_{mn} + x_{jk} x_{mn}\bigr)\, l_{mn}.
\end{multline*}
Hence, if $r_{jk}, x_{jk} \geq 0$ for all $(j,k) \in E$, then $P^\mathrm{lin} \leq P$, $Q^\mathrm{lin} \leq Q$ and, by induction from $v_0^\mathrm{lin} = v_0$, $v^\mathrm{lin} \geq v$, componentwise.

In three-phase networks, the loss terms are matrices. The voltage loss term $\hat{z}_{jk}^s l_{jk} (\hat{z}_{jk}^s)^{\mathsf{H}}$ in \eqref{eq:3p_distflow_branch_voltage} is positive semidefinite, but the power loss term $\hat{z}_{jk}^s l_{jk}$ can have diagonal entries with negative real parts because of mutual coupling. The voltage error at a bus also contains products of upstream impedances and downstream losses, whose diagonal entries can have negative real parts. The per-phase bounds can therefore fail.
For example, let $V_0 = 10\, \alpha_+$ and take a line with $\hat{z}_{01}^s = \mathbb{I}_3 + 2\mathrm{i}\, \bm{1}\bm{1}^\top$, whose real and imaginary parts are positive semidefinite, and a load at bus 1 that draws $I_{01} = (1, 0, \alpha^2)$. Then $\Re([S_{01} - S_{01}^\mathrm{lin}]_{11}) = \Re([\hat{z}_{01}^s l_{01}]_{11}) = 1 - \sqrt{3} < 0$, so the real power of phase a is below its LinDistFlow value.
If the load is instead at a bus 2 behind a second line with $\hat{z}_{12}^s = (3 + \mathrm{i})\, \mathbb{I}_3$, so that $I_{01} = I_{12} = (1, 0, \alpha^2)$, then $[v_1^\mathrm{lin} - v_1]_{11} = 13 - 8\sqrt{3} < 0$.

\section{Recovering the Model of Gan and Low as a Special Case}
\label{appendix:gan_special_case}

We restrict the three-phase LinDistFlow model \eqref{eq:3pldf_final} to the setting of \cite{gan_convex_2014}, where (i) the network has no $\Delta$ connections, (ii) it has no transformers, and (iii) the balanced voltage assumption \ref{ass:bva} holds. We apply (i) and (iii) first. Together they give the extension of \cite{gan_convex_2014} to $YY$ transformers that Section~\ref{sec:numerical} uses. Adding (ii) then recovers \cite{gan_convex_2014}.

\subsection{No \texorpdfstring{$\Delta$}{Delta} connections}

Without $\Delta$ connections, every branch is a line or a $YY$ transformer, so $A_{jk,1} = A_{jk,2} = A_{jk,3} = A_{jk,4} = \mathbb{I}_3$ and $S_{jk}^\mathrm{int} = S_{jk}$ in \eqref{eq:gen_branch_model} (Table~\ref{tab:gen_branch_params}).
Each factor $a_e^{-2} (A_{e,4}^\top \otimes A_{e,3})^\dagger (A_{e,2}^\top \otimes A_{e,1})$ of the products in \eqref{eq:3pldf_v_S_relation_explicit} becomes $a_e^{-2} \mathbb{I}_9$, and $M_{jk} = a_{jk}^{-2} \mathbb{I}_9$. The nodal voltage solution thus reduces to the path sum
\begin{multline*}
v_i = \Bigl(\prod_{e \in \mathsf{P}_{0\rightarrow i}} a_e^{-2}\Bigr) v_0 \\
- \sum_{(j,k) \in \mathsf{P}_{0\rightarrow i}} \Bigl(\prod_{e \in \mathsf{P}_{j\rightarrow i}} a_e^{-2}\Bigr) \bigl(S_{jk} (\hat{z}_{jk}^s)^{\mathsf{H}} + \hat{z}_{jk}^s S_{jk}^{\mathsf{H}}\bigr)
\end{multline*}
for $i \in N$, where $\mathsf{P}_{j\rightarrow i}$ includes $(j,k)$. By \eqref{eq:1p_C_tr_Tinv}, the coefficients are $\prod_{e \in \mathsf{P}_{0\rightarrow i}} a_e^{-2} = [-\hat{C}_{\mathrm{tr}}^{-\top} c_0]_i$ and $\prod_{e \in \mathsf{P}_{j\rightarrow i}} a_e^{-2} = -[\hat{C}_{\mathrm{tr}}^{-\top}]_{i,jk}$.
Lines and $YY$ transformers also satisfy $S_{jk} = -S_{kj}$ (Table~\ref{tab:branch_pwr_lindistflow}), so \eqref{eq:3pldf_S_s_relation_explicit} reduces to $S_{jk} = -\sum_{i \in \mathsf{T}_k} s_i$, as in single phase \eqref{eq:1p_branch_pwr}.
In matrix form, $\hat{C}_0 = (-\hat{C}_{\mathrm{tr}}^{-\top} c_0) \otimes \mathbb{I}_9$, $\hat{C}_\mathrm{inv}^\mathrm{tr} = (\hat{C}_{\mathrm{tr}}^{-\top} T^2) \otimes \mathbb{I}_9$, $\hat{C}_\mathrm{inv} = \hat{C}_\mathrm{inv}^\mathrm{int} = \hat{C}^{-1} \otimes \mathbb{I}_9$ and $\hat{c}_\mathrm{root} = c_0^\top \otimes \mathbb{I}_9$, where $T^2$ cancels the factor $a_{jk}^{-2}$ of $M_{jk}$ in $D_z$ and $D_{z_H}$. With $c_0^\top \hat{C}^{-1} = -\bm{1}^\top$, the model \eqref{eq:3pldf_final} becomes
\begin{align*}
\vec{v} &= -\bigl((\hat{C}_{\mathrm{tr}}^{-\top} c_0) \otimes \mathbb{I}_9\bigr) \operatorname{vec}(v_0) + Z \vec{s} + Z_H \vec{s}_H, \\
\vec{S} &= (\hat{C}^{-1} \otimes \mathbb{I}_9)\, \vec{s}, \qquad
\operatorname{vec}(s_0) = -(\bm{1}^\top \otimes \mathbb{I}_9)\, \vec{s},
\intertext{where $D_z$ and $D_{z_H}$ are as in \eqref{eq:3pldf_v_S_relation} and}
Z &= \bigl((\hat{C}_{\mathrm{tr}}^{-\top} T^2) \otimes \mathbb{I}_9\bigr) D_z (\hat{C}^{-1} \otimes \mathbb{I}_9), \\
Z_H &= \bigl((\hat{C}_{\mathrm{tr}}^{-\top} T^2) \otimes \mathbb{I}_9\bigr) D_{z_H} (\hat{C}^{-1} \otimes \mathbb{I}_9).
\end{align*}

\subsection{Balanced voltage}

The reduction to per-phase quantities requires assumption~\ref{ass:bva}, without which the off-diagonal entries of $S_{jk}$ are not determined by its diagonal.
Under \ref{ass:bva}, $s_i = \gamma \Diag(\diag(s_i))$ for every $i \in N$ (Appendix~\ref{appendix:angle_info}), and so $S_{jk} = -\sum_{i \in \mathsf{T}_k} s_i = \gamma \Diag(\diag(S_{jk}))$.
For $S = \gamma \Diag(\lambda)$ and any $\hat{z} \in \mathbb{C}^{3\times 3}$, $\overline{\gamma} = \gamma^\top$ gives
\begin{equation*}
\diag\bigl(S \hat{z}^{\mathsf{H}} + \hat{z} S^{\mathsf{H}}\bigr) = 2 \Re(\hat{z} \circ \gamma^\top) \Re(\lambda) + 2 \Im(\hat{z} \circ \gamma^\top) \Im(\lambda).
\end{equation*}
Let $\vec{S}_\mathrm{diag} \coloneqq \col\bigl(\diag(S_{e_1}), \dots, \diag(S_{e_{|N|}})\bigr) \eqqcolon \vec{P}_\mathrm{diag} + \mathrm{i}\, \vec{Q}_\mathrm{diag}$ collect the per-phase branch powers.
Taking the diagonal of the path sum and stacking gives
\begin{align*}
\vec{v}_\mathrm{diag} &= \bigl((-\hat{C}_{\mathrm{tr}}^{-\top} c_0) \otimes \mathbb{I}_3\bigr) \diag(v_0) \\
&\quad + 2 (\hat{C}_{\mathrm{tr}}^{-\top} \otimes \mathbb{I}_3) \bigl(D_r^\gamma \vec{P}_\mathrm{diag} + D_x^\gamma \vec{Q}_\mathrm{diag}\bigr), \\
\vec{S}_\mathrm{diag} &= (\hat{C}^{-1} \otimes \mathbb{I}_3)\, \vec{s}_\mathrm{diag}, \qquad
\diag(s_0) = -(\bm{1}^\top \otimes \mathbb{I}_3)\, \vec{s}_\mathrm{diag},
\end{align*}
with $\vec{s}_\mathrm{diag}$ as in Appendix~\ref{appendix:angle_info} and the block diagonal matrices
\begin{align*}
D_r^\gamma &\coloneqq \operatorname{blkdiag}\bigl(\Re(\hat{z}_{jk}^s \circ \gamma^\top) : (j,k) \in E\bigr), \\
D_x^\gamma &\coloneqq \operatorname{blkdiag}\bigl(\Im(\hat{z}_{jk}^s \circ \gamma^\top) : (j,k) \in E\bigr).
\end{align*}
Only $\diag(v_0)$ enters. Since $\vec{P}_\mathrm{diag} = (\hat{C}^{-1} \otimes \mathbb{I}_3)\, \vec{p}_\mathrm{diag}$ and $\vec{Q}_\mathrm{diag} = (\hat{C}^{-1} \otimes \mathbb{I}_3)\, \vec{q}_\mathrm{diag}$, this is the real-valued model \eqref{eq:3pldf_real_final_vs}, with $\hat{C}_\mathrm{diag} \operatorname{vec}(v_0)$ equal to the first term and
\begin{align*}
R_\mathrm{diag} &= 2 (\hat{C}_{\mathrm{tr}}^{-\top} \otimes \mathbb{I}_3)\, D_r^\gamma\, (\hat{C}^{-1} \otimes \mathbb{I}_3), \\
X_\mathrm{diag} &= 2 (\hat{C}_{\mathrm{tr}}^{-\top} \otimes \mathbb{I}_3)\, D_x^\gamma\, (\hat{C}^{-1} \otimes \mathbb{I}_3).
\end{align*}
It extends \cite{gan_convex_2014} to networks of lines and $YY$ transformers. Section~\ref{sec:numerical} applies it after replacing every transformer by its $YY$ equivalent.

\subsection{No transformers}

With lines only, every $a_{jk} = 1$, so $\hat{C}_{\mathrm{tr}} = \hat{C}$ and $-\hat{C}^{-\top} c_0 = \bm{1}$ (Section~\ref{sec:specialcases}). The model of the previous subsection becomes
\begin{equation*}
\vec{v}_\mathrm{diag} = (\bm{1} \otimes \mathbb{I}_3) \diag(v_0) + 2 (\hat{C}^{-\top} \otimes \mathbb{I}_3) \bigl(D_r^\gamma \vec{P}_\mathrm{diag} + D_x^\gamma \vec{Q}_\mathrm{diag}\bigr),
\end{equation*}
with $\vec{S}_\mathrm{diag}$ and $\diag(s_0)$ as before. This is the three-phase LinDistFlow model of \cite{gan_convex_2014}. It generalizes single-phase LinDistFlow, \eqref{eq:1p_ldf_xfmr} without transformers, to three-phase lines, with the $3\times 3$ blocks $\Re(\hat{z}_{jk}^s \circ \gamma^\top)$ and $\Im(\hat{z}_{jk}^s \circ \gamma^\top)$ in place of the diagonal entries of $D_r$ and $D_x$.

\section{Three-Bus Example}
\label{appendix:3bus_example}

Consider a three-bus network in which bus $0$ is the slack bus, bus $1$ is connected to bus $0$ by a three-phase line, and bus $2$ is connected to bus $1$ by a $\Delta Y$ transformer whose $\Delta$ winding is at bus $1$. For the line, $a_{01} = 1$ and $S_{01}^\mathrm{int} = S_{01}$. For the transformer, Table~\ref{tab:gen_branch_params} gives $A_{12,1} = A_{12,2}^\top = \Gamma$, $A_{12,3} = A_{12,4} = \mathbb{I}_3$ and $S_{12}^\mathrm{int} = S_{12}^\Delta$.

\subsection{Nodal voltage solution}

The unified branch model \eqref{eq:gen_branch_model} gives
\begin{align*}
v_1 &= v_0 - \bigl(S_{01} (\hat{z}_{01}^s)^\mathsf{H} + \hat{z}_{01}^s S_{01}^\mathsf{H}\bigr), \\
v_2 &= a_{12}^{-2} \Gamma v_1 \Gamma^\top
    - a_{12}^{-2} \bigl(S_{12}^\Delta (\hat{z}_{12}^s)^\mathsf{H} + \hat{z}_{12}^s (S_{12}^\Delta)^\mathsf{H}\bigr).
\end{align*}
Substituting $v_1$ into $v_2$ and vectorizing with Fact~\ref{fact:vec_ASB} gives
\begin{align*}
\operatorname{vec}(v_1)
    =&\ \operatorname{vec}(v_0)
    - \bigl(\overline{\hat{z}_{01}^s} \otimes \mathbb{I}_3\bigr) \operatorname{vec}(S_{01}) \\
    &- \bigl(\mathbb{I}_3 \otimes \hat{z}_{01}^s\bigr) \operatorname{vec}(S_{01}^\mathsf{H}), \\
\operatorname{vec}(v_2)
    =&\ a_{12}^{-2} (\Gamma \otimes \Gamma) \operatorname{vec}(v_0) \\
    &- a_{12}^{-2} \bigl(\Gamma \overline{\hat{z}_{01}^s} \otimes \Gamma\bigr) \operatorname{vec}(S_{01}) \\
    &- a_{12}^{-2} \bigl(\Gamma \otimes \Gamma \hat{z}_{01}^s\bigr) \operatorname{vec}(S_{01}^\mathsf{H}) \\
    &- a_{12}^{-2} \bigl(\overline{\hat{z}_{12}^s} \otimes \mathbb{I}_3\bigr) \operatorname{vec}(S_{12}^\Delta) \\
    &- a_{12}^{-2} \bigl(\mathbb{I}_3 \otimes \hat{z}_{12}^s\bigr) \operatorname{vec}\bigl((S_{12}^\Delta)^\mathsf{H}\bigr).
\end{align*}
Here $\vec{v}$ stacks $\operatorname{vec}(v_1)$ and $\operatorname{vec}(v_2)$, and $\vec{S}^\mathrm{int}$ stacks $\operatorname{vec}(S_{01})$ and $\operatorname{vec}(S_{12}^\Delta)$. The result is \eqref{eq:3pldf_v_S_relation} with
\begin{align*}
\hat{C}_0 &= \begin{bmatrix}
    \mathbb{I}_9 \\
    a_{12}^{-2} (\Gamma \otimes \Gamma)
\end{bmatrix},
\qquad
\hat{C}_\mathrm{inv}^\mathrm{tr} = \begin{bmatrix}
    -\mathbb{I}_9 & \mathbf{0} \\
    -a_{12}^{-2} (\Gamma \otimes \Gamma) & -\mathbb{I}_9
\end{bmatrix}, \\
D_z &= \operatorname{blkdiag}\bigl(\overline{\hat{z}_{01}^s} \otimes \mathbb{I}_3,\ a_{12}^{-2} \bigl(\overline{\hat{z}_{12}^s} \otimes \mathbb{I}_3\bigr)\bigr), \\
D_{z_H} &= \operatorname{blkdiag}\bigl(\mathbb{I}_3 \otimes \hat{z}_{01}^s,\ a_{12}^{-2} \bigl(\mathbb{I}_3 \otimes \hat{z}_{12}^s\bigr)\bigr),
\end{align*}
in agreement with the definitions below \eqref{eq:3pldf_v_S_relation}, where $M_{01} = \mathbb{I}_9$ and $M_{12} = a_{12}^{-2} \mathbb{I}_9$. The $(\Gamma \otimes \Gamma)$ factors in the second row of $\vec{v}$ come from $A_{12,2}^\top \otimes A_{12,1} = \Gamma \otimes \Gamma$, and $(\Gamma \otimes \Gamma)(\overline{\hat{z}_{01}^s} \otimes \mathbb{I}_3) = \Gamma \overline{\hat{z}_{01}^s} \otimes \Gamma$.

\subsection{Branch power solution}

The $\Delta Y$ row of Table~\ref{tab:branch_pwr_lindistflow} gives $S_{12} = -\tfrac13 \Gamma^\top S_{21} \Gamma$ and $S_{12}^\Delta = -S_{21}$, and the line gives $S_{01} = -S_{10}$. KCL \eqref{eq:3p_distflow_xfmr_nodal_pwr} gives $S_{21} = s_2$ at bus $2$, $S_{10} = s_1 - S_{12}$ at bus $1$ and $s_0 = S_{01}$ at the root. Hence
\begin{align*}
\operatorname{vec}(S_{01}) = \operatorname{vec}(S_{01}^\mathrm{int})
    &= -\operatorname{vec}(s_1) - \tfrac13 (\Gamma^\top \otimes \Gamma^\top) \operatorname{vec}(s_2), \\
\operatorname{vec}(S_{12}) &= -\tfrac13 (\Gamma^\top \otimes \Gamma^\top) \operatorname{vec}(s_2), \\
\operatorname{vec}(S_{12}^\mathrm{int}) &= -\operatorname{vec}(s_2),
\end{align*}
and $\operatorname{vec}(s_0) = \operatorname{vec}(S_{01})$. In the form of \eqref{eq:3pldf_S_s_relation} and \eqref{eq:3pldf_s0_s_relation},
\begin{align*}
\hat{C}_\mathrm{inv} &= -\begin{bmatrix}
    \mathbb{I}_9 & \tfrac13 (\Gamma^\top \otimes \Gamma^\top) \\
    \mathbf{0} & \tfrac13 (\Gamma^\top \otimes \Gamma^\top)
\end{bmatrix},
\quad
\hat{c}_\text{root} = \begin{bmatrix} \mathbb{I}_9 & \mathbf{0} \end{bmatrix}, \\
\hat{C}_\mathrm{inv}^\mathrm{int} &= -\begin{bmatrix}
    \mathbb{I}_9 & \tfrac13 (\Gamma^\top \otimes \Gamma^\top) \\
    \mathbf{0} & \mathbb{I}_9
\end{bmatrix}.
\end{align*}
The leading minus signs agree with the definitions below \eqref{eq:3pldf_S_s_relation}, since $G_{12,2}^\top \otimes G_{12,1} = \tfrac13 (\Gamma^\top \otimes \Gamma^\top)$ and $G_{12,1}^\mathrm{int} = G_{12,2}^\mathrm{int} = \mathbb{I}_3$ (Appendix~\ref{appendix:branch_pwr}). The conjugate transposes satisfy the same relations with $s_k^\mathsf{H}$ in place of $s_k$ (Appendix~\ref{appendix:proof_Ss_relation}).

\subsection{Closed-form solution}

Finally, \eqref{eq:Z_ZH_def} gives the blocks $[Z]_{i,k}$, $i, k \in \{1, 2\}$, of $Z = \hat{C}_\mathrm{inv}^\mathrm{tr} D_z \hat{C}_\mathrm{inv}^\mathrm{int}$:
\begin{align*}
[Z]_{1,1} &= \overline{\hat{z}_{01}^s} \otimes \mathbb{I}_3, \qquad
[Z]_{1,2} = \tfrac13 \bigl(\overline{\hat{z}_{01}^s} \Gamma^\top \otimes \Gamma^\top\bigr), \\
[Z]_{2,1} &= a_{12}^{-2} \bigl(\Gamma \overline{\hat{z}_{01}^s} \otimes \Gamma\bigr), \\
[Z]_{2,2} &= a_{12}^{-2} \Bigl(\overline{\hat{z}_{12}^s} \otimes \mathbb{I}_3
    + \tfrac13 \bigl(\Gamma \overline{\hat{z}_{01}^s} \Gamma^\top \otimes \Gamma \Gamma^\top\bigr)\Bigr),
\end{align*}
and $Z_H = \hat{C}_\mathrm{inv}^\mathrm{tr} D_{z_H} \hat{C}_\mathrm{inv}^\mathrm{int}$ follows in the same way.
Substituting these matrices into \eqref{eq:3pldf_v_s_relation_final} reproduces $\operatorname{vec}(v_1)$ and $\operatorname{vec}(v_2)$ with the branch powers expressed in terms of $s_1$ and $s_2$.

\section{Additional Transformer Configurations}
\label{appendix:open_split_phase}

Section~\ref{sec:3p_distflow_xfmr} models the four common three-phase transformer types. Other winding configurations follow from the same procedure, which relates the internal variables at the series impedance to the external variables, substitutes them into the line model \eqref{eq:3p_distflow_branch_voltage}, and, for the linear model, drops the loss term by assumption~\ref{ass:lossless}. This appendix applies the procedure to the lagging $\Delta Y$ connection and to open and split-phase transformers, which are common in low-voltage distribution systems that serve single-phase loads. An open transformer bank lacks one of the three winding pairs, and a split-phase transformer has a center-tapped secondary winding whose center tap is grounded.

For open and split-phase windings, assumption~\ref{ass:span1} must be replaced or supplemented by an assumption suited to the winding connection. An open-$Y$ winding leaves one phase unconnected, so the transformer does not determine the voltage of that phase. The grounded center tap gives the secondary voltages a nonzero zero-sequence component, so \ref{ass:span1} fails there. Below, the balanced voltage assumption~\ref{ass:bva} (Appendix~\ref{appendix:angle_info}) supplies the voltage of the unconnected phase of an open-$Y$ primary, the grounded center tap determines the secondary voltages exactly, and the three-wire open-$\Delta$ primary still uses \ref{ass:span1}.

The open configurations need a more general right-hand side than the unified branch model \eqref{eq:gen_branch_model}, namely
\begin{align}
&A_{jk,1} v_j A_{jk,2} - a_{jk}^2 A_{jk,3} v_k A_{jk,4} \nonumber \\
&\quad = B_{jk,1} S_{jk}^\mathrm{int} B_{jk,2}
+ B_{jk,2}^\mathsf{H} (S_{jk}^\mathrm{int})^\mathsf{H} B_{jk,1}^\mathsf{H},
\label{eq:gen_branch_model_B}
\end{align}
where $A_{jk,1}, \dots, A_{jk,4} \in \mathbb{C}^{3\times 3}$ as before, while $S_{jk}^\mathrm{int} \in \mathbb{C}^{n\times n}$, $B_{jk,1} \in \mathbb{C}^{3\times n}$ and $B_{jk,2} \in \mathbb{C}^{n\times 3}$ may have $n < 3$. By Fact~\ref{fact:vec_ASB},
\begin{align*}
&\bigl(A_{jk,2}^\top \otimes A_{jk,1}\bigr) \operatorname{vec}(v_j)
- a_{jk}^2 \bigl(A_{jk,4}^\top \otimes A_{jk,3}\bigr) \operatorname{vec}(v_k) \\
&\quad = \bigl(B_{jk,2}^\top \otimes B_{jk,1}\bigr) \operatorname{vec}(S_{jk}^\mathrm{int}) \\
&\qquad + \bigl(\overline{B_{jk,1}} \otimes B_{jk,2}^\mathsf{H}\bigr) \operatorname{vec}\bigl((S_{jk}^\mathrm{int})^\mathsf{H}\bigr).
\end{align*}
Hence the nodal voltage solutions \eqref{eq:3pldf_v_S_relation_explicit} and \eqref{eq:3pldf_v_S_relation} hold with $B_{jk,2}^\top \otimes B_{jk,1}$ and $\overline{B_{jk,1}} \otimes B_{jk,2}^\mathsf{H}$ in place of $\overline{\hat{z}_{jk}^s} \otimes \mathbb{I}_3$ and $\mathbb{I}_3 \otimes \hat{z}_{jk}^s$, also in the blocks of $D_z$ and $D_{z_H}$. For the four standard types and the lagging $\Delta Y$ connection, $B_{jk,1} = \mathbb{I}_3$ and $B_{jk,2} = (\hat{z}_{jk}^s)^\mathsf{H}$, which recovers \eqref{eq:gen_branch_model}.

\subsection{Lagging \texorpdfstring{$\Delta Y$}{Delta-Y} connection}

The $\Delta Y$ transformer of Section~\ref{sec:3p_distflow_xfmr_branch_voltage} pairs the primary windings AB, BC, CA with the secondary windings an, bn, cn, so the secondary voltages lead the primary voltages by $30^\circ$. The pairing AC-an, BA-bn, CB-cn makes them lag by $30^\circ$ instead. Its internal voltages and currents are $V_j^\Delta \coloneqq (V_j^{AC}, V_j^{BA}, V_j^{CB})$ and $I_{jk}^\Delta \coloneqq (I_{jk}^{AC}, I_{jk}^{BA}, I_{jk}^{CB})$, where $I_{jk}^{AC}$ flows through winding AC from A to C. KVL and KCL give
\begin{equation*}
V_j^\Delta = \Gamma^\top V_j, \qquad I_{jk} = \Gamma I_{jk}^\Delta,
\end{equation*}
which are the relations of Section~\ref{sec:3p_distflow_xfmr_branch_voltage} with $\Gamma$ and $\Gamma^\top$ swapped. Under assumption~\ref{ass:span1}, $I_{jk}^\Delta = \tfrac13 \Gamma^\top I_{jk}$, so $S_{jk}^\Delta \coloneqq V_j^\Delta (I_{jk}^\Delta)^\mathsf{H} = \tfrac13 \Gamma^\top S_{jk} \Gamma$ and $l_{jk}^\Delta \coloneqq I_{jk}^\Delta (I_{jk}^\Delta)^\mathsf{H} = \tfrac19 \Gamma^\top l_{jk} \Gamma$. Substituting the internal variables into \eqref{eq:3p_distflow_branch_voltage} gives
\begin{align*}
\Gamma^\top v_j \Gamma - a_{jk}^2 v_k
&= S_{jk}^\Delta (\hat{z}_{jk}^s)^\mathsf{H}
+ \hat{z}_{jk}^s (S_{jk}^\Delta)^\mathsf{H} \\
&\quad - \hat{z}_{jk}^s l_{jk}^\Delta (\hat{z}_{jk}^s)^\mathsf{H},
\end{align*}
which is \eqref{eq:distflow_model_DY} with $\Gamma$ and $\Gamma^\top$ swapped. The branch power relations change in the same way. The $\Delta Y$ row of Table~\ref{tab:branch_pwr_distflow} becomes $S_{kj} = -\tfrac13 \Gamma^\top S_{jk} \Gamma + \tfrac19 \hat{z}_{jk}^s \Gamma^\top l_{jk} \Gamma$. In the linear model, the parameters of Table~\ref{tab:gen_branch_params} become $A_{jk,1} = A_{jk,2}^\top = \Gamma^\top$, $A_{jk,3} = A_{jk,4} = \mathbb{I}_3$ and $S_{jk}^\mathrm{int} = S_{jk}^\Delta$, and the $\Delta Y$ row of Table~\ref{tab:branch_pwr_lindistflow} becomes $S_{jk} = -\tfrac13 \Gamma S_{kj} \Gamma^\top$ and $S_{jk}^\Delta = -S_{kj}$, that is, $G_{jk,1} = \tfrac13 \Gamma$, $G_{jk,2} = \Gamma^\top$ and $G_{jk,1}^\mathrm{int} = G_{jk,2}^\mathrm{int} = \mathbb{I}_3$. Likewise, pairing the primary windings AN, BN, CN of a $Y\Delta$ transformer with the secondary windings ac, ba, cb swaps $\Gamma$ and $\Gamma^\top$ in all $Y\Delta$ relations.

\subsection{Open transformers with a split-phase secondary}

\begin{figure}[!t]
    \centering
    \includegraphics[width=\linewidth]{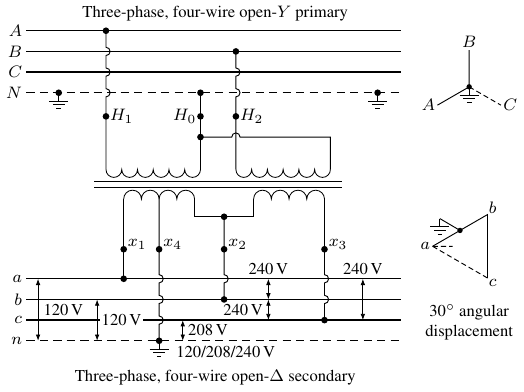}
    \caption{Open-$Y$/open-$\Delta$ transformer bank with a three-phase four-wire open-$Y$ primary and a four-wire open-$\Delta$ secondary whose center-tapped winding is grounded. Uppercase letters label the phases of the primary bus $j$ and lowercase letters those of the secondary bus $k$. Adapted from \cite[Fig.~3.56]{Gonen2014}.}
    \label{fig:open_y_open_delta}
\end{figure}

\begin{figure}[!t]
    \centering
    \includegraphics[width=\linewidth]{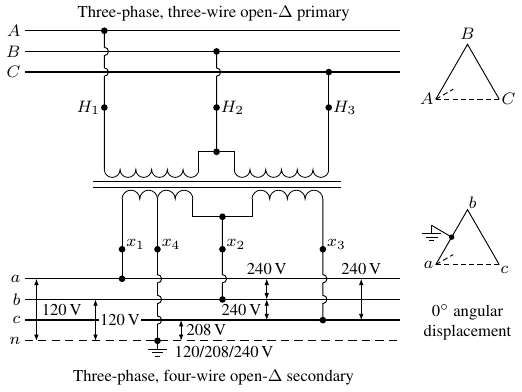}
    \caption{Open-$\Delta$/open-$\Delta$ transformer bank with a three-phase three-wire open-$\Delta$ primary and a four-wire open-$\Delta$ secondary whose center-tapped winding is grounded. Phases are labeled as in \figref{fig:open_y_open_delta}. Adapted from \cite[Fig.~3.54]{Gonen2014}.}
    \label{fig:open_delta_open_delta}
\end{figure}

Figs.~\ref{fig:open_y_open_delta} and~\ref{fig:open_delta_open_delta} show two banks of two single-phase transformers that serve a four-wire 120/208/240~V secondary. The first primary winding (AN in the open-$Y$ bank, AB in the open-$\Delta$ bank) is paired with the secondary winding ab, whose grounded center tap provides the neutral. The second primary winding (BN or BC) is paired with the secondary winding bc. Both pairs have the turns ratio $a_{jk}$, which refers to the full winding ab, and $\hat{z}_{jk}^s \in \mathbb{C}^{2\times 2}$ is diagonal with the two winding impedances. As in Section~\ref{sec:3p_distflow_xfmr_branch_pwr}, $V_j^\mathrm{int}, I_{jk}^\mathrm{int} \in \mathbb{C}^2$ denote the voltages and currents of the primary windings and $V_k^\mathrm{int}, I_{kj}^\mathrm{int} \in \mathbb{C}^2$ those of the secondary windings, oriented so that $V_j^\mathrm{int} - \hat{z}_{jk}^s I_{jk}^\mathrm{int} = a_{jk} V_k^\mathrm{int}$ and $I_{kj}^\mathrm{int} = -a_{jk} I_{jk}^\mathrm{int}$.

\emph{Split-phase secondary.} Let $\Gamma_{:2}$ denote the first two rows of $\Gamma$. Then $V_k^\mathrm{int} = (V_k^{ab}, V_k^{bc}) = \Gamma_{:2} V_k$, which determines $V_k$ only up to a zero-sequence component. In this model the series impedances are referred to the primary. The two equal halves of the ideal secondary winding share a grounded center tap, giving $V_k^a = -V_k^b = V_k^{ab}/2$. Hence
\begin{equation*}
V_k = U^\Delta V_k^\mathrm{int}, \qquad
U^\Delta \coloneqq \begin{bmatrix} 1/2 & 0 \\ -1/2 & 0 \\ -1/2 & -1 \end{bmatrix},
\end{equation*}
where $\Gamma_{:2} U^\Delta = \mathbb{I}_2$. In general $\bm{1}^\top V_k \neq 0$, so \ref{ass:span1} does not hold on the secondary. Let $I_{kj}^{ag}$ and $I_{kj}^{bg}$ be the currents from terminals a and b into the two halves of winding ab toward the center tap, and let $I_{kj}^{bc}$ be the current through winding bc from b to c. KCL at the terminals gives $(I_{kj}^{ag}, I_{kj}^{bg}, I_{kj}^{bc}) = \Theta^{\Delta,\mathrm{s}} I_{kj}$, and the magnetomotive force of winding ab equals that of the current $(I_{kj}^{ag} - I_{kj}^{bg})/2$ through the full winding. Hence
\begin{align*}
I_{kj}^\mathrm{int} &= \Theta^{\mathrm{w,s}} \Theta^{\Delta,\mathrm{s}} I_{kj}, \\
\Theta^{\Delta,\mathrm{s}} &\coloneqq \begin{bmatrix} 1 & 0 & 0 \\ 0 & 1 & 1 \\ 0 & 0 & -1 \end{bmatrix}, \quad
\Theta^{\mathrm{w,s}} \coloneqq \begin{bmatrix} 1/2 & -1/2 & 0 \\ 0 & 0 & 1 \end{bmatrix}.
\end{align*}

\emph{Primaries.} The open-$Y$ primary connects phases A and B of bus $j$ to the neutral and leaves phase C unconnected. With $\mathbb{I}_{2\times 3} \coloneqq [\mathbb{I}_2 \;\, \bm{0}]$ and $\mathbb{I}_{3\times 2} \coloneqq \mathbb{I}_{2\times 3}^\top$,
\begin{equation*}
V_j^\mathrm{int} = \mathbb{I}_{2\times 3} V_j, \quad
I_{jk} = \mathbb{I}_{3\times 2} I_{jk}^\mathrm{int}, \quad
S_{jk}^\mathrm{int} = \mathbb{I}_{2\times 3} S_{jk} \mathbb{I}_{3\times 2}.
\end{equation*}
The three-wire open-$\Delta$ primary has the windings AB and BC, so
\begin{gather*}
V_j^\mathrm{int} = \Gamma_{:2} V_j, \quad
I_{jk} = \Gamma_{:2}^\top I_{jk}^\mathrm{int}, \quad
I_{jk}^\mathrm{int} = \Theta^\Delta I_{jk}, \\
S_{jk}^\mathrm{int} = \Gamma_{:2} S_{jk} (\Theta^\Delta)^\top, \qquad
\Theta^\Delta \coloneqq \begin{bmatrix} 1 & 0 & 0 \\ 0 & 0 & -1 \end{bmatrix}.
\end{gather*}
Under \ref{ass:span1}, $V_j = \Gamma_{:2}^\dagger V_j^\mathrm{int}$ with $\Gamma_{:2}^\dagger = \tfrac13 \begin{bsmallmatrix} 2 & 1 \\ -1 & 1 \\ -1 & -2 \end{bsmallmatrix}$, and hence $S_{jk} = \Gamma_{:2}^\dagger S_{jk}^\mathrm{int} \Gamma_{:2}$.

\emph{Branch voltage relation.} For either bank, the voltage drop \eqref{eq:3p_distflow_branch_voltage} across the series impedances gives
\begin{align*}
v_j^\mathrm{int} - a_{jk}^2 v_k^\mathrm{int}
&= S_{jk}^\mathrm{int} (\hat{z}_{jk}^s)^\mathsf{H} + \hat{z}_{jk}^s (S_{jk}^\mathrm{int})^\mathsf{H} \\
&\quad - \hat{z}_{jk}^s l_{jk}^\mathrm{int} (\hat{z}_{jk}^s)^\mathsf{H},
\end{align*}
with $v^\mathrm{int} \coloneqq V^\mathrm{int} (V^\mathrm{int})^\mathsf{H}$ and $l_{jk}^\mathrm{int}$ as in Section~\ref{sec:3p_distflow_xfmr_branch_pwr}. Left- and right-multiplying by $U^\Delta$ and $(U^\Delta)^\top$ and using $U^\Delta v_k^\mathrm{int} (U^\Delta)^\top = v_k$ yields, for both banks,
\begin{align*}
&A_{jk,1} v_j A_{jk,1}^\top - a_{jk}^2 v_k \\
&\quad = U^\Delta \bigl( S_{jk}^\mathrm{int} (\hat{z}_{jk}^s)^\mathsf{H} + \hat{z}_{jk}^s (S_{jk}^\mathrm{int})^\mathsf{H} \\
&\qquad - \hat{z}_{jk}^s l_{jk}^\mathrm{int} (\hat{z}_{jk}^s)^\mathsf{H} \bigr) (U^\Delta)^\top,
\end{align*}
with $A_{jk,1} = U^\Delta \mathbb{I}_{2\times 3}$ for the open-$Y$ primary and $A_{jk,1} = U^\Delta \Gamma_{:2}$ for the open-$\Delta$ primary. This relation is exact and needs neither \ref{ass:span1} nor \ref{ass:bva}. Without the loss term, it is \eqref{eq:gen_branch_model_B} with $A_{jk,2} = A_{jk,1}^\top$, $A_{jk,3} = A_{jk,4} = \mathbb{I}_3$, $B_{jk,1} = U^\Delta$, $B_{jk,2} = (\hat{z}_{jk}^s)^\mathsf{H} (U^\Delta)^\top$ and $n = 2$. Then $M_{jk} = a_{jk}^{-2} \mathbb{I}_9$, and the blocks of $D_z$ and $D_{z_H}$ are $a_{jk}^{-2} (U^\Delta \overline{\hat{z}_{jk}^s} \otimes U^\Delta)$ and $a_{jk}^{-2} (U^\Delta \otimes U^\Delta \hat{z}_{jk}^s)$, which act on $\operatorname{vec}(S_{jk}^\mathrm{int}) \in \mathbb{C}^4$ and $\operatorname{vec}((S_{jk}^\mathrm{int})^\mathsf{H}) \in \mathbb{C}^4$, respectively. Equivalently, $U^\Delta \otimes U^\Delta$ replaces the pseudoinverse in $M_{jk}$ of the internal form with $A_{jk,3} = A_{jk,4}^\top = \Gamma_{:2}$. The pseudoinverse would select a zero-sum $V_k$ as in \ref{ass:span1}, whereas the grounded center tap imposes $V_k^a=-V_k^b$.

\emph{Branch power relation.} Since $V_k^\mathrm{int} = \Gamma_{:2} V_k$, the secondary internal power is $S_{kj}^\mathrm{int} \coloneqq V_k^\mathrm{int} (I_{kj}^\mathrm{int})^\mathsf{H} = \Gamma_{:2} S_{kj} (\Theta^{\mathrm{w,s}} \Theta^{\Delta,\mathrm{s}})^\top$, and $-S_{kj}^\mathrm{int} = S_{jk}^\mathrm{int} - \hat{z}_{jk}^s l_{jk}^\mathrm{int}$ as in Section~\ref{sec:3p_distflow_xfmr_branch_pwr}. Under assumption~\ref{ass:lossless}, both banks thus have
\begin{equation*}
S_{jk}^\mathrm{int} = -\Gamma_{:2} S_{kj} (\Theta^{\mathrm{w,s}} \Theta^{\Delta,\mathrm{s}})^\top,
\end{equation*}
which is the second relation of \eqref{eq:3p_generalized_branch_power_model_3x3} with $G_{jk,1}^\mathrm{int} = \Gamma_{:2}$ and $G_{jk,2}^\mathrm{int} = (\Theta^{\mathrm{w,s}} \Theta^{\Delta,\mathrm{s}})^\top$, so that $\operatorname{vec}(S_{jk}^\mathrm{int}) = -(\Theta^{\mathrm{w,s}} \Theta^{\Delta,\mathrm{s}} \otimes \Gamma_{:2}) \operatorname{vec}(S_{kj})$. For the open-$\Delta$ primary, the relations above and $\Gamma_{:2}^\dagger \Gamma_{:2} = \tfrac13 \Gamma^\top \Gamma$ give, under \ref{ass:span1},
\begin{equation*}
S_{jk} = -\tfrac13 \Gamma^\top \Gamma S_{kj} (\Theta^{\mathrm{w,s}} \Theta^{\Delta,\mathrm{s}})^\top \Gamma_{:2},
\end{equation*}
that is, $G_{jk,1} = \tfrac13 \Gamma^\top \Gamma$ and $G_{jk,2} = (\Theta^{\mathrm{w,s}} \Theta^{\Delta,\mathrm{s}})^\top \Gamma_{:2}$. For the open-$Y$ primary, $S_{jk}$ has the upper left block $S_{jk}^\mathrm{int}$ and a zero third column, since $I_{jk}^C = 0$. The first two entries of its third row, $V_j^C (I_{jk}^\mathrm{int})^\mathsf{H}$, involve the voltage of the unconnected phase, which \ref{ass:bva} gives as $V_j^C = \alpha^2 V_j^A = \alpha V_j^B$. Hence $[S_{jk}]_{31} = \alpha^2 [S_{jk}]_{11}$ and $[S_{jk}]_{32} = \alpha [S_{jk}]_{22}$, and
\begin{align*}
\operatorname{vec}(S_{jk})
&= \Psi \operatorname{vec}(S_{jk}^\mathrm{int}) \\
&= -\Psi \bigl(\Theta^{\mathrm{w,s}} \Theta^{\Delta,\mathrm{s}} \otimes \Gamma_{:2}\bigr) \operatorname{vec}(S_{kj}), \\
\Psi^\top &\coloneqq
\begin{bmatrix}
1 & 0 & \alpha^2 & 0 & 0 & 0 & 0 & 0 & 0 \\
0 & 1 & 0 & 0 & 0 & 0 & 0 & 0 & 0 \\
0 & 0 & 0 & 1 & 0 & 0 & 0 & 0 & 0 \\
0 & 0 & 0 & 0 & 1 & \alpha & 0 & 0 & 0
\end{bmatrix}.
\end{align*}
The $9\times 9$ matrix $\Psi (\Theta^{\mathrm{w,s}} \Theta^{\Delta,\mathrm{s}} \otimes \Gamma_{:2})$ is not a Kronecker product. It takes the place of $G_{e,2}^\top \otimes G_{e,1}$ in \eqref{eq:3pldf_S_s_relation_explicit} and in $\hat{C}_\mathrm{inv}$.

In a network with open transformers, the stacked solutions of Section~\ref{sec:3p_ldf} use these blocks, with $\operatorname{vec}(S_{jk}^\mathrm{int}) \in \mathbb{C}^4$ in $\vec{S}^\mathrm{int}$. However, $Z_H$ in \eqref{eq:Z_ZH_def} computes $\vec{S}_H^\mathrm{int}$ as $\hat{C}_\mathrm{inv}^\mathrm{int} \vec{s}_H$. This is valid for the standard types, whose $G_{e,1}$ and $G_{e,1}^\mathrm{int}$ are real and proportional to $G_{e,2}^\top$ and $(G_{e,2}^\mathrm{int})^\top$, respectively (Appendix~\ref{appendix:proof_Ss_relation}), so that their transfer matrices map $\operatorname{vec}(S_{kj}^\mathsf{H})$ to $\operatorname{vec}(S_{jk}^\mathsf{H})$ as they map $\operatorname{vec}(S_{kj})$ to $\operatorname{vec}(S_{jk})$, and likewise for $S_{jk}^\mathrm{int}$. It fails for the open transformers. With them, form $\vec{S}_H^\mathrm{int}$ by conjugate transposing each block $S_e^\mathrm{int}$ of $\vec{S}^\mathrm{int} = \hat{C}_\mathrm{inv}^\mathrm{int} \vec{s}$, and use $\hat{C}_\mathrm{inv}^\mathrm{tr} D_{z_H} \vec{S}_H^\mathrm{int}$ in place of $Z_H \vec{s}_H$.

\subsection{Phase-to-phase loads at a split-phase bus}

Consider a $\Delta$-connected load at the secondary bus $k$ of a split-phase transformer, such as the open-$\Delta$ bank in \figref{fig:open_delta_open_delta}. As in Section~\ref{sec:3p_distflow_xfmr_branch_voltage}, let $V_k^\Delta \coloneqq \Gamma V_k$, let $I_k = \Gamma^\top I_k^\Delta$, where $I_k^\Delta$ holds the currents of the three load branches, and let $s_k^\Delta \coloneqq V_k^\Delta (I_k^\Delta)^\mathsf{H}$. Since $V_k = U^\Delta \Gamma_{:2} V_k = [U^\Delta \;\, \bm{0}]\, V_k^\Delta$,
\begin{equation*}
s_k = [U^\Delta \;\, \bm{0}]\, s_k^\Delta\, \Gamma .
\end{equation*}
If only $\diag(s_k)$ or $\diag(s_k^\Delta)$ is known, an analog of the balanced voltage assumption~\ref{ass:bva} (Appendix~\ref{appendix:angle_info}) recovers the off-diagonal entries. Assume that the secondary line-to-line voltages are balanced, $V_k^\Delta \in \mathrm{span}(\alpha_+)$. This holds, for example, when $V_j$ satisfies \ref{ass:bva} and the voltage drop across the transformer is negligible. The grounded center tap then gives
\begin{equation*}
V_k = V_k^a \beta, \quad
\beta \coloneqq (1, -1, \sqrt{3}\,\mathrm{i}), \quad
V_k^\Delta = 2 V_k^a \alpha_+ .
\end{equation*}
The voltage phasors are thus known up to the common factor $V_k^a$. As in Appendix~\ref{appendix:angle_info}, the voltage ratios determine the full power matrix from its diagonal, giving
\begin{align*}
s_k^\Delta &= \gamma \Diag(\diag(s_k^\Delta)), \\
s_k &= [U^\Delta \;\, \bm{0}]\, \gamma \Diag(\diag(s_k^\Delta))\, \Gamma, \\
s_k &= \beta (\beta^\mathrm{inv})^\top \Diag(\diag(s_k)),
\end{align*}
where $\beta^\mathrm{inv} \coloneqq (1, -1, -\mathrm{i}/\sqrt{3})$ is the entrywise reciprocal of $\beta$. The last relation applies to any load at a bus with the assumed voltage ratios. At such buses downstream of a split-phase transformer, it replaces the relation $s_k = \gamma \Diag(\diag(s_k))$ obtained under \ref{ass:bva}.

\section{Linear-Constraint Form}
\label{appendix:constraint_form}

The closed-form solution \eqref{eq:3pldf_final} expresses $\vec{v}$ explicitly in terms of $\vec{s}$. In an optimization problem, it may be convenient to impose the branch equations as linear equality constraints. We derive these constraints and state when they are equivalent to the closed form.

\subsection{Single-phase motivation}

In the single-phase LinDistFlow model with transformers, the voltage drops \eqref{eq:1p_df_xfmr_change} with $l = 0$ stack into the linear constraints $c_0 v_0 + \hat{C}_{\mathrm{tr}}^\top v = 2 (D_r P + D_x Q)$, where $P \coloneqq \Re(S)$ and $Q \coloneqq \Im(S)$. Since $\hat{C}_{\mathrm{tr}}$ is invertible and $S = \hat{C}^{-1} s$ by \eqref{eq:1p_ldf_xfmr_S_sol}, these constraints are equivalent to the closed form \eqref{eq:1p_ldf_xfmr}. The three-phase counterpart of $\hat{C}_{\mathrm{tr}}^\top$ is singular in general, because $\Gamma$ is singular. The closed form of Section~\ref{sec:v_lambda_relation} handles this with the pseudoinverse of $\Gamma$. The constraint form below avoids the inversion.

\subsection{Three-phase constraint form}

Vectorizing the unified branch model \eqref{eq:gen_branch_model} of every branch with Fact~\ref{fact:vec_ASB} and stacking the results gives
\begin{equation*}
C_{3\phi}^\top
\begin{bmatrix} \operatorname{vec}(v_0) \\ \vec{v} \end{bmatrix}
= \check{D}_z \vec{S}^\mathrm{int} + \check{D}_{z_H} \vec{S}_H^\mathrm{int} .
\end{equation*}
Here $C_{3\phi} \in \mathbb{R}^{9|\overline{N}| \times 9|E|}$ is a generalized incidence matrix whose block rows follow the nodes in $\col(\operatorname{vec}(v_0), \vec{v})$ and whose block columns follow the branches in $\vec{S}^\mathrm{int}$. Its blocks are
\begin{align*}
[C_{3\phi}]_{i,jk} =
\begin{cases}
    \bigl(A_{jk,2}^\top \otimes A_{jk,1}\bigr)^\top, & \text{if } i = j, \\[2pt]
    -a_{jk}^2 \bigl(A_{jk,4}^\top \otimes A_{jk,3}\bigr)^\top, & \text{if } i = k, \\[2pt]
    \mathbf{0}, & \text{otherwise},
\end{cases}
\end{align*}
so that block row $jk$ of $C_{3\phi}^\top$ holds the coefficients of $\operatorname{vec}(v_j)$ and $\operatorname{vec}(v_k)$ in the vectorized \eqref{eq:gen_branch_model}. By Table~\ref{tab:gen_branch_params}, each nonzero block is $\mathbb{I}_9$ or $(\Gamma \otimes \Gamma)^\top = \Gamma^\top \otimes \Gamma^\top$, multiplied by $-a_{jk}^2$ if $i = k$. Without $\Delta$ connections, $C_{3\phi} = [c_0\ \hat{C}_{\mathrm{tr}}^\top]^\top \otimes \mathbb{I}_9$ is the single-phase incidence matrix with turns ratios, expanded to $9 \times 9$ blocks.
The block-diagonal complex matrices
\begin{align*}
\check{D}_z &\coloneqq \operatorname{blkdiag}\bigl(\overline{\hat{z}_{jk}^s} \otimes \mathbb{I}_3 : (j,k) \in E\bigr), \\
\check{D}_{z_H} &\coloneqq \operatorname{blkdiag}\bigl(\mathbb{I}_3 \otimes \hat{z}_{jk}^s : (j,k) \in E\bigr)
\end{align*}
act on the internal branch powers. They lack the factors $M_{jk}$ of $D_z$ and $D_{z_H}$ in \eqref{eq:3pldf_v_S_relation}, i.e., $D_z = \operatorname{blkdiag}(M_{jk} : (j,k) \in E)\, \check{D}_z$ and $D_{z_H} = \operatorname{blkdiag}(M_{jk} : (j,k) \in E)\, \check{D}_{z_H}$.
For a $\Delta$-connected primary, $S_{jk}^\mathrm{int} = S_{jk}^\Delta = \tfrac13 \Gamma S_{jk} \Gamma^\top$ under assumption~\ref{ass:span1}, so in terms of the external power $S_{jk}$ the two blocks become $\tfrac13 (\overline{\hat{z}_{jk}^s} \Gamma \otimes \Gamma)$ and $\tfrac13 (\Gamma \otimes \hat{z}_{jk}^s \Gamma)$.

Let $C_{3\phi,0} \in \mathbb{R}^{9 \times 9|E|}$ denote the root block row of $C_{3\phi}$ and $\hat{C}_{3\phi} \in \mathbb{R}^{9|N| \times 9|E|}$ the remaining block rows. The constraint form then reads
\begin{equation*}
\hat{C}_{3\phi}^\top \vec{v}
= -C_{3\phi,0}^\top \operatorname{vec}(v_0) + \check{D}_z \vec{S}^\mathrm{int} + \check{D}_{z_H} \vec{S}_H^\mathrm{int},
\end{equation*}
the three-phase counterpart of $c_0 v_0 + \hat{C}_{\mathrm{tr}}^\top v = 2 (D_r P + D_x Q)$. Indeed, for scalars, $\overline{\hat{z}_{jk}^s} S_{jk} + \hat{z}_{jk}^s \overline{S_{jk}} = 2 \Re(\hat{z}_{jk}^s) \Re(S_{jk}) + 2 \Im(\hat{z}_{jk}^s) \Im(S_{jk})$ is the entry of $2 (D_r P + D_x Q)$ for branch $(j,k)$. Together with KCL \eqref{eq:3p_distflow_xfmr_nodal_pwr} and the branch power relations of Table~\ref{tab:branch_pwr_lindistflow}, or their solution \eqref{eq:3pldf_S_s_relation}, it states the three-phase LinDistFlow model as linear constraints.

\subsection{Invertibility}

Order the nodes so that every parent precedes its children, and index every branch by its child node. Then $\hat{C}_{3\phi}^\top$ is block lower triangular, and its diagonal block for branch $(j,k)$ is $-a_{jk}^2 (A_{jk,4}^\top \otimes A_{jk,3})$. This block is $-a_{jk}^2 \mathbb{I}_9$, which is nonsingular, for lines and $YY$ and $\Delta Y$ transformers, and $-a_{jk}^2 (\Gamma \otimes \Gamma)$, which has rank $4$, for $Y\Delta$ and $\Delta\Delta$ transformers. Hence $\hat{C}_{3\phi}^\top$ is nonsingular if and only if no branch has a $\Delta$-connected secondary.
In that case, $(\hat{C}_{3\phi}^\top)^{-1} = \hat{C}_\mathrm{inv}^\mathrm{tr} \operatorname{blkdiag}(M_{jk} : (j,k) \in E)$ and $-(\hat{C}_{3\phi}^\top)^{-1} C_{3\phi,0}^\top = \hat{C}_0$, so the constraint form is equivalent to \eqref{eq:3pldf_v_S_relation}, as in the single-phase case.

With $Y\Delta$ or $\Delta\Delta$ transformers, $\hat{C}_{3\phi}^\top$ is singular, and the constraint form needs two modifications for each such branch $(j,k)$. First, its block row is multiplied by $(\Gamma \otimes \Gamma)(\Gamma \otimes \Gamma)^\dagger$, the orthogonal projection onto the range of $\Gamma \otimes \Gamma$, which removes the zero-sequence components of the row. Second, the constraints $v_k \bm{1} = 0$ and $\bm{1}^\top v_k = 0$, which assumption~\ref{ass:span1} requires, are added. The closed form \eqref{eq:3pldf_v_S_relation} satisfies both.
With these two modifications, the constraint form has a unique solution for given $v_0$ and $\vec{S}^\mathrm{int}$, and this solution is the closed form. Without them, the constraint form in general has no solution for given injections, since the zero-sequence components of these block rows, which the closed form discards, need not vanish.

\section{Additional Two-Bus Numerical Study}
\label{appendix:two_bus_cases}

\begin{figure*}[!t]
    \centering
    \subfloat[Case 2: secondary-side voltage magnitude]{
        \includegraphics[width=0.48\textwidth,trim=0 7 0 7,clip]{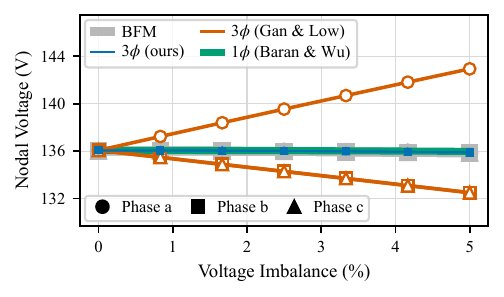}
        \label{fig:exp_2_bus_cases_v2}
    }
    \hfill
    \subfloat[Case 2: primary-side branch real power]{
        \includegraphics[width=0.48\textwidth,trim=0 7 0 7,clip]{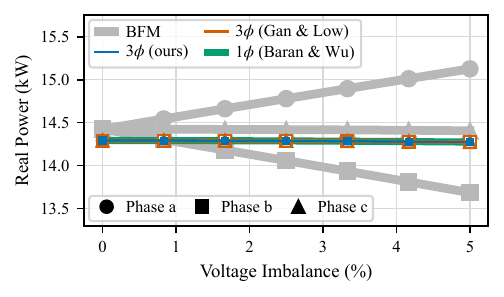}
        \label{fig:exp_2_bus_cases_P2}
    }
    \\
    \subfloat[Case 3: secondary-side voltage magnitude]{
        \includegraphics[width=0.48\textwidth,trim=0 7 0 7,clip]{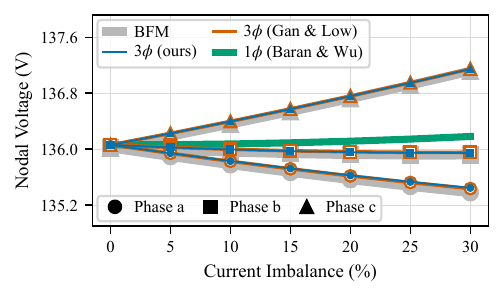}
        \label{fig:exp_2_bus_cases_v3}
    }
    \hfill
    \subfloat[Case 3: primary-side branch real power]{
        \includegraphics[width=0.48\textwidth,trim=0 7 0 7,clip]{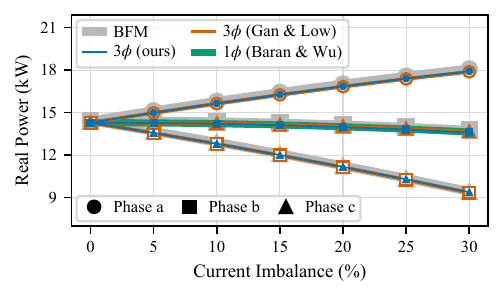}
        \label{fig:exp_2_bus_cases_P3}
    }
    \\
    \subfloat[Case 4: secondary-side voltage magnitude]{
        \includegraphics[width=0.48\textwidth,trim=0 7 0 7,clip]{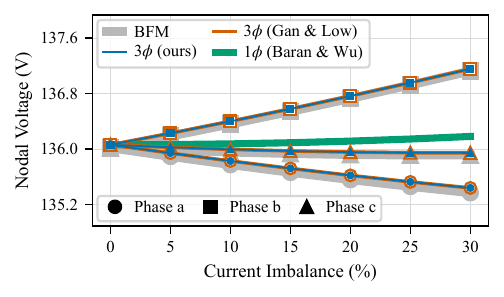}
        \label{fig:exp_2_bus_cases_v4}
    }
    \hfill
    \subfloat[Case 4: primary-side branch real power]{
        \includegraphics[width=0.48\textwidth,trim=0 7 0 7,clip]{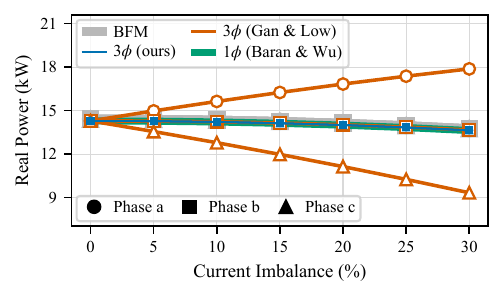}
        \label{fig:exp_2_bus_cases_P4}
    }
    \caption{Comparison of model performance on the $\Delta Y$ transformer of \figref{fig:exp_2_bus} under a zero-sequence root node voltage (case 2) and a negative- or zero-sequence secondary-side current (cases 3 and 4).}
    \label{fig:exp_2_bus_cases}
\end{figure*}

We repeat the two-bus test of Section~\ref{sec:numerical} with the same $\Delta Y$ transformer and balanced operating point at 50\% loading, where the load is a fixed current injection at the secondary bus.
Besides the negative-sequence root node voltage of \figref{fig:exp_2_bus} (case 1), we introduce a zero-sequence component of up to 5\% in the root node voltage (case 2) and a negative- or zero-sequence component of up to 30\% in the secondary-side current injection (cases 3 and 4). \figref{fig:exp_2_bus_cases} shows the results.
Each error below is relative to the BFM value of the same phase, and its mean and maximum are taken over the phases and imbalance levels.

In case 2, the $\Delta$ winding blocks the zero-sequence voltage, so the secondary-side voltages stay balanced. Our model and the single-phase model match them (mean errors 0.03\% and 0.06\%), while \cite{gan_convex_2014}, whose $YY$ equivalent passes the zero-sequence voltage to the secondary side, errs by up to 5.2\%.
At 5\%, all linear models give 14.27~kW of primary-side real power on every phase, whereas the BFM gives 15.13, 13.68 and 14.41~kW on phases a, b and c. Across all phases and imbalance levels, the mean error is 2.1\% and the maximum is 5.6\%.
The zero-sequence voltage violates assumption~\ref{ass:span1} at the primary bus. Since the line currents of a $\Delta$ winding have no zero-sequence component, it leaves the total power unchanged but shifts real power between the phases. Our $\Delta Y$ branch power relation in Table~\ref{tab:branch_pwr_lindistflow} uses \ref{ass:span1} for the primary voltage and misses this shift.

In case 3, our model matches the BFM, with mean errors of 0.03\% in voltage and 0.9\% in real power, which come from the loss neglected under assumption~\ref{ass:lossless}.
The secondary-side voltages of \cite{gan_convex_2014} match as well, but its primary-side real power again has phases b and c swapped (maximum error 45\%).
The single-phase model only describes the average behavior of the three phases, with errors of up to 0.7\% in voltage and 44\% in real power.

In case 4, the zero-sequence current circulates in the $\Delta$ winding and does not reach the primary lines, so the primary-side real power of the BFM stays balanced. Our model and the single-phase model match it (mean errors 0.9\%), whereas the $YY$ equivalent of \cite{gan_convex_2014} passes the zero-sequence current to the primary side (maximum error 32\%).
Our model also matches the per-phase secondary-side voltages (mean error 0.03\%), and the single-phase model errs by up to 0.7\%.
Although the current violates assumption~\ref{ass:span1}, our model remains accurate, since its linear $\Delta Y$ relations, which drop $l_{jk}^\Delta$, use \ref{ass:span1} only for the primary voltage.

The real-valued model of Appendix~\ref{appendix:3pldf_real} (not plotted), which uses only the per-phase power injections and the root voltage magnitudes with balanced angles, has a mean voltage error of 0.9\% in cases 1 and 2, where the source voltage is unbalanced, and 0.03\% in cases 3 and 4.
}{}

\appendixnote{\clearpage\global\vsize\textheight}%
\section*{Acknowledgments}
Thanks to Wenqi Cui and Richard Chen for comments and discussions. Minor typo correction, proof-reading and formatting is done with the use of generative AI.

\bibliographystyle{IEEEtran}
\bibliography{bibliography}

\vspace{11pt}

\vfill
\end{document}